\documentclass[12pt]{article}
\ifdefined\pdftexversion
  \usepackage[T1]{fontenc}
\fi
\usepackage{lmodern}
\usepackage{microtype}
\usepackage{enumitem}
\usepackage{natbib}
\usepackage{float}
\usepackage{amsmath,amssymb,amsfonts,amsthm,mathtools}
\usepackage{xcolor}
\definecolor{Emerald}{HTML}{00674F}
\usepackage{hyperref}
\hypersetup{
    colorlinks=true,
    linkcolor=blue,
    citecolor=Emerald,
    filecolor=magenta,
    urlcolor=blue,
    pdftitle={When Are Local Projection Weights Optimal?},
    pdfauthor={Guilherme Vianna},
    pdfkeywords={local projections; impulse response functions; average marginal effects; optimal weighting; semiparametric efficiency; time series},
    pdfpagemode=FullScreen
}
\makeatletter
\renewcommand{\hyper@natlinkstart}[1]{%
  \Hy@backout{#1}%
  \textbf\bgroup
  \hyper@linkstart{cite}{cite.#1}%
  \def\hyper@nat@current{#1}%
}
\renewcommand{\hyper@natlinkend}{%
  \hyper@linkend
  \egroup
}
\renewcommand{\hyper@natlinkbreak}[2]{%
  \hyper@linkend
  \egroup
  #1%
  \textbf\bgroup
  \hyper@linkstart{cite}{cite.#2}%
}
\makeatother
\usepackage{booktabs}
\usepackage[margin=2.25cm]{geometry}

\newtheorem{theorem}{Theorem}[section]
\newtheorem{proposition}[theorem]{Proposition}
\newtheorem{corollary}[theorem]{Corollary}
\newtheorem{lemma}[theorem]{Lemma}

\theoremstyle{definition}

\theoremstyle{plain}

\newcommand{\E}{\mathbb{E}}

\renewcommand{\leq}{\leqslant}
\renewcommand{\geq}{\geqslant}
\renewcommand{\le}{\leqslant}
\renewcommand{\ge}{\geqslant}
\newcommand{\Var}{\mathbb{V}}
\newcommand{\Cov}{\operatorname{Cov}}

\newcommand{\1}{\mathbf{1}}

\newcommand{\R}{\mathbb{R}}
\newcommand{\dif}{\mathrm{d}}

\newcommand{\norm}[1]{\left\lVert #1\right\rVert}
\newcommand{\ip}[2]{\left\langle #1\,\middle\vert\,#2\right\rangle}
\newcommand{\Gt}{\mathcal{G}_t}
\newcommand{\M}{\mathcal{M}}
\newcommand{\F}{\mathcal{F}}
\newcommand{\G}{\mathcal{G}}
\newcommand{\T}{\mathcal{T}}
\newcommand{\A}{\mathcal{A}}
\newcommand{\Q}{\mathcal{Q}}
\newcommand{\HH}{\mathcal{H}}
\newcommand{\id}{\iota}
\newcommand{\prj}{\mathcal{P}}
\newcommand{\bV}{\boldsymbol{V}}
\newcommand{\bg}{\boldsymbol{\gamma}}
\newcommand{\bb}{\boldsymbol{\beta}}
\newcommand{\bl}{\boldsymbol{\lambda}}
\newcommand{\br}{\boldsymbol{\varrho}}
\newcommand{\AB}{\mathcal{B}}

\newenvironment{steps}
  {\begin{enumerate}[label=\textbf{(\roman*)},leftmargin=2.3em,
    topsep=3pt,itemsep=5pt,parsep=2pt]}
  {\end{enumerate}}
\newenvironment{proofsteps}
  {\pushQED{\qed}\begin{steps}}{\popQED\end{steps}}
\newenvironment{shortproof}{\par\pushQED{\qed}\noindent}{\popQED\par}

\title{When Are Local Projection Weights Optimal?}
\author{Guilherme Vianna\footnote{Columbia University; \texttt{gd2801@columbia.edu}.\\
I thank Pedro Picchetti (PUC-Chile) for encouraging me to write
this paper. I am especially indebted to Luis Alvarez (FEA-USP),
who taught me almost everything I know about time series and
encouraged me to study functional analysis.}}
\date{}

\begin{document}

\maketitle

\begin{abstract}
In closing the discussion of their article on the measurement of dynamic causal effects in nonlinear models, \citet{KPMrejoinder} ask whether the average marginal effect identified by linear local projections is the easiest to estimate. I answer this question in the negative, giving a necessary and sufficient condition for local projection weights to minimize the semiparametric efficiency bound among convex averages induced by nondecreasing transformations of an observed shock. Applying this characterization to two classes of stationary processes, I show that local projection weights are generically suboptimal in both, even when the conditional mean of the outcome given the shock is linear and its conditional variance is constant. The intuition is that, while local projection weights depend only on the distribution of the shock, the relative precision with which these averages can be estimated also depends on what past observations reveal about the future outcome.
\end{abstract}


\section{Introduction}
\label{sec:introduction}
\phantomsection\label{sec:introduction-problem}

A linear local projection (LP), a regression of a future outcome on an observed exogenous shock, estimated separately for each horizon, identifies a convex average of marginal effects \citep{KPMmain}, with weights depending only on the shock distribution. Nondecreasing transformations of the shock can yield other convex averages of the same marginal effects. In their rejoinder, \citet{KPMrejoinder} ask whether the average identified by the LP is the easiest to estimate, that is, whether it has the lowest semiparametric efficiency bound among all such averages.

My main contribution in this paper is to answer this question with a clear \textquotedbl{}No.\textquotedbl{} I show that a regular estimator of another convex average can have a lower asymptotic variance than an efficient estimator of the LP coefficient, even when the conditional mean of the outcome is linear in the shock and its conditional variance is constant.

I compare the semiparametric efficiency bounds at a linear conditional mean, where all the averages coincide with the slope, while allowing for nonlinear departures from this specification. Suppose, for instance, that the slope increases by a fixed amount in the tails of the shock distribution but remains unchanged elsewhere, so that each average increases in proportion to the weight it assigns to the tails. Since a regular estimator must track how the corresponding average responds to such local departures from linearity, the efficiency bounds can differ even when the averages themselves coincide.

Which of these averages is easier to estimate depends, in part, on what past observations reveal about the future outcome. To illustrate this point, consider two processes with the same joint distribution of the shock and the future outcome, and hence the same LP weights. In the first, the regression errors are independent and the LP weights minimize the efficiency bound, whereas in the second, past observations help predict the future outcome, particularly when the shock is large in absolute value. In this case, I show that assigning greater weight to the tails of the shock distribution yields an average with a lower efficiency bound than the LP coefficient.

\phantomsection\label{sec:introduction-contributions}
The three main results of this paper are as follows.

First, I show that LP weights minimize the semiparametric efficiency bound if and only if the efficient influence function of the LP coefficient is uncorrelated with that of the difference between any alternative average and the LP coefficient. Equivalently, LP weights are optimal if and only if small changes in the weights in any admissible direction leave the efficiency bound unchanged to first order, so that whenever this condition fails, an arbitrarily small change in the transformation of the shock can improve precision.

Second, I show that, provided the model allows for local variation in the shock distribution, an arbitrarily small change in the outcome equation alone can overturn the optimality of LP weights, even while preserving both the linearity of the conditional mean and the constancy of the conditional variance of the outcome given the shock.

Finally, I derive explicit necessary and sufficient conditions for the optimality of LP weights at horizon one in two classes of stationary processes, one in which a lagged shock determines the sign multiplying an autoregressive error and another in which it determines an autoregressive coefficient. In both classes, I show that LP weights are suboptimal on an open dense set of specifications and, more strikingly, that in the second class the only continuous coefficient function for which LP weights are optimal is the zero function. I also construct regular estimators that attain the corresponding efficiency bounds in both classes.

\paragraph{Related literature.}\label{sec:introduction-literature}
The question posed by \citet[footnote~1]{KPMrejoinder} is motivated by a result from the treatment effects literature, where \citet[Corollary~1]{GPK} show that, for a binary treatment, regression weights minimize the semiparametric efficiency bound under homoskedasticity. For a continuous treatment, \citet[Theorem~2 and Corollary~1]{Hines} derive optimal weighting schemes for average derivative effects and likewise establish the optimality of the least squares estimand under homoskedasticity. While both papers derive their optimal weights for sample averages, I compare the efficiency bounds for the population averages of marginal effects in \citet{KPMmain}, showing that homoskedasticity conditional on the shock alone is insufficient to guarantee the optimality of LP weights.

My results also complement those of \citet[Section~2.8]{Xu}, who studies the conditions under which the LP estimator attains the semiparametric efficiency bound for a given impulse response function. I investigate how the bound itself varies with the choice of weights, showing that, while the LP weights depend only on the distribution of the shock, the relative precision with which different averages can be estimated also depends on what past observations reveal about the future outcome.

\paragraph{Organization.}
Section~\ref{sec:question} defines the averages and the efficiency comparison. Section~\ref{sec:main} characterizes LP optimality and studies perturbations of the outcome process. Sections~\ref{sec:ar} and~\ref{sec:rc} specialize the characterization to the two classes of processes. Section~\ref{sec:estimation} gives efficient estimators. Section~\ref{sec:conclusion} concludes. Appendices~\ref{app:general}--\ref{app:est} contain the proofs.

\section{Setup}
\label{sec:question}

Let \(\left(\Omega,\mathcal{F},\mathbb{P}\right)\) be a probability space supporting a strictly stationary and ergodic stochastic process
\(
 \left\{\left(X_t,Y_t\right):t\in\mathbb{Z}\right\},
\)
where \(X_t\) and \(Y_t\) are real-valued, square-integrable random variables representing an observed exogenous structural shock and the outcome of interest, respectively. I denote by \(P\) the law of the process on the measurable space
\(
 \left(\left(\R^2\right)^{\mathbb{Z}},
 \mathcal{B}\left(\R^2\right)^{\otimes\mathbb{Z}}\right),
\)
where \(\mathcal{B}\left(\R^2\right)\) denotes the Borel \(\sigma\)-algebra on \(\R^2\).

I observe \(T\) consecutive realizations of the process, denoted by \(\left\{\left(X_t,Y_t\right)\right\}_{t=1}^{T}\), together with a fixed number of presample observations.\footnote{For a given horizon \(h\geq0\), I assume that the observed shocks extend at least \(h+3\) periods before the earliest observed outcome, or further when required by the regressions considered below.}

Let \(\M\) denote the collection of such probability laws under which the shocks \(X_t\) are i.i.d.\ with an unknown distribution \(F\) admitting a positive density on \(\R\), with each \(X_t\) independent of the observed history
\(
 \F_{t-1}=\sigma\left\{\left(X_j,Y_j\right):j\leq t-1\right\}.
\)
Writing \(\G_t=\F_{t-1}\vee\sigma\left(X_t\right)\) for the information available after observing the current shock, I allow the conditional distribution of \(Y_t\) given \(\G_t\) to depend nonlinearly on both the current shock and the entire observed history.

For a fixed horizon \(h\ge0\), the LP coefficient is the slope in the population least squares regression of \(Y_{t+h}\) on a constant and \(X_t\). Denoting the identity transformation by \(r_0\left(x\right)=x\) and letting \(X\sim F\), I write this coefficient as
\[
 \theta_h\left(r_0;P\right)
 =\frac{\Cov_P\left(X_t,Y_{t+h}\right)}{\Var_F\left(X\right)}.
\]
To understand which features of the response of \(Y_{t+h}\) to \(X_t\) this coefficient captures, let
\[
 g_h\left(x\right)=\E_P\left[Y_{t+h}\mid X_t=x\right].
\]
Since \(X_t\) is an exogenous structural shock, conditioning on its realization identifies the average structural function at horizon \(h\). I assume that \(g_h\) is locally absolutely continuous, so that its derivative \(g_h'\left(x\right)\) represents the marginal effect of the shock at \(x\), wherever the derivative exists.

When \(g_h\) is linear, the LP coefficient coincides with the marginal effect at every realization of the shock. More generally, the law of iterated expectations gives
\[
 \theta_h\left(r_0;P\right)
 =\frac{\Cov_F\left(X,g_h\left(X\right)\right)}{\Var_F\left(X\right)},
\]
so that the LP coefficient remains the slope of the best linear approximation to \(g_h\) even when the marginal effect varies with the realization of the shock. As shown by \citet{KPMmain}, this slope admits an interpretation as a convex average of the marginal effects themselves.

To consider alternative averages, I follow \citet{KPMmain} and allow for nondecreasing transformations of the shock. In particular, for any fixed, nonconstant and nondecreasing function \(r\), define
\begin{equation}
 \theta_h\left(r;P\right)=
 \frac{\Cov_P\left(r\left(X_t\right),Y_{t+h}\right)}
 {\Cov_F\left(r\left(X\right),X\right)},
 \qquad
 a_{r,F}\left(x\right)=
 \frac{r\left(x\right)-\E_F\left[r\left(X\right)\right]}
 {\Cov_F\left(r\left(X\right),X\right)}.
 \label{target}
\end{equation}
I assume throughout that the displayed moments exist. Since \(r\) is nonconstant and nondecreasing, \(\Cov_F\left(r\left(X\right),X\right)>0\), ensuring that both quantities in \eqref{target} are well defined. The first admits the interpretation of a population instrumental variables coefficient obtained by instrumenting \(X_t\) with \(r\left(X_t\right)\), with the LP coefficient corresponding to the particular choice \(r=r_0\).

The normalization of \(r\) in \eqref{target} ensures that
\[
 \E_F\left[a_{r,F}\left(X\right)\right]=0,\qquad
 \E_F\left[Xa_{r,F}\left(X\right)\right]=1,
\]
allowing me to write
\[
 \theta_h\left(r;P\right)
 =\E_P\left[a_{r,F}\left(X_t\right)Y_{t+h}\right]
 =\E_F\left[a_{r,F}\left(X\right)g_h\left(X\right)\right].
\]
The following lemma establishes how the choice of \(r\) determines the weights assigned to the marginal effects.

\begin{lemma}[Convex weights on marginal effects]
\label{lem:weights}
Let \(a=a_{r,F}\) and suppose that
\[
 \E_F\left[|a\left(X\right)|\left(1+|X|+|g_h\left(X\right)|\right)\right]<\infty,
 \qquad
 \E_F\left[|a\left(X\right)|\int_{0\wedge X}^{0\vee X}|g_h'\left(u\right)|\,\dif u\right]<\infty.
\]
Then
\begin{equation}
 \theta_h\left(r;P\right)=\int_{\R}\omega_{r,F}\left(x\right)g_h'\left(x\right)\,\dif x,
 \qquad
 \omega_{r,F}\left(x\right)=
 \frac{\Cov_F\left(r\left(X\right),\1\left\{X\geq x\right\}\right)}
 {\Cov_F\left(r\left(X\right),X\right)}.
 \label{weights}
\end{equation}
The function \(\omega_{r,F}\) is nonnegative and integrates to one.
\end{lemma}

Equation~\eqref{weights} follows from \citet[Section~6.1, Lemma~1]{KPMmain} by taking \(\alpha=a_{r,F}\). In particular, setting \(r=r_0\) gives the LP weights
\[
 \omega_{r_0,F}\left(x\right)
 =\frac{\Cov_F\left(X,\1\left\{X\geq x\right\}\right)}
 {\Var_F\left(X\right)},
\]
which depend exclusively on the distribution of the shock. For instance, when \(X\) follows a standard normal distribution, integration by parts gives \(\omega_{r_0,F}\left(x\right)=\phi\left(x\right)\), where \(\phi\) denotes the standard normal density, so that the LP coefficient coincides with \(\E_F\left[g_h'\left(X\right)\right]\).

It is useful to distinguish between the normalized transformation \(a_{r,F}\), which multiplies the observed outcome in the moment representation of \(\theta_h\left(r;P\right)\), and the weighting function \(\omega_{r,F}\), which determines the contribution of each marginal effect to the resulting average. Throughout the paper, I refer to the latter when discussing the optimality of weights, indexing the corresponding averages by their normalized transformations. I hold \(r\) fixed as \(P\) varies, allowing both \(a_{r,F}\) and \(\omega_{r,F}\) to change with the distribution of the shock.

Let \(B_h\left(r;P\right)\) denote the semiparametric efficiency bound for estimating \(\theta_h\left(r;P\right)\) in \(\M\), that is, the lower bound on the asymptotic variance of regular estimators at the \(\sqrt T\) rate. Following \citet[p.~778, footnote~1]{KPMrejoinder}, I can now state the question of interest more precisely by asking whether the inequality
\begin{equation}
 B_h\left(r_0;P\right)\leq B_h\left(r;P\right)
 \label{question}
\end{equation}
holds for every admissible transformation \(r\). In making this comparison, I allow each average, including the LP coefficient, to be estimated efficiently.

\subsection{Efficiency comparison}
\label{sec:evaluation}

I evaluate the bounds at a law \(P\) under which the conditional mean of the outcome is linear in the shock, normalizing the shock to have mean zero and variance one. More precisely, I assume that
\begin{equation}
 \E X=0,\qquad \E X^2=1,\qquad
 g_h\left(x\right)=\alpha_h+\beta_h x\quad\text{at }P.
 \label{baseline}
\end{equation}
Under \eqref{baseline}, every average in \eqref{target} equals \(\beta_h\), regardless of the weights assigned to the marginal effects. If I were to impose linearity at every law in \(\M\), the averages would coincide throughout the model and would consequently have the same efficiency bound. By imposing \eqref{baseline} only at \(P\), I allow both the distribution of the shock and the shape of the conditional mean to vary, so that the averages can respond differently to small departures from \(P\).

To see how their responses can differ, consider a family of laws \(P_\gamma\) with \(P_0=P\), a standard normal shock and conditional mean \(g_{1,\gamma}\left(x\right)=\beta_1 x+\gamma\left(x^3-3x\right)\). Since \(\E_F\left[X\left(X^3-3X\right)\right]=0\), the LP coefficient remains equal to \(\beta_1\) for every \(\gamma\). Now compare this coefficient with the average effect per unit of changing the shock from \(X-\delta\) to \(X+\delta\), for a fixed \(\delta>0\). As I show in Section~\ref{sec:contrast}, the transformation \(r_\delta\) in \eqref{shift-score} yields
\[
 \theta_1\left(r_\delta;P_\gamma\right)
 =\frac{\E_F\left[g_{1,\gamma}\left(X+\delta\right)-g_{1,\gamma}\left(X-\delta\right)\right]}{2\delta}
 =\beta_1+\gamma\delta^2.
\]
Thus, although both averages equal \(\beta_1\) at \(\gamma=0\), their derivatives with respect to \(\gamma\) at that point are \(0\) and \(\delta^2\), respectively.

In what follows, I write \(\E\) for expectation under \(P\) and \(\E_F\) for integration with respect to the shock distribution. Since the normalized transformations in \eqref{target} are centered, it is convenient to work in the space \(\HH=L_0^2\left(F\right)\) of centered, square-integrable functions of the shock. For \(a,z\in L^2\left(F\right)\), I write \(\ip{a}{z}_F=\E_F\left[az\right]=\E_F\left[a\left(X\right)z\left(X\right)\right]\) and denote the corresponding norm by \(\norm{\cdot}_F\).

Under \eqref{baseline}, the normalized LP transformation is the identity, \(a_{r_0,F}\left(x\right)=x\equiv\id\left(x\right)\). I assume that \(\E|X|^8<\infty\) and take the class of admissible normalized transformations to be
\begin{equation}
 \A=\left\{ a_{r,F}: r\mbox{ as in \eqref{target}},\quad
       \E\left[\left(1+X^4\right)\left(1+|r\left(X\right)|^4\right)\right]<\infty\right\}.
 \label{aclass}
\end{equation}
The moment condition in \eqref{aclass} allows for the perturbations used in Theorem~\ref{th:main} and ensures that the shock moments needed for estimation are finite. Since positive affine changes in \(r\) leave the ratio in \eqref{target} unchanged at every law, uniqueness throughout the paper refers to the normalized transformation up to \(F\)-null sets. When \(P\) and \(h\) are fixed, I write \(B\left(a\right)=B_h\left(r;P\right)\) for \(a=a_{r,F}\) and suppress the same arguments in \(\psi_t\left(a\right)\) and \(K\) below.

\subsection{An example}
\label{sec:illustration}

To illustrate how the dependence structure of the regression errors affects the comparison in \eqref{question}, consider two processes with the same joint distribution of \(X_t\) and \(Y_{t+1}\). Let \(\left(X_t\right)\) and \(\left(U_t\right)\) be independent sequences of i.i.d.\ standard normal variables and write \(Y_{t+1}=\beta_1 X_t+E_{t+1}\). In the first process the errors are independent, with \(E_{t+1}=U_{t+1}\), while in the second they follow the stationary autoregression
\[
 E_{t+1}=d\left(X_t\right)E_{t-1}+\sigma\left(X_t\right)U_{t+1},
 \qquad \sigma^2\left(x\right)=1-d\left(x\right)^2.
\]
I set \(d\left(x\right)=-0.45\) in the central two thirds of the standard normal distribution and \(d\left(x\right)=0.90\) in the two tails, so that \(\E\left[d\left(X\right)\right]=0\).

In both processes, \(Y_{t+1}\mid X_t=x\sim N\left(\beta_1 x,1\right)\) and the regression moment \(a\left(X_t\right)E_{t+1}\) is serially uncorrelated for every \(a\in\A\), as I show in Appendix~\ref{app:common}. Its long-run variance therefore equals \(\norm{a}_F^2\), which the LP transformation uniquely minimizes since \(\ip{\id}{a}_F=1\) implies \(\norm{a}_F^2=1+\norm{a-\id}_F^2\).

Does the same conclusion hold for the efficiency bound? Applying Theorem~\ref{th:rc} and Corollary~\ref{cor:optimal} under the conditions of Section~\ref{sec:common}, I obtain the following bounds in \(\M\).
\begin{center}
\begin{tabular*}{\linewidth}{@{\extracolsep{\fill}}lcc@{}}
\toprule
Process & LP bound \(B\left(\id\right)\) & Minimum \(\min_{a\in\A} B\left(a\right)\)\\
\midrule
Independent errors & 1.0000 & 1.0000\\
Random coefficient autoregression & 0.3013 & 0.2208\\
\bottomrule
\end{tabular*}
\end{center}
With independent errors, the LP weights minimize the efficiency bound, whereas in the second process a change in the weights lowers the bound by \(26.71\%\).

The difference lies in what past observations reveal about \(E_{t+1}\). Since the history before the shock \(X_t\) includes both \(Y_{t-1}\) and \(X_{t-2}\), it also reveals \(E_{t-1}=Y_{t-1}-\beta_1 X_{t-2}\). In the second process, once \(X_t\) is observed, the predictable part of \(E_{t+1}\) is therefore \(d\left(X_t\right)E_{t-1}\), leaving a forecast error with variance
\[
 \Var\left(E_{t+1}\mid\G_{t+1}\right)=\sigma^2\left(X_t\right)
 =\begin{cases}
 0.7975 & \text{in the central region},\\
 0.1900 & \text{in the tails}.
 \end{cases}
\]
Although the conditional variance of \(E_{t+1}\) given \(X_t\) alone is constant, the history makes the forecast more precise following large shocks of either sign. The minimizing transformation, which by \eqref{best} is proportional to \(x/\sigma^2\left(x\right)\), takes advantage of this gain in precision by giving greater weight to observations in the tails. The two processes thus have the same LP weights, yet what the history reveals about the outcome changes which average is easiest to estimate.

\subsection{Regularity conditions}
\label{sec:regularity}

To make precise what a regular estimator must track as the law varies, I consider differentiable stationary parametric submodels \(P_\eta\) in \(\M\) through \(P_0=P\), allowing both the shock density and the conditional outcome density to vary with \(\eta\). I write \(\E_\eta\) for expectation under \(P_\eta\) and \(P_\eta^{\left(T\right)}\) for the law of the observed sample, including the presample observations. I assume that these sample laws are dominated and that the presample observations contribute \(o_{P_0}\left(1\right)\) to the local log likelihood ratio. For each fixed \(u\in\R\), I assume local asymptotic normality in the form
\begin{equation}
 \log\frac{\dif P_{u/\sqrt T}^{\left(T\right)}}{\dif P_0^{\left(T\right)}}
 =\frac{u}{\sqrt T}\sum_{t=1}^T\ell_t
 -\frac{u^2}{2}\E_0\left[\ell_t^2\right]+o_{P_0}\left(1\right),
 \label{lan}
\end{equation}
with the analogous condition for finite-dimensional submodels. The stationary, square-integrable score \(\ell_t\) decomposes as
\begin{equation}
 \ell_t=s\left(X_t\right)+S_{Y,t},
 \qquad \E_0\left[s\left(X_t\right)\right]=0,
 \qquad \E_0\left[S_{Y,t}\mid\Gt\right]=0.
 \label{scores}
\end{equation}
where \(s\) is the score of the shock density and \(S_{Y,t}\) is the score of the conditional density of \(Y_t\) given \(\G_t\). Since \(X_t\) is independent of \(\F_{t-1}\) and \(\F_{t-1}\subseteq\G_t\), both terms in \eqref{scores} are martingale differences with respect to \(\F_t\). The same is therefore true of every element of the tangent space \(\T\), defined as the closed linear span of the one-period scores in \(L^2\left(P\right)\). On this space, I write \(\ip{U}{V}_P=\E_P\left[UV\right]\) for the inner product and \(\norm{\cdot}_P\) for the corresponding norm.

Writing \(p_\eta\) for the density of the shock under \(P_\eta\), I assume that the family of shock densities is differentiable in quadratic mean at zero with score \(s\), so that
\[
 \int_{\R}\left(\sqrt{p_\eta}-\sqrt{p_0}
        -\tfrac12\eta s\sqrt{p_0}\right)^2\dif x=o\left(\eta^2\right).
\]
I consider all such paths in \(\M\) satisfying the moment conditions in Section~\ref{sec:diff}, imposing the normalization and linearity in \eqref{baseline} only at \(P\).

An estimator \(\hat\theta_h\) is regular at \(P\) if, along every such submodel, the distribution of \(\sqrt T\left(\hat\theta_h-\theta_h\left(r;P_{u/\sqrt T}\right)\right)\) under \(P_{u/\sqrt T}\) converges to the same limit for every fixed \(u\). For a scalar submodel with information \(I=\E_0\left[\ell_t^2\right]>0\), the information inequality then gives a lower bound of \(\dot\theta_h^2/I\) on the asymptotic variance of any regular estimator, where \(\dot\theta_h\) denotes the derivative of \(\theta_h\left(r;P_\eta\right)\) at zero.

\subsection{Efficient influence functions}
\label{sec:diff}

To see how the choice of weights enters this derivative, let \(g_{h,\eta}\) and \(F_\eta\) denote the conditional mean and shock distribution under \(P_\eta\). Fix \(r\) and write \(a=a_{r,F}\) for its normalization at \(P\). Since \(a\) is a positive affine transformation of \(r\), I can write
\[
 \theta_h\left(r;P_\eta\right)-\beta_h
 =\frac{\Cov_{P_\eta}\left(a\left(X_t\right),Y_{t+h}-\alpha_h-\beta_h X_t\right)}
 {\Cov_{F_\eta}\left(a\left(X\right),X\right)}.
\]
At \(\eta=0\), the numerator vanishes by \eqref{baseline} and the denominator equals one by \eqref{target}. Provided the denominator is continuous at zero, the derivative of the average is therefore just the derivative of the numerator.

More generally, for any centered function \(z\) satisfying the moment condition in \eqref{aclass}, define
\begin{equation}
 D_h\left(z,\ell\right)=
 \left.\frac{\dif}{\dif\eta}
 \E_\eta\left[\left(z\left(X_t\right)-\E_\eta z\left(X_t\right)\right)
       \left(Y_{t+h}-\alpha_h-\beta_h X_t\right)\right]\right|_{\eta=0}.
 \label{weak}
\end{equation}
I assume that these derivatives exist, that \(D_h\left(z,\cdot\right)\) is linear on the span of the scores and that, for some finite constant \(C_P\),
\begin{equation}
 |D_h\left(z,\ell\right)|\le C_P\norm{z}_{F}\norm{\ell}_{P}.
 \label{bounded}
\end{equation}
For each such \(z\), including \(z=\id\), I also assume that \(z\left(X\right)\) and \(Xz\left(X\right)\) are uniformly integrable under \(F_\eta\) as \(\eta\to0\). Together with differentiability in quadratic mean of the shock densities, this ensures continuity of \(\E_\eta r\left(X\right)\) and \(\Cov_{F_\eta}\left(r\left(X\right),X\right)\) at zero, justifying the differentiation above.

An advantage of \eqref{weak} is that I need only differentiate scalar moments. For instance, if \(g_{h,\eta}\) has a square-integrable derivative \(\dot g_{h,\ell}\) with respect to \(\eta\) at zero and differentiation under the integral is valid, then \(D_h\left(z,\ell\right)=\ip{z}{\dot g_{h,\ell}}_F\), since \(g_{h,0}\left(x\right)-\alpha_h-\beta_h x=0\). In Appendices~\ref{app:ar} and~\ref{app:rc}, I verify \eqref{bounded} for the two classes of processes using moment identities and the conditional differentiation conditions in Section~\ref{sec:common}.

By \eqref{bounded}, \(D_h\) extends uniquely by continuity to \(\HH\times\T\). For each \(z\in\HH\), the Riesz representation theorem \citep[Theorem~1.8, p.~50]{Teschl2014} therefore gives a unique \(\psi_t\left(z\right)\in\T\) such that
\begin{equation}
 D_h\left(z,\ell\right)=\ip{\psi_t\left(z\right)}{\ell_t}_P\quad\left(\ell\in\T\right),
 \qquad \norm{\psi_t\left(z\right)}_P\le C_P\norm{z}_F.
 \label{adjoint}
\end{equation}
As I show in Appendix~\ref{app:mainproof}, parts~\textbf{(i)}--\textbf{(iii)}, the map \(z\mapsto\psi_t\left(z\right)\) is linear and, for each \(a\in\A\), \(\psi_t\left(a\right)\) is the efficient influence function of the corresponding average in \eqref{target}. It follows that \(\psi_t\left(a-\id\right)=\psi_t\left(a\right)-\psi_t\left(\id\right)\) is the efficient influence function of the difference between that average and the LP coefficient.

\section{Main results}
\label{sec:main}

To characterize when \eqref{question} holds, consider a small change in the weights at a fixed probability law \(P\). The intuition underlying this characterization is that, if such a change affects the efficiency bound to first order and changes in either direction are admissible, then at least one of these directions must yield an improvement in precision.

To formalize this argument, fix a horizon \(h\geq0\) and a probability law \(P\in\M\) satisfying \eqref{baseline}. Recall that \(\HH=L_0^2\left(F\right)\) is the Hilbert space of centered, square-integrable functions of the shock, where I identify functions that agree \(F\)-almost everywhere. Using Dirac's notation, I write the inner products on \(L^2\left(F\right)\) and \(L^2\left(P\right)\), respectively, as
\[
 \ip{a}{z}_F=\E_F\left[a\left(X\right)z\left(X\right)\right],
 \qquad
 \ip{U}{V}_P=\E_P\left[UV\right],
\]
with corresponding norms \(\norm{a}_F=\ip{a}{a}_F^{1/2}\) and \(\norm{U}_P=\ip{U}{U}_P^{1/2}\).

The two inner products play distinct roles in the efficiency comparison. I use the first to describe which changes in the transformation of the shock preserve the normalization in \eqref{target} and the second to determine how these changes affect the efficiency bound through the covariance between the corresponding efficient influence functions.

Consider first the class of admissible normalized transformations \(\A\subseteq\HH\) defined in \eqref{aclass}, in which the LP coefficient corresponds to the identity transformation \(\id\left(x\right)=x\). Since every \(a\in\A\) satisfies the normalization \(\ip{\id}{a}_F=\E_F\left[Xa\left(X\right)\right]=1=\norm{\id}_F^2\), the difference between any admissible transformation and the identity necessarily satisfies \(\ip{\id}{a-\id}_F=0\). It is therefore natural to consider the closed linear subspace
\[
 \Q=\left\{q\in\HH:\ip{\id}{q}_F=0\right\},
\]
which is the orthogonal complement of \(\id\) in \(\HH\). In particular, for any \(q\in\Q\), a transformation of the form \(\id+\varepsilon q\) preserves both normalization conditions for every \(\varepsilon\in\R\), although its admissibility also requires the monotonicity and moment conditions in Section~\ref{sec:question}.

The second inner product enters through the map \(z\mapsto\psi_t\left(z\right)\), which by \eqref{adjoint} is a bounded linear operator from \(\HH\) into the tangent space \(\T\subseteq L^2\left(P\right)\) introduced in Section~\ref{sec:regularity}. For an admissible transformation \(a\), the variance of \(\psi_t\left(a\right)\) determines the efficiency bound associated with the corresponding average marginal effect. Consequently, to assess how this bound changes as the transformation departs from \(\id\), it suffices to characterize the covariance between \(\psi_t\left(\id\right)\) and \(\psi_t\left(q\right)\) for directions \(q\in\Q\).

To this end, consider the linear functional on \(\HH\) given by \(z\mapsto\ip{\psi_t\left(\id\right)}{\psi_t\left(z\right)}_P\). By the Cauchy--Schwarz inequality and the boundedness of the map \(z\mapsto\psi_t\left(z\right)\),
\[
 \left|\ip{\psi_t\left(\id\right)}{\psi_t\left(z\right)}_P\right|
 \leq\norm{\psi_t\left(\id\right)}_P\norm{\psi_t\left(z\right)}_P
 \leq C_P\norm{\psi_t\left(\id\right)}_P\norm{z}_F.
\]
The Riesz representation theorem \citep[Theorem~1.8, p.~50]{Teschl2014} therefore ensures the existence of a unique \(K\in\HH\) such that
\begin{equation}
 \ip{K}{z}_F
 =\ip{\psi_t\left(\id\right)}{\psi_t\left(z\right)}_P
 =\E\left[\psi_t\left(\id\right)\psi_t\left(z\right)\right]
 \label{keyK}
\end{equation}
for every \(z\in\HH\).

The usefulness of this representation lies in the fact that it allows me to express the covariance between efficient influence functions entirely in terms of an inner product between functions of the shock. As the following theorem establishes, LP optimality can then be characterized by the particularly simple requirement that \(K\) be proportional to the identity function.

\begin{theorem}[Optimality of LP weights]
\label{th:main}
Fix \(h\geq0\) and suppose that the conditions of Section~\ref{sec:question} hold. For every \(a\in\A\), the semiparametric efficiency bound is given by \(B\left(a\right)=\norm{\psi_t\left(a\right)}_P^2\). Moreover, the following statements are equivalent.
\begin{align}
 &B\left(\id\right)\leq B\left(a\right)
 \quad\text{for every }a\in\A,\label{minimal}\\
 &\ip{\psi_t\left(\id\right)}{\psi_t\left(q\right)}_P=0
 \quad\text{for every }q\in\Q,\label{orth}\\
 &K\left(x\right)=B\left(\id\right)x
 \quad F\text{-almost everywhere}.\label{eigen}
\end{align}
If \eqref{orth} fails, then for every \(\varepsilon_0>0\) there exists a strictly increasing transformation \(a\in\A\) satisfying \(\norm{a-\id}_F<\varepsilon_0\) and \(B\left(a\right)<B\left(\id\right)\). If \eqref{orth} holds, an admissible transformation \(a\) attains the same efficiency bound as \(\id\) if and only if \(\psi_t\left(a-\id\right)=0\) almost surely.
\end{theorem}

Theorem~\ref{th:main} provides two equivalent characterizations of LP optimality. The first, given by \eqref{orth}, concerns the covariance between efficient influence functions, while the second, given by \eqref{eigen}, concerns the functional form of \(K\). The latter will be particularly useful in Sections~\ref{sec:ar} and~\ref{sec:rc}, where I derive explicit expressions for \(K\) in two classes of stationary processes.

To understand the role of the covariance in \eqref{orth}, consider a direction \(q\in\Q\) and a scalar \(\varepsilon\) for which \(\id+\varepsilon q\in\A\). By linearity of the efficient influence function in its argument, the resulting change in the efficiency bound is
\begin{equation}
 B\left(\id+\varepsilon q\right)-B\left(\id\right)
 =2\varepsilon\ip{\psi_t\left(\id\right)}{\psi_t\left(q\right)}_P
 +\varepsilon^2\norm{\psi_t\left(q\right)}_P^2.
 \label{gap}
\end{equation}
Since the quadratic term is nonnegative, condition~\eqref{orth} immediately implies that no admissible transformation can improve upon the LP weights, as can be seen by taking \(q=a-\id\) and \(\varepsilon=1\).

Conversely, whenever the covariance in \eqref{gap} is nonzero and both signs of \(\varepsilon\) are admissible in a neighborhood of zero, choosing \(\varepsilon\) with the opposite sign to that of the covariance necessarily lowers the bound for sufficiently small \(\left|\varepsilon\right|\). The difficulty in establishing necessity is that an arbitrary direction in \(\Q\) need not preserve monotonicity, however small the perturbation. In Appendix~\ref{app:mainproof}, I show that the smooth directions in \(\Q\) with bounded derivatives are dense in \(\Q\), allowing me to establish the converse while maintaining the monotonicity restriction.

Finally, the equivalence between \eqref{orth} and \eqref{eigen} follows from the definition of \(K\). Indeed, condition~\eqref{orth} requires \(K\) to be orthogonal to every element of \(\Q\), implying that \(K\) belongs to the linear span of \(\id\). Since \(\norm{\id}_F^2=1\), the coefficient of proportionality is necessarily \(\ip{K}{\id}_F=\norm{\psi_t\left(\id\right)}_P^2=B\left(\id\right)\).

\subsection{Perturbations of the outcome process}
\label{sec:perturb}

In Theorem~\ref{th:main}, I characterize LP optimality by varying the weights while holding the underlying probability law fixed. I now investigate how sensitive this optimality property is to changes in the law itself, particularly whether an arbitrarily small change in the outcome equation can overturn LP optimality while preserving the distribution of the shock and the conditional mean of the outcome at every horizon.

Suppose that the statistical model admits a regular submodel through \(P\) whose shock score \(s\) satisfies \(\norm{s}_F^2>0\), so that the distribution of the shock can vary locally within \(\M\). As I show in Appendix~\ref{app:perturb}, under this condition there exists a bounded, smooth and strictly increasing function \(f\), with bounded derivative, satisfying
\begin{equation}
 \E_F\left[f\left(X\right)\right]=0,\qquad
 \ip{\id}{f}_F=1,\qquad
 \ip{f}{s}_F\ne0.
 \label{fchoice}
\end{equation}
The first two conditions ensure that \(f\) is an admissible normalized transformation, while the third ensures that its expectation responds to a local change in the distribution of the shock along the chosen submodel.

For a fixed horizon \(h\), write \(j=t-h\) and consider the following family of perturbations of the outcome process, indexed by \(\tau\in\R\),
\begin{equation}
 H_t=f\left(X_j\right)f\left(X_{j-1}\right),\qquad
 Y_t^{\left(\tau\right)}=Y_t+\tau H_t.
 \label{simpleperturb}
\end{equation}
The choice of the interaction term \(H_t\) is motivated by the requirement that the perturbation leave the conditional mean functions unchanged. Indeed, since the shocks are independent across dates and \(f\) is centered, \(\E\left[H_t\mid X_{t-k}\right]=0\) for every \(k\geq0\), implying that \(\E\left[Y_t^{\left(\tau\right)}\mid X_{t-k}\right]=\E\left[Y_t\mid X_{t-k}\right]\) for every \(\tau\in\R\). Consequently, all the average marginal effects under consideration, including the LP coefficient, remain unchanged throughout this family of processes.

\begin{theorem}[Suboptimality under perturbations]
\label{th:perturb}
Under the conditions of Theorem~\ref{th:main} and \eqref{fchoice}, LP weights minimize the semiparametric efficiency bound at horizon \(h\) for at most two values of \(\tau\in\R\) in \eqref{simpleperturb}. In particular, if LP weights are optimal at \(P\), they are suboptimal for every sufficiently small nonzero \(\tau\).

If, in addition, \(\Var\left(Y_t\mid X_j\right)=\sigma^2\) for some constant \(0<\sigma^2<\infty\), there exists a family of outcome processes \(\widetilde Y_t^{\left(\tau\right)}\) satisfying the same conclusions, with \(\widetilde Y_t^{\left(0\right)}=Y_t\) and
\begin{equation}
 \E\left[\widetilde Y_t^{\left(\tau\right)}\mid X_j\right]=\alpha_h+\beta_h X_j,\qquad
 \Var\left(\widetilde Y_t^{\left(\tau\right)}\mid X_j\right)=\sigma^2,\qquad
 \norm{\widetilde Y_t^{\left(\tau\right)}-Y_t}_P\longrightarrow0
 \label{preserve}
\end{equation}
as \(\tau\to0\), with both conditional moment equalities holding for every \(\tau\).
\end{theorem}

Theorem~\ref{th:perturb} establishes that LP optimality can be overturned by arbitrarily small changes in the outcome process, even when these changes preserve both the linearity of the conditional mean and the constancy of the conditional variance of the outcome given the shock.

To understand how a perturbation that leaves the average marginal effects unchanged can nevertheless affect their efficiency bounds, it is useful to distinguish between the parameters \(\tau\) and \(\eta\). The former indexes the different outcome processes at which I evaluate the bounds, whereas the latter indexes local changes in the underlying probability law used to calculate each of these bounds. In particular, I hold \(\tau\) fixed when differentiating with respect to \(\eta\).

Along a regular submodel with shock distribution \(F_\eta\), the contribution of the interaction term in \eqref{simpleperturb} to the conditional mean at horizon \(h\) is \(\tau f\left(x\right)\E_{F_\eta}\left[f\left(X\right)\right]\). Although this expression vanishes at \(\eta=0\), its derivative at that point is
\[
 \left.\frac{\dif}{\dif\eta}
 \left\{\tau f\left(x\right)\E_{F_\eta}\left[f\left(X\right)\right]\right\}
 \right|_{\eta=0}
 =\tau f\left(x\right)\ip{f}{s}_F.
\]
By \eqref{fchoice}, this derivative is nonzero as a function of \(x\) whenever \(\tau\ne0\). Thus, changing the outcome equation affects the response of the average marginal effects to local changes in the shock distribution, thereby changing their efficient influence functions.

To see how this affects LP optimality, let \(q=f-\id\), \(\nu_q=\norm{q}_F^2\) and \(\xi_t=\Pi_{\T}f\left(X_t\right)\), where \(\Pi_{\T}\) denotes the orthogonal projection in \(L^2\left(P\right)\) onto the tangent space \(\T\). Since \(f\) is bounded and the shock has support \(\R\), \(q\) is nonzero, while the normalization in \eqref{fchoice} ensures that \(q\in\Q\). Moreover, \(\ip{q}{f}_F=\nu_q\).

As I establish in Appendix~\ref{app:perturb}, the covariance in \eqref{orth} associated with this particular direction, evaluated under the perturbed process in \eqref{simpleperturb}, is given by
\begin{equation}
 C\left(\tau\right)=
 \ip{\psi_t\left(\id\right)+\tau\xi_t}
 {\psi_t\left(q\right)+\tau\nu_q\xi_t}_P.
 \label{poly}
\end{equation}
Expanding the inner product reveals that \(C\left(\tau\right)\) is a quadratic polynomial in \(\tau\), with leading coefficient \(\nu_q\norm{\xi_t}_P^2\). The latter is strictly positive since \(\nu_q>0\) and \eqref{fchoice} ensures that \(f\left(X_t\right)\) has a nonzero projection onto \(\T\). Consequently, \(C\left(\tau\right)\) can vanish for at most two values of \(\tau\), whereas Theorem~\ref{th:main} requires it to vanish whenever LP weights are optimal. The adjustment used to preserve the conditional variance in \eqref{preserve} multiplies \(C\left(\tau\right)\) by a strictly positive factor and therefore leaves its roots unchanged.

The possibility of local variation in the distribution of the shock plays an essential role in this argument. If the shock distribution were known, every admissible score would have a vanishing shock component, implying that \(\xi_t=0\) and eliminating the dependence of \eqref{poly} on \(\tau\).

\subsection{Long-run covariances}
\label{sec:longrun}

The characterization in Theorem~\ref{th:main} is expressed in terms of the covariance between efficient influence functions. A natural question is whether this covariance can be recovered from the long-run covariance of the corresponding regression moments, which would provide a more direct connection between LP optimality and the serial dependence of the observed process.

To investigate this relationship, let \(H\geq h\) be fixed and define
\begin{equation}
 E_t=Y_t-\alpha_h-\beta_h X_{t-h}
 -\sum_{\substack{0\leq j\leq H\\j\ne h}}\beta_j X_{t-j},
 \qquad
 M_t\left(z\right)=z\left(X_{t-h}\right)E_t,
 \label{mom}
\end{equation}
where the coefficients on the remaining shocks are fixed and may all be zero. Allowing for these additional terms will be convenient in the applications considered below. Since the shocks are independent across dates, their inclusion leaves the centered moment in \eqref{weak} unchanged at every law in the model. Moreover, under \eqref{baseline}, \(\E\left[M_t\left(z\right)\right]=0\) for every \(z\in\HH\) for which the moment exists.

For any square-integrable random variable \(V\), let \(\prj_t V\) denote the revision in its conditional expectation resulting from the information revealed at date \(t\), and define
\begin{equation}
 \prj_t V=\E\left[V\mid\F_t\right]-\E\left[V\mid\F_{t-1}\right],
 \qquad
 J_t\left(z\right)=\sum_{j=0}^{\infty}\prj_t M_{t+j}\left(z\right).
 \label{project}
\end{equation}
The random variable \(J_t\left(z\right)\) therefore collects the revisions at date \(t\) in the forecasts of both current and future regression moments. Its orthogonal projection onto the tangent space will determine the efficient influence function under the conditions stated below. Denote the component orthogonal to \(\T\) by \(C_t\left(z\right)=J_t\left(z\right)-\Pi_{\T}J_t\left(z\right)\), and let
\[
 \Omega\left(a,z\right)
 =\sum_{k\in\mathbb Z}\Cov\left(M_t\left(a\right),M_{t-k}\left(z\right)\right)
\]
denote the long-run covariance between the regression moments associated with \(a\) and \(z\).

\begin{proposition}[Covariances of efficient influence functions]
\label{prop:cov}
For each function \(z\) under consideration, suppose that
\[
 M_t\left(z\right)=\sum_{j=0}^{\infty}\prj_{t-j}M_t\left(z\right)
 \quad\text{in }L^2\left(P\right),
 \qquad
 \sum_{j=0}^{\infty}\norm{\prj_t M_{t+j}\left(z\right)}_P<\infty,
\]
and that the identity
\begin{equation}
 D_h\left(z,\ell\right)=\ip{J_t\left(z\right)}{\ell_t}_P
 \label{scoreid}
\end{equation}
holds for every admissible score \(\ell_t\). Then \(\psi_t\left(z\right)=\Pi_{\T}J_t\left(z\right)\) and
\begin{equation}
 \ip{\psi_t\left(a\right)}{\psi_t\left(z\right)}_P
 =\Omega\left(a,z\right)-\ip{C_t\left(a\right)}{C_t\left(z\right)}_P.
 \label{correct}
\end{equation}
If, in addition, \(\T\) contains all square-integrable functions of the form \eqref{scores}, then
\begin{equation}
 C_t\left(z\right)
 =\E\left[J_t\left(z\right)\mid\G_t\right]
 -\E\left[J_t\left(z\right)\mid X_t\right].
 \label{explicitC}
\end{equation}
\end{proposition}

 The projection argument underlying Proposition~\ref{prop:cov} is closely related to that of \citet[equation~(9) and Theorem~3.1, p.~106]{Newey1990} for i.i.d.\ observations. In the present time series setting, equation~\eqref{scoreid} requires the derivative of the moment along each admissible submodel to coincide with the covariance between \(J_t\left(z\right)\) and the corresponding score. I provide a sufficient condition for this identity in Appendix~\ref{app:sufficient} and establish it directly in the two applications considered below, without requiring the tangent space to contain every square-integrable function of the form \eqref{scores}.

The implication of Proposition~\ref{prop:cov} for the efficiency comparison becomes particularly transparent upon setting \(z=a\) in \eqref{correct}, which gives
\[
 B\left(a\right)
 =\Omega\left(a,a\right)-\norm{C_t\left(a\right)}_P^2.
\]
The difference between the long-run variance of the regression moment and the semiparametric efficiency bound is therefore determined by the squared norm of the component of \(J_t\left(a\right)\) orthogonal to the tangent space. Since this component can vary with the choice of transformation, minimizing the long-run variance of the regression moment need not minimize the efficiency bound.

To relate this result to the role of homoskedasticity, suppose that \(\E\left[E_t^2\mid X_{t-h}\right]=1\). For every \(q\in\Q\), the contemporaneous covariance between the regression moments associated with \(\id\) and \(q\) satisfies
\[
 \Cov\left(M_t\left(\id\right),M_t\left(q\right)\right)
 =\E\left[X_{t-h}q\left(X_{t-h}\right)E_t^2\right]
 =\ip{\id}{q}_F=0.
\]
Combining Theorem~\ref{th:main} with Proposition~\ref{prop:cov}, whenever the latter applies to \(\id\) and every \(q\in\Q\), LP weights are therefore optimal if and only if
\begin{equation}
 \sum_{k\ne0}\Cov\left(M_t\left(\id\right),M_{t-k}\left(q\right)\right)
 =\ip{C_t\left(\id\right)}{C_t\left(q\right)}_P
 \label{criterion}
\end{equation}
for every \(q\in\Q\).

In particular, the absence of serial correlation in the regression moments is insufficient to establish LP optimality, since the right-hand side of \eqref{criterion} can be nonzero even when every covariance on the left-hand side vanishes. The random coefficient autoregression introduced in Section~\ref{sec:illustration} provides an example of precisely this possibility.

\subsection{Model specifications}
\label{sec:common}

In the following two sections, I apply Theorem~\ref{th:main} to derive explicit necessary and sufficient conditions for LP optimality in two classes of stationary processes. Within each class, I also investigate whether suboptimality is generic, in the sense of holding on an open and dense subset of the corresponding parameter space.

For both applications, let the shocks \(X_t\) be i.i.d.\ standard normal random variables, with density \(\phi\) and distribution function \(\Phi\). For a fixed integer \(H\geq1\), consider the specification
\begin{equation}
 Y_t=L_t+E_t,\qquad
 L_t=\sum_{j=0}^{H}\beta_j X_{t-j},
 \label{common}
\end{equation}
where the two classes of processes differ in the dependence structure of the regression errors \(E_t\). I focus on horizon \(h=1\), corresponding to the specification in \eqref{mom} with \(\alpha_1=0\) and the coefficients given by \eqref{common}.

The two classes are constructed so that, conditional on the entire sequence of shocks, the marginal distribution of each regression error is standard normal, with the errors also being unconditionally uncorrelated across dates. More precisely,
\[
 E_t\mid\left(X_j\right)_{j\in\mathbb Z}\sim N\left(0,1\right),
 \qquad
 \Cov\left(E_t,E_{t-k}\right)=0
 \quad\text{for every }k\ne0.
\]
Consequently, taking \(\beta_h=0\) whenever \(h>H\), the conditional distribution of the outcome given the shock at any horizon \(h\geq0\) is
\begin{equation}
 Y_{t+h}\mid X_t=x
 \sim N\left(\beta_h x,\,
 1+\sum_{j=0}^{H}\beta_j^2-\beta_h^2\right).
 \label{pairlaw}
\end{equation}
Furthermore, for a common coefficient vector \(\bb=\left(\beta_0,\ldots,\beta_H\right)^{\prime}\), all the processes considered have the same autocovariances and cross-covariances of \(\left(X_t,Y_t\right)\), as established in Appendix~\ref{app:common}.

These common features allow me to investigate how differences in the dependence structure of the regression errors affect LP optimality while holding fixed both the joint distribution of the shock and the outcome at each horizon and the entire second-order dependence structure of the observed process.

Throughout both applications, I evaluate the efficiency bounds in the statistical model \(\M\) introduced in Section~\ref{sec:question}, with the autoregressive specifications determining the particular laws at which these bounds are calculated. The admissible submodels are therefore allowed to depart locally from the autoregressive specifications, including through changes in the conditional mean functions and the distribution of the shock.

For these applications, I additionally impose a smoothness condition that permits differentiation of the conditional moments used in the derivation of the efficiency bounds. Specifically, for a fixed square-integrable function \(A_t\) of finitely many observations through date \(t\), I assume that
\begin{equation}
 \E_0\left[A_t\mid\G_t\right]=0
 \quad\Longrightarrow\quad
 \left.\frac{\dif}{\dif\eta}\E_\eta\left[A_t\right]\right|_{\eta=0}
 =\E_0\left[A_t S_{Y,t}\right].
 \label{interchange}
\end{equation}
The intuition behind \eqref{interchange} follows from the law of iterated expectations. When the conditional expectation of \(A_t\) given \(\G_t\) vanishes at \(P_0\), the contribution of a change in the distribution of the conditioning variables to the derivative of the unconditional expectation is zero, leaving only the contribution associated with the conditional distribution of \(Y_t\) given \(\G_t\).

As shown in Appendix~\ref{app:derivative}, the derivation of the efficiency bounds requires \eqref{interchange} only for a finite collection of products of an innovation and functions of the shocks for each \(z\) under consideration. Appendices~\ref{app:shock} and~\ref{app:likelihood} verify this condition along the submodels used to vary the shock distribution and establish the corresponding lower bounds.

\section{Autoregressive processes}
\label{sec:ar}
In \eqref{common} let \(E_t=b\left(X_{t-1}\right)Z_t\), where \(b:\R\to\left\{-1,1\right\}\) is measurable with \(\E b\left(X\right)=0\). Let
\begin{equation}
 Z_t=\sum_{j=1}^p\lambda_j Z_{t-j}+U_t,\qquad U_t\overset{\mathrm{i.i.d.}}{\sim} N\left(0,s^2\right),
 \label{dgp}
\end{equation}
independently of the shocks. Assume \(p\ge1\) is fixed, all zeros of \(1-\sum_{j=1}^p\lambda_j z^j\) lie outside the unit circle and \(s^2\) makes \(\Var Z_t=1\). The shock determines the sign of the residual relative to \(Z_t\) and hence the conditional covariance of residuals at different dates.

Write \(P_b\) for this law, suppressing \(\bl=\left(\lambda_1,\ldots,\lambda_p\right)'\). For a centered function \(a\), define
\begin{equation}
 \begin{gathered}
 R_t\left(a\right)=a\left(X_t\right)b\left(X_t\right),\qquad \nu_a=\E\left[a\left(X\right)^2\right],\qquad m_a=\E\left[a\left(X\right)b\left(X\right)\right],\\
 L=\left(1-\textstyle\sum_{j=1}^p\lambda_j\right)^{-1},\quad
 A=1+\lambda_1^2,\quad D=L^2-A,\quad c=L-1-\lambda_1.
 \end{gathered}
 \label{constants}
\end{equation}
I use \(L\) in \eqref{constants} for the sum of the moving average coefficients of \(Z_t\), reserving \(L_t\) for the regression function in \eqref{common}.

\begin{theorem}[Autoregressive errors with a sign determined by the shock]
\label{th:ar}
At \(P_b\), the efficient influence function and bound for \eqref{target} at \(h=1\) are
\begin{align}
 \psi_t\left(a\right)&=\left\{R_{t-1}\left(a\right)+\lambda_1 R_t\left(a\right)+c m_a\right\}U_t,\label{wt}\\
 B\left(a\right)&=s^2\left(A\nu_a+D m_a^2\right).\label{bounds}
\end{align}
Writing \(m_0=\E\left[Xb\left(X\right)\right]\), the function in \eqref{keyK} is
\begin{equation}
 K\left(x\right)=s^2\left\{Ax+D m_0 b\left(x\right)\right\}.\label{kar}
\end{equation}
Consequently,
\begin{equation}
 \boxed{B\left(\id\right)\le B\left(a\right)\ \text{for every }a\in\A
       \quad\Longleftrightarrow\quad D\,\E\left[Xb\left(X\right)\right]=0.}
 \label{aropt}
\end{equation}
Whenever LP weights minimize the bound, the minimizer is unique.
\end{theorem}

Theorem~\ref{th:main} gives \eqref{aropt} directly from \eqref{kar}. The functions \(x\) and \(b\left(x\right)\) are linearly independent under a Gaussian distribution, so \(K\) is proportional to \(x\) precisely when the coefficient on \(b\) vanishes. The sign of \(D\) can be either positive or negative. For every \(a\in\A\),
\[
 B\left(a\right)=s^2\left\{A\left(\nu_a-m_a^2\right)+L^2m_a^2\right\}.
\]
Both terms are nonnegative since \(m_a^2\le\nu_a\). Appendix~\ref{app:ar} derives the efficient influence function in the model \(\M\) and verifies the information lower bound.

\subsection{Generic suboptimality}
\label{sec:argen}
Let \(\Lambda_p\) be the open set of stable autoregressive coefficients in \(\R^p\). Let \(\AB\) consist of the sign functions in Section~\ref{sec:ar}, identified up to \(\Phi\)-null sets and equipped with the \(L^2\left(\Phi\right)\) norm. Since the probability that \(b\) and \(\widetilde b\) differ is \(\norm{b-\widetilde b}_\Phi^2/4\), small changes in \(b\) amount to switching signs on sets of small probability.

\begin{corollary}[Autoregressive parameters and sign functions]
\label{cor:argen}
At horizon one, LP weights are suboptimal on an open dense subset of \(\Lambda_p\times\AB\). For every fixed \(b\) with \(\E\left[Xb\left(X\right)\right]\ne0\), they are suboptimal for Lebesgue-almost every \(\bl\in\Lambda_p\).
\end{corollary}

The two restrictions in \eqref{aropt} play different roles. At fixed \(b\) with \(\E\left[Xb\left(X\right)\right]=0\), LP weights are optimal throughout \(\Lambda_p\). Otherwise optimality requires the autoregressive coefficients to solve
\begin{equation}
 1-\left(1+\lambda_1^2\right)
       \left(1-\sum_{j=1}^p\lambda_j\right)^2=0.
 \label{polyar}
\end{equation}
Holding \(\lambda_2,\ldots,\lambda_p\) fixed leaves at most four possible values of \(\lambda_1\).

\subsection{Forecast errors and serial correlation}
Let \(\gamma_Z\left(k\right)=\Cov\left(Z_t,Z_{t-k}\right)\) and \(\F^Z_{t-1}=\sigma\left(Z_j:j\le t-1\right)\). The two-step forecast error of \(Z_{t+1}\) is \(U_{t+1}+\lambda_1U_t\). Thus
\begin{equation}
 s^2D=\sum_{k\in\mathbb Z}\gamma_Z\left(k\right)
       -\E\left[\left(Z_{t+1}-\E\left[Z_{t+1}\mid\F^Z_{t-1}\right]\right)^2\right].
 \label{forecast}
\end{equation}
The first term is the long-run variance of \(Z_t\). The second is the variance of its two-step forecast error. For every \(k\ne0\),
\begin{equation}
 \Cov\left(M_t\left(a\right),M_{t-k}\left(z\right)\right)=\gamma_Z\left(k\right) m_a m_z.
 \label{productcov}
\end{equation}
If \(p=1\) and \(\lambda_1=\rho\in\left(0,1\right)\), then \(\gamma_Z\left(k\right)=\rho^{|k|}\), \(s^2=1-\rho^2\) and \(D=\left(1-\rho\right)^{-2}-1-\rho^2>0\). The condition reduces to \(m_0=0\), equivalently zero serial correlation of \(X_{t-1}E_t\) at every positive lag.

For \(p=2\), take \(b\left(x\right)=\operatorname{sign}\left(x\right)\), \(\lambda_1=3/4\) and \(\lambda_2=-11/20\). The eigenvalues of the companion matrix are complex conjugates with modulus \(\sqrt{11/20}<1\). Here
\[
 L=5/4,\qquad A=25/16=L^2,\qquad m_0=\sqrt{2/\pi}.
\]
LP weights uniquely minimize the bound since \(D=0\). Yet \(\gamma_Z\left(1\right)=\lambda_1/\left(1-\lambda_2\right)=15/31\), so
\[
 \Cov\left(X_{t-1}E_t,X_{t-2}E_{t-1}\right)=30/\left(31\pi\right)>0.
\]
Serial uncorrelatedness of the LP moment is unnecessary for optimality.

\subsection{A symmetric change in the shock}
\label{sec:contrast}
Return to the AR(1) case with \(0<\rho<1\). Consider
\begin{equation}
 b_E\left(x\right)=\operatorname{sign}\left(|x|-\Phi^{-1}\left(3/4\right)\right),
 \qquad
 b_O\left(x\right)=\operatorname{sign}\left(x\right).
 \label{loadings}
\end{equation}
Set \(\operatorname{sign}\left(0\right)=1\). Each function in \eqref{loadings} equals \(1\) with probability one half. Evenness of \(b_E\) gives \(\E_\Phi\left[Xb_E\left(X\right)\right]=0\), whereas \(\E_\Phi\left[Xb_O\left(X\right)\right]=\E_\Phi\left[|X|\right]=\sqrt{2/\pi}\). Thus LP weights are optimal for \(P_{b_E}\) and suboptimal for \(P_{b_O}\). By \eqref{pairlaw} and Appendix~\ref{app:common}, the distributions of \(\left(X_t,Y_{t+h}\right)\) at all horizons and all second moments of the series cannot distinguish these cases.

For each process, I compare the LP coefficient with the average effect of a symmetric change in the shock introduced in Section~\ref{sec:evaluation}. To do so, I fix \(\delta>0\) and take
\begin{equation}
 r_\delta\left(x\right)=e^{-\delta^2/2}\frac{\sinh\left(\delta x\right)}{\delta}.
 \label{shift-score}
\end{equation}
At \(F=\Phi\), the LP weight function is \(\phi\). The transformation in \eqref{shift-score} satisfies \(\E_\Phi\left[r_\delta\left(X\right)\right]=0\) and \(\E_\Phi\left[Xr_\delta\left(X\right)\right]=1\), so \(a_{r_\delta,\Phi}=r_\delta\). It gives
\begin{equation}
 \theta_h\left(r_\delta;P\right)=
 \frac{\E_\Phi\left[g_h\left(X+\delta\right)\right]-\E_\Phi\left[g_h\left(X-\delta\right)\right]}{2\delta},
 \qquad
 \omega_\delta\left(x\right)=\frac{1}{2\delta}\int_{-\delta}^{\delta}\phi\left(x-u\right)\,\dif u.
 \label{shift-target}
\end{equation}
Thus \(\theta_h\left(r_\delta;P\right)\) measures the average effect per unit of changing the shock from \(X-\delta\) to \(X+\delta\). For general \(F\), the weights are given by \eqref{weights}.

\begin{corollary}[A symmetric change in the shock]
\label{cor:comparison}
At \(P_{b_O}\), let \(\nu_\delta=\E_\Phi\left[r_\delta\left(X\right)^2\right]\) and \(m_\delta=\E_\Phi\left[r_\delta\left(X\right)b_O\left(X\right)\right]\). Then
\begin{equation}
 \nu_\delta=\frac{\sinh\left(\delta^2\right)}{\delta^2},
 \qquad
 m_\delta=\frac{2\Phi\left(\delta\right)-1}{\delta},
 \qquad
 \nu_0=1,\quad m_0=\sqrt{2/\pi}.
 \label{shift-moments}
\end{equation}
For each fixed \(0<\rho<1\),
\begin{equation}
 B_1\left(r_\delta;P_{b_O}\right)-B_1\left(r_0;P_{b_O}\right)
 =-s^2D\frac{2}{3\pi}\delta^2+O\left(\delta^4\right),
 \qquad \delta\longrightarrow0.
 \label{improvement}
\end{equation}
Thus every sufficiently small \(\delta>0\) reduces the bound at \(P_{b_O}\). At \(P_{b_E}\), every \(\delta>0\) increases the bound.
\end{corollary}

With \(\rho=0.75\) and \(\delta=1\), the alternative reduces the bound by \(20.35\%\) at \(P_{b_O}\) and increases it by \(17.52\%\) at \(P_{b_E}\). Table~\ref{tab:bounds} reports the values obtained from \eqref{bounds} and \eqref{shift-moments}.
\begin{table}[htbp]
\centering
\caption{Efficiency bounds at horizon one for \(\rho=0.75\) and \(\delta=1\)}
\label{tab:bounds}
\medskip
\begin{tabular*}{.81\linewidth}{@{\extracolsep{\fill}}lrr@{}}
\toprule
Weight function & \(P_{b_E}\) & \(P_{b_O}\)\\
\midrule
LP weights, \(\phi\) & 0.6836 & 4.7047\\
Alternative weights, \(\omega_1\) & 0.8034 & 3.7472\\
\bottomrule
\end{tabular*}
\end{table}

\section{Random coefficient autoregressions}
\label{sec:rc}
Returning to the example in Section~\ref{sec:illustration}, I now allow the coefficient \(d\) to vary. In \eqref{common}, the shock affects the predictability of the residual through
\begin{equation}
 E_t=d\left(X_{t-1}\right)E_{t-2}+\sigma\left(X_{t-1}\right)\,U_t,
 \qquad \sigma\left(x\right)=\sqrt{1-d\left(x\right)^2},
 \label{rc}
\end{equation}
where \(U_t\) are i.i.d.\ standard normal independently of the shocks. Assume \(d\) is measurable, \(\E d\left(X\right)=0\) and \(\norm{d}_\infty<1\) (essential supremum under \(\Phi\)), choosing a representative bounded away from \(-1\) and \(1\). I denote the stationary law by \(P_d\). The lag of two makes the regressor \(E_{t-2}\) observable before the realization of \(X_{t-1}\). As a result,
\begin{equation}
 \Var\left(E_t\mid X_{t-1}\right)=1,\qquad
 \Var\left(E_t\mid\G_t\right)=\sigma^2\left(X_{t-1}\right).
 \label{conditionalvars}
\end{equation}
Thus \(\sigma^2\left(x\right)\) is the conditional innovation variance. Let \(N_t=E_t-d\left(X_{t-1}\right)E_{t-2}\), \(n_a=\E\left[a\left(X\right)d\left(X\right)\right]\), \(n_0=\E\left[Xd\left(X\right)\right]\), and \(\mu_0=\E\left[\sigma^2\left(X\right)\left(X+n_0\right)\right]\).

\begin{theorem}[Random coefficient autoregressions]
\label{th:rc}
At \(P_d\) the efficient influence function and bound at \(h=1\) are
\begin{align}
 \psi_t\left(a\right)&=\left(a\left(X_{t-1}\right)+n_a\right)N_t,\label{rcpsi}\\
 B\left(a\right)&=\E\left[\sigma^2\left(X\right)\left(a\left(X\right)+n_a\right)^2\right].\label{rcbound}
\end{align}
LP weights minimize the bound over \(\A\) if and only if
\begin{equation}
 \underbrace{\sigma^2\left(x\right)\left(x+n_0\right)+\left(d\left(x\right)-1\right)\mu_0}_{K\left(x\right)}
  = B\left(\id\right)x\quad\Phi\text{-almost everywhere}.
 \label{rcopt}
\end{equation}
If \(d\) is even, the condition simplifies to
\begin{equation}
 \boxed{B\left(\id\right)\le B\left(a\right)\ \text{for every }a\in\A
 \quad\Longleftrightarrow\quad d\left(X\right)^2\ \text{is constant almost surely}.}
 \label{even}
\end{equation}
When LP weights minimize the bound, the minimizer is unique.
\end{theorem}

For any centered \(z\), the covariance of the two efficient influence functions is
\[
 \E\left[\sigma^2\left(X\right)\left(X+n_0\right)z\left(X\right)\right]+\mu_0\E\left[d\left(X\right)z\left(X\right)\right].
\]
Subtracting the mean of the function multiplying \(z\) yields \(K\) in \eqref{rcopt}. For even \(d\), symmetry implies \(n_0=\mu_0=0\) and \(K\left(x\right)=x\sigma^2\left(x\right)\). Theorem~\ref{th:main} then requires \(\sigma^2\) to be constant almost surely. This argument uses the variance conditional on the available history in \eqref{conditionalvars}.

\subsection{Continuous and measurable coefficients}
\label{sec:rcgen}
Let \(\mathcal D\) be the class of measurable functions \(d\) with \(\E d\left(X\right)=0\) and \(\norm{d}_\infty<1\), identified up to \(\Phi\)-null sets.

\begin{corollary}[Random coefficients]
\label{cor:rcgen}
At horizon one, for any continuous \(d\in\mathcal D\),
\begin{equation}
 \boxed{B\left(\id\right)\le B\left(a\right)\text{ for every }a\in\A
       \quad\Longleftrightarrow\quad d\equiv0.}
 \label{contiff}
\end{equation}
In the full class \(\mathcal D\), the set of functions for which LP weights are suboptimal is open and dense under either the \(L^2\left(\Phi\right)\) norm or the essential supremum norm.
\end{corollary}

Continuity alone suffices for \eqref{contiff} within \(\mathcal D\). No symmetry is required. In particular, take \(d\left(x\right)=\rho\tanh x\) with \(0<|\rho|<1\). LP weights are suboptimal for every such \(\rho\), however close to zero. At \(\rho=0\) the residuals are independent and LP weights are optimal. The joint distribution in \eqref{pairlaw} is the same for all \(\rho\) at every horizon.

The argument for \eqref{contiff} uses the zeros of \(d\). If a nonzero continuous coefficient satisfied \eqref{rcopt}, it would have to change sign exactly once. The direction of that change implied by \eqref{rcopt} contradicts the sign of \(\E\left[Xd\left(X\right)\right]\). Discontinuous coefficients can avoid crossing zero. For example, \(d\left(x\right)=c\,b_E\left(x\right)\) with \(0<|c|<1\) satisfies \eqref{even}.

\subsection{The minimizing weights}

\begin{corollary}[Optimal weights]
\label{cor:optimal}
If \(d\) is even and \(x/\sigma^2\left(x\right)\) is nondecreasing, the unique minimizing transformation and the corresponding bound are
\begin{equation}
 a_*\left(x\right)=\frac{x/\sigma^2\left(x\right)}{\E\left[X^2/\sigma^2\left(X\right)\right]},\qquad
 B\left(a_*\right)=\frac{1}{\E\left[X^2/\sigma^2\left(X\right)\right]}.
 \label{best}
\end{equation}
The associated marginal effect weights are
\(\omega_*\left(u\right)=\E\left[X\1\left\{X\ge u\right\}/\sigma^2\left(X\right)\right]/\E\left[X^2/\sigma^2\left(X\right)\right]\).
\end{corollary}

\subsection{Serial correlation and LP optimality}
For every pair of centered square-integrable functions \(a,z\), Appendix~\ref{app:common} shows that
\begin{equation}
 \Cov\left(M_t\left(a\right),M_{t-k}\left(z\right)\right)=0\quad\left(k\ne0\right),\qquad
 \Omega\left(a,z\right)=\E\left[a\left(X\right)z\left(X\right)\right].
 \label{flat}
\end{equation}
These equalities hold for every \(d\) in \eqref{rc}, including \(d=0\). In particular, \(\Omega\left(a,a\right)=1+\E\left[\left(a\left(X\right)-X\right)^2\right]\) for every \(a\in\A\). LP weights uniquely minimize the long-run variance of the regression moment for all these processes.

For the numerical comparison in Section~\ref{sec:illustration}, set \(c_0=\Phi^{-1}\left(5/6\right)\) and
\begin{equation}
 d\left(x\right)=\begin{cases}
 -0.45,& |x|\le c_0,\\
  0.90,& |x|>c_0.
 \end{cases}
 \label{example}
\end{equation}
The probabilities of the two regions are \(2/3\) and \(1/3\). Thus \(\E d\left(X\right)=0\). The innovation variances are \(0.7975\) and \(0.19\), respectively. The function \(x/\sigma^2\left(x\right)\) increases within each region and jumps upward at both thresholds. With \(\pi_2=\E\left[X^2\1\left\{|X|>c_0\right\}\right]=1/3+2c_0\phi\left(c_0\right)\),
\begin{align*}
 B\left(\id\right)&=0.7975\left(1-\pi_2\right)+0.19\pi_2=0.30132\ldots,\\
 B\left(a_*\right)&=\left(\left(1-\pi_2\right)/0.7975+\pi_2/0.19\right)^{-1}=0.22082\ldots.
\end{align*}
With independent errors, \(d=0\) and \eqref{rcbound} gives \(B\left(a\right)=\E\left[a\left(X\right)^2\right]\). Thus the minimum is \(B\left(\id\right)=1\). This completes the comparison in Section~\ref{sec:illustration}.

\begin{table}[htbp]
\centering
\caption{Serial correlation of the regression moment and LP optimality}
\label{tab:four}
\medskip
\setlength{\tabcolsep}{4pt}
\begin{tabular*}{\linewidth}{@{\extracolsep{\fill}}lcc@{}}
\toprule
Process & \shortstack{Serially uncorrelated\\\(X_{t-1}E_t\)} &
\shortstack{Optimal LP\\weights}\\
\midrule
Independent errors (\(d=0\)) & Yes & Yes\\
Random coefficient in \eqref{example} & Yes & No\\
AR(1) with \(b_O\) and \(0<\rho<1\) & No & No\\
AR(2) with \(b_O\) and \(D=0\), Section~\ref{sec:ar} & No & Yes\\
\bottomrule
\end{tabular*}
\end{table}
Table~\ref{tab:four} shows that serial uncorrelatedness of the LP regression moment is neither necessary nor sufficient for optimality. Although the first two processes agree on the entire long-run covariance matrix of any finite collection of centered weighted moments, their efficiency bounds differ because of the projection in \eqref{correct}. In the random coefficient case, I obtain
\begin{equation}
 \begin{aligned}
 C_t\left(a\right)&=\left\{\left(a\left(X_t\right)+n_a\right)d\left(X_t\right)-n_a\right\}E_{t-1},\\
 \Omega\left(a,a\right)-B\left(a\right)&=\Var\left(\left(a\left(X\right)+n_a\right)d\left(X\right)\right).
 \end{aligned}
 \label{rcgap}
\end{equation}
The analogous difference for the sign model is \(\left(\nu_a-m_a^2\right)\left(1-s^2 A\right)\). Both expressions are derived in the appendix.

\section{Efficient estimation}
\label{sec:estimation}
I construct regular estimators that attain the bounds in \eqref{bounds} and \eqref{rcbound} at the respective laws. For a given function \(b\) or \(d\) and a fixed transformation \(r\), I estimate the autoregressive coefficients in \eqref{dgp}, where applicable, together with the coefficients in \(L_t\) and the moments of \(F\). Efficiency is pointwise at the law with the specified \(b\) or \(d\), and the choice of \(r\) remains fixed even when I evaluate the transformation in \eqref{best}.

Let \(\bV_t=\left(1,X_t,\ldots,X_{t-H}\right)'\) and use a coefficient vector \(\bg=\left(\gamma_{-1},\gamma_0,\ldots,\gamma_H\right)'\), with intercept \(\gamma_{-1}\). Its value at either evaluation law is \(\bg_0=\left(0,\beta_0,\ldots,\beta_H\right)'\). Define
\[
 L_t\left(\bg\right)=\bg'\bV_t,\qquad E_t^{\bg}=Y_t-L_t\left(\bg\right),\qquad
 Z_t^{\bg}=b\left(X_{t-1}\right)E_t^{\bg}.
\]
For any law \(P\) in \(\M\) write \(a=a_{r,F}\), \(m_a=\E_F\left[ab\right]\), \(n_a=\E_F\left[ad\right]\) and \(\bar d=\E_F d\). Let \(\br=\left(\varrho_1,\ldots,\varrho_p\right)'\), \(\sum_j\varrho_j\ne1\), and put \(c\left(\br\right)=\left(1-\sum_j\varrho_j\right)^{-1}-1-\varrho_1\). The two pairs of functions used for estimation are
\begin{align}
 W^b_t&=R_{t-1}\left(a\right)+\varrho_1 R_t\left(a\right)+c\left(\br\right)m_a,
 &\mathcal{U}^b_t&=Z_t^{\bg}-\sum_{j=1}^p\varrho_j Z_{t-j}^{\bg},\label{workar}\\
 W^d_t&=a\left(X_{t-1}\right)+\frac{n_a}{1-\bar d},
 &\mathcal{U}^d_t&=E_t^{\bg}-d\left(X_{t-1}\right)E_{t-2}^{\bg}.\label{workrc}
\end{align}
Superscripts indicate the construction used. Both identities below apply to the full model, including nonlinear alternatives.

\begin{lemma}[Moment identities]
\label{lem:identity}
For either pair \(\left(W_t,\mathcal{U}_t\right)\) in \eqref{workar}--\eqref{workrc}, every choice of the coefficients above and every \(P\in\M\) for which the products are integrable,
\begin{equation}
 \theta_1\left(r;P\right)-\gamma_1=\E_P\left[W_t\mathcal{U}_t\right].
 \label{identity}
\end{equation}
\end{lemma}

Estimate \(\bg\) by OLS of \(Y_t\) on \(\bV_t\). For the sign model, let \(\hat{Z}_t=b\left(X_{t-1}\right)E_t^{\boldsymbol{\hat{\gamma}}}\) and regress \(\hat{Z}_t\) on \(\left(\hat{Z}_{t-1},\ldots,\hat{Z}_{t-p}\right)\) without a constant to estimate \(\br\). Let \(\hat{F}\) be the empirical distribution of \(X_1,\ldots,X_T\) and \(\overline X=T^{-1}\sum_{t=1}^T X_t\). For example,
\[
 \hat{a}\left(x\right)=\frac{r\left(x\right)-T^{-1}\sum_{t=1}^T r\left(X_t\right)}
 {T^{-1}\sum_{t=1}^T \left(X_t-\overline X\right)r\left(X_t\right)},\qquad
 \hat{m}_a=\frac1T\sum_{t=1}^T\hat{a}\left(X_t\right)b\left(X_t\right).
\]
Use the same substitution for \(n_a\) and \(\bar d\). Denote the resulting quantities in \eqref{workar} or \eqref{workrc} by \(\hat{W}_t,\hat{\mathcal{U}}_t\). Set
\begin{equation}
 \hat{\theta}_1\left(r\right)=\hat{\gamma}_1+
   \frac1T\sum_{t=1}^T\hat{W}_t\hat{\mathcal{U}}_t,\qquad
 \hat{B}=\frac1T\sum_{t=1}^T\left(\hat{W}_t\hat{\mathcal{U}}_t\right)^2.
 \label{est}
\end{equation}
Use observed initial lags and set the estimates to zero on singular samples or if a denominator vanishes. These events have probability tending to zero.

\begin{proposition}[Attainment]
\label{prop:est}
Under Theorem~\ref{th:ar} or Theorem~\ref{th:rc}, use the corresponding pair in \eqref{est}. For each \(a=a_{r,\Phi}\in\A\),
\begin{equation}
 \sqrt T\left\{\hat{\theta}_1\left(r\right)-\theta_1\left(r;P\right)\right\}
 =\frac1{\sqrt T}\sum_{t=1}^T\psi_t\left(a\right)+o_P\left(1\right)
 \ \xrightarrow{d}\ N\left(0,B\left(a\right)\right).
 \label{al}
\end{equation}
The estimator is regular. Under each local alternative \(P_{u/\sqrt T}\) the same limit holds after centering at \(\theta_1\left(r;P_{u/\sqrt T}\right)\), and \(\hat{B}\xrightarrow{P} B\left(a\right)\) both at \(P\) and under the local alternatives.
\end{proposition}

Appendix~\ref{app:transest} gives the corresponding estimator after applying the fixed transformations of Theorem~\ref{th:perturb} to either process.

\section{Conclusion}
\label{sec:conclusion}
I have shown that the average marginal effect identified by an LP need not be the easiest to estimate. My results have three implications.

First, at a linear conditional mean, all the averages coincide, yet their efficiency bounds can differ. Theorem~\ref{th:main} gives a necessary and sufficient covariance restriction for LP optimality. Serial uncorrelatedness of the LP regression moment is neither necessary nor sufficient for this restriction.

Second, if the shock distribution can vary locally, an arbitrarily small change in the outcome equation can violate the restriction while preserving both the conditional mean and the conditional variance at the horizon of interest. Theorems~\ref{th:ar} and~\ref{th:rc} give explicit conditions in two classes of stationary processes, while corollaries~\ref{cor:argen} and~\ref{cor:rcgen} establish that, in both classes, LP weights are suboptimal on an open dense set of specifications.

Finally, the differences in precision are attainable. Proposition~\ref{prop:est} gives regular estimators that attain the bounds in both classes. As the example in Section~\ref{sec:illustration} shows, which average is easiest to estimate can depend on what the past reveals about the future outcome even when all weighted regression moments are serially uncorrelated. When the conditional mean is nonlinear, however, changing the weights may also change the economic question being answered, so that the average that is easiest to estimate need not be the one of greatest economic interest.

\clearpage
\appendix
\section{Average marginal effects and LP optimality}
\label{app:general}

\subsection{Proof of Lemma~\ref{lem:weights}}
\begin{proofsteps}
\item \emph{Integral representation.} Write \(a=a_{r,F}\). Since \(g_h\) is absolutely continuous on every bounded interval, the fundamental theorem of calculus \citep[Theorem~3.35]{Folland1999} gives \(g_h\left(x\right)-g_h\left(0\right) =\int_0^x g_h'\left(u\right)\,\dif u\) for every \(x\in\R\). The definition of \(a\) gives \(\E_F\left[a\left(X\right)\right]=0\), so
\[
 \theta_h\left(r;P\right)=\E_F\left[a\left(X\right)\left\{g_h\left(X\right)-g_h\left(0\right)\right\}\right]=\E_F\left[a\left(X\right)\int_0^X g_h'\left(u\right)\,\dif u\right].
\]
The first moment condition makes these expectations finite. By the second, the absolute integral of \(a\left(X\right)g'_h\left(u\right)\) between \(0\) and \(X\) has finite expectation. Fubini's theorem \citep[Theorem~2.37]{Folland1999} therefore gives
\[
 \theta_h\left(r;P\right)=\int_0^\infty g_h'\left(u\right)\E_F\left[a\left(X\right)\1\left\{X\ge u\right\}\right]\,\dif u - \int_{-\infty}^0 g_h'\left(u\right)\E_F\left[a\left(X\right)\1\left\{X\le u\right\}\right]\,\dif u.
\]
For \(u<0\), centering and the absence of atoms under \(F\) imply
\[
 -\E_F\left[a\left(X\right)\1\left\{X\le u\right\}\right]=\E_F\left[a\left(X\right)\1\left\{X>u\right\}\right]=\E_F\left[a\left(X\right)\1\left\{X\ge u\right\}\right].
\]
For both ranges of \(u\), substitution of \eqref{target} gives the coefficient \(\omega_{r,F}\left(u\right)\) in \eqref{weights}.

\item \emph{Nonnegativity and normalization.} Let \(X'\) be an independent copy of \(X\). For \(v\left(x\right)=\1\left\{x\ge u\right\}\) or \(v=\id\), independence gives
\[
 2\Cov_F\left(r\left(X\right),v\left(X\right)\right)=\E_F\left[\left(r\left(X\right)-r\left(X'\right)\right)\left(v\left(X\right)-v\left(X'\right)\right)\right]\ge0.
\]
Monotonicity gives the inequality. For \(v=\id\), choose \(x_1<x_2\) with \(r\left(x_1\right)<r\left(x_2\right)\). The product is strictly positive on \(\left\{X\ge x_2,X'\le x_1\right\}\), which has probability \(\left(1-F\left(x_2\right)\right)F\left(x_1\right)>0\). Thus the denominator in \eqref{weights} is positive and the numerator is nonnegative.

The same integral calculation applies to \(g_h=\id\) since \(\E_F|Xa\left(X\right)|<\infty\). Hence \(\int_\R\omega_{r,F}\left(u\right)\,\dif u=\E_F\left[Xa\left(X\right)\right]=1\).
\end{proofsteps}

\subsection{Proof of Theorem~\ref{th:main}}
\label{app:mainproof}
\begin{proofsteps}
\item \emph{Derivative of the average.} Fix \(r\) and write \(a=a_{r,F}\). Centering \(r\left(x\right)=\E_F r+\Cov_F\left(r\left(X\right),X\right)a\left(x\right)\) under \(F_\eta\) and dividing by \(\Cov_{F_\eta}\left(r\left(X\right),X\right)\) gives
\[
 a_{r,F_\eta}\left(x\right)=\frac{\Cov_F\left(r\left(X\right),X\right)} {\Cov_{F_\eta}\left(r\left(X\right),X\right)} \left(a\left(x\right)-\E_\eta\left[a\left(X\right)\right]\right).
\]
The denominator converges to \(\Cov_F\left(r\left(X\right),X\right)>0\) by the moment continuity conditions in Section~\ref{sec:diff}, so the ratio is well defined near zero and converges to one. The two normalizations \(\E_\eta\left[a_{r,F_\eta}\left(X\right)\right]=0\) and \(\E_\eta\left[Xa_{r,F_\eta}\left(X\right)\right]=1\) yield
\begin{equation}
 \begin{aligned}
 \theta_h\left(r;P_\eta\right)-\beta_h &=\E_\eta\left[a_{r,F_\eta}\left(X_t\right)\left(Y_{t+h}-\alpha_h-\beta_hX_t\right)\right]\\
 &=\frac{\Cov_F\left(r\left(X\right),X\right)} {\Cov_{F_\eta}\left(r\left(X\right),X\right)}\Cov_{P_\eta}\left(a\left(X_t\right),Y_{t+h}-\alpha_h-\beta_hX_t\right).
 \end{aligned}
 \label{fixed}
\end{equation}
At \(\eta=0\), conditioning on \(X_t\) gives
\[
 \E\left[a\left(X_t\right)\left(Y_{t+h}-\alpha_h-\beta_hX_t\right)\right]=\E_F\left[a\left(X\right)\left(g_h\left(X\right)-\alpha_h-\beta_hX\right)\right]=0.
\]
The last covariance in \eqref{fixed} is therefore zero at \(\eta=0\). By \eqref{weak} its value along the path is \(\eta D_h\left(a,\ell\right)+o\left(\eta\right)\). Multiplying by the ratio \(1+o\left(1\right)\) gives \(\theta_h\left(r;P_\eta\right)=\beta_h+\eta D_h\left(a,\ell\right)+o\left(\eta\right)\). This is why continuity of the denominator suffices.

\item \emph{Extension of the derivative.} The shock law \(F\) is a finite regular Borel measure on \(\R\), so \citet[Theorem~0.40, p.~36]{Teschl2014} implies that \(C_c^\infty\left(\R\right)\) is dense in \(L^2\left(F\right)\). For any \(z\in\HH\), choose \(f_n\in C_c^\infty\left(\R\right)\) with \(\norm{f_n-z}_F\to0\). Since \(\E_F z=0\), \(\norm{f_n-\E_F f_n-z}_F^2=\norm{f_n-z}_F^2-\left(\E_F f_n\right)^2 \le\norm{f_n-z}_F^2\longrightarrow0\). Thus centered smooth bounded functions are dense in \(\HH\). They satisfy the moment condition in \eqref{aclass}, since \(\E|X|^8<\infty\). The expression in \eqref{weak} is linear in \(z\), so the assumed linearity in the score makes \(D_h\) bilinear on its original domain. For sequences \(z_n\) in this moment domain and \(\ell_n\) in the linear span of the scores, \eqref{bounded} therefore gives
\[
 |D_h\left(z_n,\ell_n\right)-D_h\left(z_m,\ell_m\right)| \le C_P\left\{\norm{z_n-z_m}_F\norm{\ell_n}_P+\norm{z_m}_F\norm{\ell_n-\ell_m}_P\right\}.
\]
If both sequences converge, the right side tends to zero. Applying the same inequality to two different approximations of the same pair shows that the limits agree. Thus \(D_h\) extends uniquely to \(\HH\times\T\) and satisfies \eqref{bounded} there.

\item \emph{Efficient influence function.} For fixed \(z\in\HH\), the Riesz representation theorem \citep[Theorem~1.8, p.~50]{Teschl2014} applied to the bounded linear functional \(\ell\mapsto D_h\left(z,\ell\right)\) gives \eqref{adjoint}. Linearity of \(D_h\) in \(z\) and uniqueness of the representation imply that \(z\mapsto\psi_t\left(z\right)\) is linear. In particular, \(\psi_t\left(a\right)\) represents the derivative of \(\theta_h\left(r;\cdot\right)\) along every regular path. If a centered \(\varphi_t\in L^2\left(P\right)\) represents the same derivatives, then \(\ip{\varphi_t-\psi_t\left(a\right)}{\ell_t}_P=0\) first for every score and then, by continuity, for every \(\ell\in\T\). Since \(\psi_t\left(a\right)\in\T\),
\[
 \norm{\varphi_t}_P^2=\norm{\psi_t\left(a\right)}_P^2+\norm{\varphi_t-\psi_t\left(a\right)}_P^2.
\]
Thus \(\psi_t\left(a\right)\) has the smallest variance among all such functions. Applying part~\textbf{(i)} also to \(\id\) gives \(\dot\theta_h\left(r\right)-\dot\theta_h\left(\id\right)=D_h\left(a-\id,\ell\right)\). By linearity, its efficient influence function is \(\psi_t\left(a\right)-\psi_t\left(\id\right)\).

\item \emph{Joint convergence of the scores.} For scores \(\ell_{1t},\ldots,\ell_{Jt}\) of regular paths \(P_{j,\eta}\) through \(P\), define
\[
 \Delta_{jT}=\frac1{\sqrt T}\sum_{t=1}^T\ell_{jt}, \qquad \boldsymbol{\Delta}_T=\left(\Delta_{1T},\ldots,\Delta_{JT}\right)'.
\]
For fixed real coefficients \(c_1,\ldots,c_J\), the sequence \(\ell_t=\sum_{j=1}^Jc_j\ell_{jt}\) is a stationary square-integrable martingale difference with respect to \(\F_t\). The sequence \(\E\left[\ell_t^2\mid\F_{t-1}\right]\) is stationary and ergodic, being a measurable function of the stationary ergodic observed process, and has finite mean \(\E\left[\ell_t^2\right]\). The ergodic theorem \citep[Theorem~6.2.1]{Durrett2019} therefore yields
\[
 \frac1T\sum_{t=1}^T\E\left[\ell_t^2\mid\F_{t-1}\right]\xrightarrow{\mathrm{a.s.}}\E\left[\ell_t^2\right].
\]
For every \(\varepsilon>0\), stationarity also gives
\[
 \E\left[\frac1T\sum_{t=1}^T \E\left[\ell_t^2\1\left\{|\ell_t|>\varepsilon\sqrt T\right\} \mid\F_{t-1}\right]\right]=\E\left[\ell_t^2\1\left\{|\ell_t|>\varepsilon\sqrt T\right\}\right]\longrightarrow0.
\]
The last limit follows by dominated convergence \citep[Theorem~1.6.7]{Durrett2019}, with integrable bound \(\ell_t^2\). Since the conditional Lindeberg expression is nonnegative, it converges to zero in \(L^1\) and hence in probability. For the martingale difference array \(T^{-1/2}\ell_t\), take \(\F_{T,t}=\F_t\), so the nesting condition on the filtrations also holds. Corollary~3.1 of \citet[pp.~58--59]{HallHeyde} now gives
\[
 \sum_{j=1}^Jc_j\Delta_{jT}=\frac1{\sqrt T}\sum_{t=1}^T\ell_t \xrightarrow{d}N\left(0,\E\left[\ell_t^2\right]\right).
\]
By the Cram\'er--Wold device \citep[p.~16]{vdV}, this proves
\[
 \boldsymbol{\Delta}_T \xrightarrow{d}N_J\left(\boldsymbol{0},\boldsymbol{\Sigma}\right), \qquad \Sigma_{ij}=\E\left[\ell_{it}\ell_{jt}\right].
\]
The same argument applies to any finite vector of square-integrable martingale differences formed by applying a fixed function to the stationary ergodic process at each date.

\item \emph{Regularity under local alternatives.} Let \(\hat\theta_T\) be a regular estimator for which \(Z_T=\sqrt T\left\{\hat\theta_T-\theta_h\left(r;P\right)\right\}\xrightarrow{d}Z\) under \(P\), with \(\Var\left(Z\right)<\infty\). The marginal convergence of \(Z_T\) and \(\boldsymbol{\Delta}_T\) implies their joint tightness. Prohorov's theorem \citep[Theorem~2.4]{vdV} thus supplies a subsequence along which \(\left(Z_T,\boldsymbol{\Delta}_T\right) \xrightarrow{d}\left(Z,\boldsymbol{\Delta}\right)\), where \(\boldsymbol{\Delta}\sim N_J\left(\boldsymbol{0},\boldsymbol{\Sigma}\right)\).

I use a single subsequence for all \(J\) paths so that the covariance identities below hold for the same joint law of \(\left(Z,\boldsymbol{\Delta}\right)\). For the \(j\)th path, put \(d_j=D_h\left(a,\ell_j\right)\) and \(I_j=\E\left[\ell_{jt}^2\right]\). Writing \(P_{j,\eta}^{\left(T\right)}\) and \(P^{\left(T\right)}\) for the corresponding sample laws, \eqref{lan} gives, for every fixed \(u\in\R\) and along this same subsequence,
\[
 \left(Z_T,\frac{\dif P_{j,u/\sqrt T}^{\left(T\right)}} {\dif P^{\left(T\right)}}\right)\xrightarrow{d}\left(Z,\exp\left(u\Delta_j-\frac{u^2I_j}{2}\right)\right)\quad\text{under }P.
\]
Since \(\Delta_j\sim N\left(0,I_j\right)\), the limiting likelihood ratio has expectation one. Le Cam's first lemma \citep[Lemma~6.4]{vdV} therefore gives contiguity of \(P_{j,u/\sqrt T}^{\left(T\right)}\) with respect to \(P^{\left(T\right)}\). On the other hand, regularity of \(\hat\theta_T\) and the derivative established above imply
\[
 Z_T =\sqrt T\left(\hat\theta_T-\theta_h\left(r;P_{j,u/\sqrt T}\right)\right)+\sqrt T\left(\theta_h\left(r;P_{j,u/\sqrt T}\right)-\theta_h\left(r;P\right)\right)\xrightarrow{d}Z+ud_j
\]
under \(P_{j,u/\sqrt T}^{\left(T\right)}\). Le Cam's third lemma \citep[Theorem~6.6, p.~90]{vdV} gives the characteristic function of this limit in terms of the joint limit under \(P\). Thus
\[
 \E\left[\exp\left(ivZ\right)\exp\left(u\Delta_j-\frac{u^2I_j}{2}\right)\right]=\exp\left(ivud_j\right)\E\left[\exp\left(ivZ\right)\right], \qquad u,v\in\R,
\]
where \(i^2=-1\). For \(|u|\le1\) the absolute derivative of the second exponential with respect to \(u\) is bounded by \(\left(|\Delta_j|+I_j\right)e^{|\Delta_j|}\), which is integrable. Differentiating at \(u=0\) gives \(\E\left[\Delta_j e^{ivZ}\right]=ivd_j\E\left[e^{ivZ}\right]\). Since \(\E\Delta_j=0\), for \(v\ne0\) this is equivalent to
\[
 \E\left[\Delta_j\frac{\exp\left(ivZ\right)-1}{iv}\right]=d_j\E\left[\exp\left(ivZ\right)\right].
\]
The integrand on the left converges to \(Z\Delta_j\) as \(v\to0\) and is bounded in absolute value by \(|Z\Delta_j|\). In fact \(\E|Z\Delta_j|\le\left(\E Z^2 I_j\right)^{1/2}<\infty\). Dominated convergence now gives \(\Cov\left(Z,\Delta_j\right)=\E\left[Z\Delta_j\right]=d_j\).

\item \emph{Information bound on the span of the scores.} A linear combination \(\ell_t=\sum_j c_j\ell_{jt}\) need not itself be a path score. I can nevertheless combine the identities from part~\textbf{(v)}. By linearity and \eqref{adjoint},
\[
 \Cov\left(Z,\sum_j c_j\Delta_j\right)=\sum_j c_jd_j
 =\sum_j c_j\E\left[\psi_t\left(a\right)\ell_{jt}\right]
 =\ip{\psi_t\left(a\right)}{\ell_t}_P.
\]
The covariance matrix in part~\textbf{(iv)} gives \(\Var\left(\sum_j c_j\Delta_j\right)=\sum_{i,j}c_ic_j\E\left[\ell_{it}\ell_{jt}\right]=\norm{\ell}_P^2\). Cauchy--Schwarz now gives
\[
 \left|\ip{\psi_t\left(a\right)}{\ell_t}_P\right|^2\le\Var\left(Z\right)\norm{\ell}_P^2.
\]
Dividing by \(\norm{\ell}_P^2\) for each nonzero \(\ell\) gives a lower bound on \(\Var\left(Z\right)\). If \(\psi_t\left(a\right)\ne0\) in \(L^2\left(P\right)\), choose \(\ell^{\left(n\right)}\) in that span with \(\norm{\ell^{\left(n\right)}-\psi_t\left(a\right)}_P\to0\). For all sufficiently large \(n\), its norm is positive, and
\[
 \frac{\left|\ip{\psi_t\left(a\right)}{\ell_t^{\left(n\right)}}_P\right|^2}{\norm{\ell^{\left(n\right)}}_P^2} \longrightarrow \frac{\norm{\psi_t\left(a\right)}_P^4} {\norm{\psi_t\left(a\right)}_P^2}=\norm{\psi_t\left(a\right)}_P^2.
\]
For any nonzero \(\ell\), Cauchy--Schwarz also bounds the ratio above by \(\norm{\psi_t\left(a\right)}_P^2\). Thus the supremum of these lower bounds is \(\norm{\psi_t\left(a\right)}_P^2\). If \(\psi_t\left(a\right)=0\), every derivative is zero and the information bound is zero. This proves \(B\left(a\right)=\E\left[\psi_t\left(a\right)^2\right]\) in both cases. Proposition~\ref{prop:est} establishes attainment in the two applications.

\item \emph{Optimality.} For \(a\in\A\), \(q=a-\id\) belongs to \(\Q\). By linearity, expanding \(\norm{\psi_t\left(\id\right)+\varepsilon\psi_t\left(q\right)}_P^2\) gives \eqref{gap}. Taking \(\varepsilon=1\) shows that \eqref{orth} implies \eqref{minimal}, with equality precisely when \(\psi_t\left(q\right)=0\) almost surely.

For the converse, assume \eqref{minimal}. To deduce \eqref{orth} from \eqref{gap}, I need to vary \(\varepsilon\) on both sides of zero. An arbitrary \(q\in\Q\) may destroy monotonicity for every positive \(\varepsilon\). I first construct directions with bounded derivatives and then show that they are dense in \(\Q\). For \(f\in C_c^\infty\left(\R\right)\), define
\[
 q_f\left(x\right)=f\left(x\right)-\ip{1}{f}_F-x\ip{\id}{f}_F.
\]
The normalization of \(X\) gives \(\E_F q_f=0\) and \(\ip{\id}{q_f}_F=0\), so \(q_f\in\Q\). Moreover, \(q_f'\left(x\right) =f'\left(x\right)-\ip{\id}{f}_F\) is bounded, since \(f'\) is bounded and \(\E|X|<\infty\). For \(a_\varepsilon=\id+\varepsilon q_f\),
\[
 a_\varepsilon'\left(x\right)=1+\varepsilon q_f'\left(x\right)\ge1-|\varepsilon|\sup_{y\in\R}|q_f'\left(y\right)|>0
\]
whenever \(|\varepsilon|< \left(1+\sup_{y\in\R}|q_f'\left(y\right)|\right)^{-1}\). Both signs of such \(\varepsilon\) are allowed, and \(\E_F a_\varepsilon=0\) and \(\E_F\left[Xa_\varepsilon\right]=1\). Since \(a_\varepsilon\) grows at most linearly, the moment in \eqref{aclass} is bounded by \(C_{f,\varepsilon}\E\left[1+|X|^8\right]<\infty\). Taking \(r=a_\varepsilon\) therefore gives \(a_{r,F}=a_\varepsilon\), proving that \(a_\varepsilon\in\A\). By \eqref{minimal},
\[
 0\le B\left(a_\varepsilon\right)-B\left(\id\right)=2\varepsilon\ip{K}{q_f}_F+\varepsilon^2\norm{\psi_t\left(q_f\right)}_P^2.
\]
Dividing by \(|\varepsilon|\) and letting \(\varepsilon\to0\) through positive and negative values gives, respectively, \(0\le2\ip{K}{q_f}_F\) and \(0\le-2\ip{K}{q_f}_F\). Hence \(\ip{K}{q_f}_F=0\) for every such \(f\).

To extend this equality to all of \(\Q\), fix \(q\in\Q\) and choose \(f_n\in C_c^\infty\left(\R\right)\) with \(\norm{f_n-q}_F\to0\), using the density result above. The functions \(1\) and \(\id\) are orthonormal in \(L^2\left(F\right)\), and \(q_f\) is the orthogonal projection of \(f\) onto their orthogonal complement \(\Q\) \citep[Theorem~1.7, pp.~49--50]{Teschl2014}. In particular,
\[
 \norm{q_{f_n}-q}_F^2=\norm{f_n-q}_F^2 -\ip{1}{f_n}_F^2 -\ip{\id}{f_n}_F^2 \le\norm{f_n-q}_F^2\longrightarrow0.
\]
It follows that \(\left|\ip{K}{q}_F\right|\le\norm{K}_F\norm{q-q_{f_n}}_F\to0\), proving \eqref{orth}. Since \(\ip{K}{\id}_F=B\left(\id\right)\) and \(K\) is centered, its projection onto \(\Q\) is \(K-B\left(\id\right)\id\). This proves the equivalence with \eqref{eigen}.

\item \emph{Strict improvement.} If \eqref{orth} fails, the density of the functions \(q_f\) in \(\Q\) supplies an \(f\in C_c^\infty\left(\R\right)\) with \(c_f=\ip{K}{q_f}_F\ne0\) and \(b_f=\norm{\psi_t\left(q_f\right)}_P^2>0\). Indeed, \(\left|c_f\right|^2\le B\left(\id\right)b_f\) by Cauchy--Schwarz, so \(c_f\ne0\) implies \(b_f>0\) and \(\norm{q_f}_F>0\). Given any \(\varepsilon_0>0\), choose \(\varepsilon\) with sign opposite to \(c_f\) and
\[
 0<|\varepsilon|< \min\left\{\frac{1}{1+\sup_{x\in\R}|q_f'\left(x\right)|}, \frac{\varepsilon_0}{\norm{q_f}_F}, \frac{2|c_f|}{b_f} \right\}.
\]
The first restriction makes \(a_\varepsilon=\id+\varepsilon q_f\) strictly increasing, and the preceding moment calculation gives \(a_\varepsilon\in\A\). The other two restrictions give
\[
 \norm{a_\varepsilon-\id}_F =|\varepsilon|\norm{q_f}_F<\varepsilon_0,\qquad B\left(a_\varepsilon\right)-B\left(\id\right)=-2|\varepsilon||c_f|+\varepsilon^2b_f<0.
 \qedhere
\]
\end{proofsteps}

\subsection{Proof of Theorem~\ref{th:perturb}}
\label{app:perturb}
\begin{proofsteps}
\item \emph{Choosing the perturbation.} Take a regular path whose shock score \(s\) is nonzero in \(L^2\left(F\right)\). There exists a \(u\in\R\) with \(\ip{s}{\1_{\left(u,\infty\right)}}_F\ne0\). Otherwise the finite signed measure \(s\,\dif F\) would vanish on all upper half-lines. Since its total mass is zero, the sets on which it vanishes form a Dynkin system. The upper half-lines are closed under finite intersections and generate the Borel sets. The \(\pi\)-\(\lambda\) theorem \citep[Theorem~2.1.6, p.~46]{Durrett2019} would therefore give \(\int_A s\,\dif F=0\) for every Borel set \(A\). Applying this to the sets where \(s\) is positive and negative would imply \(s=0\) almost surely, a contradiction.

I smooth the indicator while keeping its nonzero inner product with the score. Let \(\Phi\) be the standard normal distribution function and \(r_n\left(x\right)=\Phi\left(n\left(x-u\right)\right)\). Since \(F\) has no atom at \(u\) and \(|sr_n|\le |s|\), dominated convergence gives
\[
 \ip{s}{r_n}_F\longrightarrow\ip{s}{\1_{\left(u,\infty\right)}}_F.
\]
Choose \(n\) large enough that the left side is nonzero. Since \(r_n\) is strictly increasing, the independent-copy argument in the proof of Lemma~\ref{lem:weights} gives \(\Cov\left(r_n\left(X\right),X\right)>0\). For \(f=a_{r_n,F}\), the centering term drops out because \(\E s=0\). Hence
\[
 \ip{f}{s}_F
 =\frac{\ip{r_n}{s}_F}{\Cov\left(r_n\left(X\right),X\right)}\ne0.
\]
The two normalizations in \eqref{target} give the remaining equalities in \eqref{fchoice}. For fixed \(n\), \(f\) and its derivative are bounded. Setting \(q=f-\id\) gives
\begin{equation}
 \E q=\ip{\id}{q}_F=0,\qquad \ip{q}{f}_F=\norm{q}_F^2=\nu_q>0.
 \label{qfacts}
\end{equation}
Indeed, \(f=q+\id\) and \(\ip{\id}{q}_F=0\) give \(\ip{q}{f}_F=\norm{q}_F^2\). If this were zero, then \(f\left(X\right)=X\) almost surely, which is impossible because \(f\) is bounded and \(X\) has full support.

\item \emph{Derivative of \(\E_{F_\eta}f\).} Keep \(f\) fixed along each path and put \(M=\sup_x|f\left(x\right)|\) and \(\mu_\eta=\E_{F_\eta}f\left(X\right)\). Then \(\mu_0=0\). For a path with score \(\ell_t=s\left(X_t\right)+S_{Y,t}\), differentiability in quadratic mean gives \(\left(\sqrt{p_\eta}-\sqrt{p_0}\right)/\eta\to s\sqrt{p_0}/2\) in \(L^2\left(\dif x\right)\), so \(\sqrt{p_\eta}\to\sqrt{p_0}\) in the same norm. Using
\[
 \frac{\mu_\eta-\mu_0}{\eta}=\int f\, \frac{\sqrt{p_\eta}-\sqrt{p_0}}{\eta} \left(\sqrt{p_\eta}+\sqrt{p_0}\right)\,\dif x
\]
and \(\left\|\sqrt{p_\eta}+\sqrt{p_0}\right\|_{L^2\left(\dif x\right)} \le2\), Cauchy--Schwarz yields
\[
 \begin{aligned}
 \left|\frac{\mu_\eta-\mu_0}{\eta}-\E\left[fs\right]\right|&\le 2M\left\| \frac{\sqrt{p_\eta}-\sqrt{p_0}}{\eta} -\frac12s\sqrt{p_0} \right\|_{L^2\left(\dif x\right)}\\
 &\quad+\frac{M}{2}\norm{s}_F \left\|\sqrt{p_\eta}-\sqrt{p_0}\right\|_{L^2\left(\dif x\right)} \longrightarrow0.
 \end{aligned}
\]
Moreover, \(f\left(X_t\right)\) is \(\G_t\)-measurable and \(\E\left[S_{Y,t}\mid\G_t\right]=0\), so \(\E\left[f\left(X_t\right)S_{Y,t}\right]=0\). Since \(\T\) is a closed linear subspace of \(L^2\left(P\right)\), the projection theorem \citep[Theorem~1.7, pp.~49--50]{Teschl2014} gives
\begin{equation}
 \dot\mu_0=\ip{f\left(X_t\right)}{\ell_t}_P=\ip{\xi_t}{\ell_t}_P, \qquad \xi_t=\Pi_{\T}f\left(X_t\right).
 \label{shockgradient}
\end{equation}
The projection preserves these inner products because every path score belongs to \(\T\). For the path used in \eqref{fchoice}, \(\dot\mu_0\ne0\), which implies \(\norm{\xi_t}_P^2>0\).

\item \emph{Transformation of the observations.} Let \(m\left(x\right)=\alpha_h+\beta_hx\), write \(j=t-h\), and set \(V_t=\left(X_{j-2}-X_{j-3}\right)/\sqrt{2}\). For fixed \(\tau\in\R\), \(c_S>0\), and bounded measurable \(k\), consider the transformation \(S\) that leaves the shocks unchanged and sets
\begin{equation}
 Y_t^S=m\left(X_j\right)+c_S\left\{Y_t-m\left(X_j\right)+\tau H_t\right\}+k\left(X_j\right)V_t.
 \label{jointmap}
\end{equation}
Taking \(c_S=1\) and \(k=0\) gives \eqref{simpleperturb}. Write \(SQ\) for the transformed law under \(Q\). All functions and coefficients in \(S\) are fixed as \(Q\) varies, including those chosen using the evaluation law \(P\).

The map is invertible, with
\[
 Y_t=m\left(X_j\right)+\frac{Y_t^S-m\left(X_j\right)-k\left(X_j\right)V_t}{c_S} -\tau H_t.
\]
Both maps are measurable and use only present and past shocks because \(h\ge0\). On the original probability space, \(\sigma\left\{\left(X_s,Y_s^S\right):s\le t-1\right\}=\sigma\left\{\left(X_s,Y_s\right):s\le t-1\right\}=\F_{t-1}\). Thus the observed past, and hence \(\G_t\) after adjoining \(X_t\), is the same in both representations. In particular, independence of each shock from the observed past is preserved. Both maps also commute with time shifts, which preserves stationarity. The inverse image of a shift-invariant event is shift-invariant, so ergodicity is preserved as well. Finally, boundedness of \(f\) and \(k\), together with the linear growth of \(m\) and \(V_t\), preserves finite second moments in both directions.

For any \(Q\in\M\), independence of the shocks across dates gives
\[
 \E_Q\left[H_t\mid X_j=x\right]=f\left(x\right)\E_{F_Q}f\left(X\right),\qquad \E_Q\left[V_t\mid X_j=x\right]=\frac{\E_{F_Q}X-\E_{F_Q}X}{\sqrt{2}}=0.
\]
The second identity holds even when the mean of the shock changes along a submodel. Taking the conditional expectation in \eqref{jointmap} therefore yields
\begin{equation}
 g_{h,SQ}\left(x\right)=m\left(x\right)+c_S\left\{g_{h,Q}\left(x\right)-m\left(x\right)+\tau f\left(x\right)\E_{F_Q}f\left(X\right)\right\}.
 \label{mapmean}
\end{equation}
Since \(m\) and \(f\) are smooth and \(c_S>0\), local absolute continuity of the conditional mean at horizon \(h\) is preserved in both directions. At \(P\), \(\E_F f=0\) and \(g_{h,P}=m\), so \(g_{h,SP}=m\).

For the other horizons, conditioning on \(X_{j-1}\) gives a smooth contribution from \(H_t\) by independence, just as in \eqref{mapmean}. Conditioning on \(X_{j-2}\) or \(X_{j-3}\) gives an affine contribution from \(k\left(X_j\right)V_t\), since then \(k\left(X_j\right)\) averages to a constant. At all other shock dates the added terms have constant conditional means. Thus a merely measurable \(k\) does not affect local absolute continuity.

For the simple perturbation at \(P\), conditioning on any single shock leaves at least one independent centered factor in \(H_t=f\left(X_j\right)f\left(X_{j-1}\right)\). Hence \(\E\left[H_t\mid X_i\right]=0\) for every integer \(i\), proving that \eqref{simpleperturb} preserves the conditional mean functions at every horizon.

\item \emph{Likelihood ratios and scores.} The initial shocks specified in Section~\ref{sec:question} include every shock required to transform the earliest observed outcome. Thus \eqref{jointmap} induces a measurable bijection \(S_T\) of the entire observed sample, including any initial outcomes. For a path \(P_\eta\), let \(\lambda_T\) be a common dominating measure for its finite-sample laws. For every measurable set \(A\),
\[
 \left(SP_\eta\right)^{\left(T\right)}\left(A\right)=\int_{S_T^{-1}\left(A\right)} \frac{\dif P_\eta^{\left(T\right)}}{\dif\lambda_T} \,\dif\lambda_T=\int_A \left(\frac{\dif P_\eta^{\left(T\right)}}{\dif\lambda_T} \circ S_T^{-1}\right)\,\dif\left(S_T\lambda_T\right).
\]
Taking the ratio of the transformed densities at \(\eta\) and zero therefore gives
\begin{equation}
 \frac{\dif\left(SP_\eta\right)^{\left(T\right)}} {\dif\left(SP\right)^{\left(T\right)}} \left(S_T\boldsymbol{\mathcal{Y}}\right)=\frac{\dif P_\eta^{\left(T\right)}}{\dif P^{\left(T\right)}} \left(\boldsymbol{\mathcal{Y}}\right),
 \label{likeratio}
\end{equation}
where \(\boldsymbol{\mathcal{Y}}\) denotes the observed sample. The shock score is unchanged, and the conditional outcome transformation is an affine bijection whose coefficients are fixed given \(\G_t\) along the path. Its conditional likelihood ratio is therefore unchanged after composition with \(S\), giving
\[
 S^S_{Y,t}\circ S=S_{Y,t},\qquad \ell_t^S\circ S=\ell_t,\qquad \E_{SP}\left[\left(\ell_t^S\right)^2\right]=\E\left[\ell_t^2\right].
\]
Equation~\eqref{likeratio} consequently preserves \eqref{lan}, including its finite-dimensional version, while equality of the conditioning histories preserves \eqref{scores}. The same argument applies to the initial observations, whose contribution to the local log likelihood ratio remains \(o_P\left(1\right)\). Applying \(S^{-1}\) proves the converse for these likelihood and score conditions.

\item \emph{Derivative after the transformation.} For a centered \(z\) in the moment domain of \eqref{weak}, the expression to be differentiated at the transformed law, written on the original probability space, is
\[
 \begin{aligned}
 &\E_\eta\left[\left(z\left(X_j\right)-\E_\eta z\left(X_j\right)\right)\left(Y_t^S-m\left(X_j\right)\right)\right]\\
 &\quad=c_S\E_\eta\left[\left(z\left(X_j\right)-\E_\eta z\left(X_j\right)\right)\left(Y_t-m\left(X_j\right)\right)\right]\\
 &\qquad\quad+c_S\tau\mu_\eta \Cov_{F_\eta}\left(z\left(X\right),f\left(X\right)\right).
 \end{aligned}
\]
The term involving \(k\) vanishes because \(\E_\eta\left[V_t\mid X_j\right]=0\). To verify continuity of the covariance, first note that differentiability in quadratic mean implies
\[
 \int_{\R}|p_\eta-p_0|\,\dif x \le 2\left\|\sqrt{p_\eta}-\sqrt{p_0}\right\|_{L^2\left(\dif x\right)} \longrightarrow0.
\]
For every \(L>0\), truncation at \(|z|=L\) gives
\[
 \left|\E_\eta\left[zf\right]-\E_F\left[zf\right]\right|\le M\left\{L\int_{\R}|p_\eta-p_0|\,\dif x+\E_\eta\left[|z|\1\left\{|z|>L\right\}\right]+\E_F\left[|z|\1\left\{|z|>L\right\}\right]\right\}.
\]
Letting \(\eta\to0\) and then \(L\to\infty\), the assumed uniform integrability of \(z\left(X\right)\) gives \(\E_\eta\left[zf\right]\to\E_F\left[zf\right]\). The same truncation applied to \(z\) alone gives \(\E_\eta z\to\E_F z=0\). Hence \(\Cov_{F_\eta}\left(z\left(X\right),f\left(X\right)\right)\to\ip{z}{f}_F\). Since \(\mu_0=0\), only the derivative of \(\mu_\eta\) enters the added term. Identifying each transformed score with its composition with \(S\), \eqref{shockgradient} gives
\begin{equation}
 D_h^S\left(z,\ell\right)=c_S\left\{D_h\left(z,\ell\right)+\tau\ip{z}{f}_F\ip{\xi_t}{\ell_t}_P\right\}.
 \label{mapderivative}
\end{equation}
In particular, \eqref{bounded} holds at \(SP\) with constant at most \(c_S\left(C_P+|\tau|\norm{f}_F\norm{\xi_t}_P\right)\). Since \(c_S>0\), solving for the original moment gives the converse. The shock moment conditions are unchanged. When \eqref{interchange} is imposed, it is preserved as well. Indeed, if \(\widetilde A_t\) is a square-integrable function of a finite block of transformed observations through date \(t\), then \(A_t=\widetilde A_t\circ S\) is a square-integrable function of a finite block of original observations through that date. Equality of the conditioning histories preserves the conditional centering requirement. For a conditionally centered \(\widetilde A_t\), the rule at \(P\) therefore gives
\[
 \left.\frac{\dif}{\dif\eta} \E_{SP_\eta}\widetilde A_t\right|_{\eta=0}=\left.\frac{\dif}{\dif\eta} \E_{P_\eta}A_t\right|_{\eta=0}=\E\left[A_tS_{Y,t}\right]=\E_{SP}\left[\widetilde A_tS^S_{Y,t}\right].
\]
Using \(S^{-1}\) gives the reverse implication. Thus \(S\) provides a bijection between all admissible paths through \(P\) and those through \(SP\).

\item \emph{Influence functions and LP optimality.} Composition with \(S\) preserves inner products, since \(\ip{\varphi\circ S}{\chi\circ S}_P=\ip{\varphi}{\chi}_{SP}\). The correspondence between scores therefore extends to their closed linear spans. Writing \(\T^S\) for the tangent space at \(SP\), I have \(\left\{\ell^S\circ S:\ell^S\in\T^S\right\}=\T\). Both \(\psi_t\left(z\right)\) and \(\xi_t\) belong to \(\T\). Equation~\eqref{mapderivative} and uniqueness in the Riesz representation theorem \citep[Theorem~1.8, p.~50]{Teschl2014} consequently give
\begin{equation}
 \psi_t^S\left(z\right)\circ S=c_S\left\{\psi_t\left(z\right)+\tau\ip{z}{f}_F\xi_t \right\}, \qquad z\in\HH.
 \label{mapif}
\end{equation}
The calculation first applies to the moment domain in \eqref{weak} and then to all of \(\HH\) by density and continuity, as in the proof of Theorem~\ref{th:main}. Since \(\ip{\id}{f}_F=1\) and \(\ip{q}{f}_F=\nu_q\) by \eqref{qfacts}, substituting in \eqref{mapif} gives
\[
 \ip{\psi^S_t\left(\id\right)}{\psi^S_t\left(q\right)}_{SP}=c_S^2 C\left(\tau\right)
\]
with \(C\) as in \eqref{poly}. Its quadratic coefficient \(\nu_q\norm{\xi_t}_P^2\) is positive by \eqref{qfacts} and \eqref{shockgradient}. Since \(c_S>0\), \eqref{orth} requires \(\tau\) to be one of at most two roots. If LP weights are optimal at \(P\), one root is zero, so every sufficiently small nonzero \(\tau\) violates \eqref{orth}. For \eqref{simpleperturb}, \(\norm{Y_t^{\left(\tau\right)}-Y_t}_P=|\tau|\norm{H_t}_P\to0\). When \(C\left(\tau\right)\ne0\), \(q=f-\id\) itself gives an improvement. Both signs of a small \(\varepsilon\) preserve strict monotonicity since \(q'\) is bounded. Choosing the sign opposite to \(C\left(\tau\right)\) makes the linear term \(2\varepsilon c_S^2C\left(\tau\right)\) in \eqref{gap} negative, and it dominates the quadratic term for sufficiently small \(|\varepsilon|\).

\item \emph{Preserving the conditional variance.} Now suppose \(\Var\left(Y_t\mid X_j\right)=\sigma^2\), where \(0<\sigma^2<\infty\), and put \(R_t=Y_t-m\left(X_j\right)\). I first scale \(R_t+\tau H_t\) so its conditional variance is at most \(\sigma^2\) and then add a multiple of \(V_t\) to make up the difference. The coefficient must account for the possible conditional covariance of \(R_t\) and \(V_t\). Define
\[
 c_\tau=\frac{\sigma}{\sigma+|\tau|M^2}, \qquad Z_{\tau,t}=c_\tau\left(R_t+\tau H_t\right).
\]
Conditional on \(X_j\), each of \(R_t\), \(H_t\), and \(V_t\) has mean zero, while \(\E\left[R_t^2\mid X_j\right]=\sigma^2\) and \(\E\left[V_t^2\mid X_j\right]=1\). By conditional Cauchy--Schwarz and \(|H_t|\le M^2\),
\[
 \E\left[Z_{\tau,t}^2\mid X_j\right]^{1/2} \le c_\tau\left(\sigma+|\tau|\E\left[H_t^2\mid X_j\right]^{1/2}\right)\le c_\tau\left(\sigma+|\tau|M^2\right)=\sigma.
\]
Choose measurable versions of
\[
 b_\tau\left(x\right)=\E\left[Z_{\tau,t}V_t\mid X_j=x\right],\qquad \Delta_\tau\left(x\right)=\sigma^2-\E\left[Z_{\tau,t}^2\mid X_j=x\right].
\]
The preceding bound implies \(\Delta_\tau\left(x\right)\ge0\) almost everywhere. Expanding the conditional second moment of \(Z_{\tau,t}+kV_t\) at \(X_j=x\) gives \(\sigma^2-\Delta_\tau\left(x\right)+2kb_\tau\left(x\right)+k^2\). Thus the two possible coefficients are
\[
 k=-b_\tau\left(x\right)\pm\sqrt{b_\tau\left(x\right)^2+\Delta_\tau\left(x\right)}.
\]
The adjustment must vanish as \(\tau\to0\). If \(b_\tau\left(x\right)>0\), the plus sign gives the smaller absolute value. If \(b_\tau\left(x\right)<0\), the minus sign does. When \(b_\tau\left(x\right)=0\), the absolute values coincide. Taking \(\operatorname{sign}\left(0\right)=1\), choose
\begin{equation}
 k_\tau\left(x\right)=\operatorname{sign}\left(b_\tau\left(x\right)\right)\left(\sqrt{b_\tau\left(x\right)^2+\Delta_\tau\left(x\right)} -|b_\tau\left(x\right)|\right),
 \label{smallroot}
\end{equation}
and set \(k_\tau=0\) on any exceptional null set. Squaring \(k_\tau+b_\tau\) in \eqref{smallroot} gives \(b_\tau^2+\Delta_\tau\), as required. Since \(\sqrt{b^2+\Delta}\le|b|+\sqrt{\Delta}\) for \(\Delta\ge0\), I have \(|k_\tau\left(x\right)|\le\sqrt{\Delta_\tau\left(x\right)}\le\sigma\). At zero, \(Z_{0,t}=R_t\) and \(\Delta_0=0\), so \(k_0=0\) almost surely.

Set \(\widetilde Y_t^{\left(\tau\right)}=m\left(X_j\right)+Z_{\tau,t}+k_\tau\left(X_j\right)V_t\). The added terms have conditional mean zero given \(X_j\). Using \(\E\left[V_t^2\mid X_j\right]=1\) and the quadratic equation satisfied by \(k_\tau\), I obtain
\[
 \E\left[\left(Z_{\tau,t}+k_\tau\left(X_j\right)V_t\right)^2 \mid X_j\right]=\sigma^2-\Delta_\tau\left(X_j\right)+2b_\tau\left(X_j\right)k_\tau\left(X_j\right)+k_\tau\left(X_j\right)^2=\sigma^2.
\]
Thus both conditional moment equalities in \eqref{preserve} hold, and \(\widetilde Y_t^{\left(0\right)}=Y_t\). Since \(c_\tau\to1\) as \(\tau\to0\),
\[
 \norm{Z_{\tau,t}-R_t}_P \le|c_\tau-1|\sigma+c_\tau|\tau|\norm{H_t}_P \longrightarrow0.
\]
Also,
\[
 \E\left[k_\tau\left(X_j\right)^2V_t^2\right]=\E\left[k_\tau\left(X_j\right)^2\right]\le\E\left[\Delta_\tau\left(X_j\right)\right]=\sigma^2-\E\left[Z_{\tau,t}^2\right]\longrightarrow0.
\]
The last limit follows from \(Z_{\tau,t}\to R_t\) in \(L^2\left(P\right)\). The triangle inequality now gives the last assertion in \eqref{preserve}. For each \(\tau\), \(c_\tau\) and \(k_\tau\) are fixed along the path in \(\eta\). Since \(\E_Q\left[V_t\mid X_j\right]=0\) for every \(Q\), the variance adjustment leaves the covariance in part~\textbf{(vi)} equal to \(c_\tau^2 C\left(\tau\right)\). Although \(c_\tau\) depends on \(\tau\), it is strictly positive for every \(\tau\). The adjusted covariance therefore vanishes at precisely the same values of \(\tau\) as \(C\left(\tau\right)\), proving both claims.
\end{proofsteps}

\subsection{Proof of Proposition~\ref{prop:cov}}
\label{app:cov}
\begin{proofsteps}
\item \emph{Projection onto the tangent space.} For each function \(w\) considered, put \(p_i\left(w\right)= \norm{\prj_t M_{t+i}\left(w\right)}_P\), \(i\ge0\). The assumed summability gives
\[
 \left\| \sum_{i=m}^{n}\prj_t M_{t+i}\left(w\right)\right\|_P \le\sum_{i=m}^{n}p_i\left(w\right)\longrightarrow0 \qquad\left(n\ge m\to\infty\right).
\]
Thus the partial sums defining \(J_t\left(w\right)\) are Cauchy in \(L^2\left(P\right)\), and completeness gives their limit. Each summand is \(\F_t\)-measurable and has conditional mean zero given \(\F_{t-1}\). Conditional expectation is an orthogonal projection in \(L^2\) \citep[Theorem~4.1.15, p.~213]{Durrett2019}, so it is continuous in that norm. Passing to the limit therefore gives \(\E\left[J_t\left(w\right)\mid\F_t\right]=J_t\left(w\right),\quad \E\left[J_t\left(w\right)\mid\F_{t-1}\right]=0\). In particular, \(J_t\left(w\right)\) is centered. For every path score \(\ell_t\), equations \eqref{scoreid} and \eqref{adjoint} imply \(\ip{J_t\left(z\right)-\psi_t\left(z\right)}{\ell_t}_P=0\). Linearity extends this equality to the linear span of the scores, and continuity of the \(L^2\) inner product extends it to its closure \(\T\). Since \(\psi_t\left(z\right)\in\T\), the projection theorem \citep[Theorem~1.7, pp.~49--50]{Teschl2014} identifies \(\Pi_\T J_t\left(z\right)=\psi_t\left(z\right)\).

\item \emph{Long-run covariance.} Projections at distinct dates are orthogonal. For \(r<s\) and square-integrable \(U,V\), \(\prj_r U\) is \(\F_r\)-measurable and hence \(\F_{s-1}\)-measurable, so
\[
 \ip{\prj_r U}{\prj_s V}_P=\E\left[\left(\prj_r U\right)\E\left[\prj_s V\mid\F_{s-1}\right]\right]=0.
\]
Apply this identity to finite partial sums of the assumed martingale decompositions of \(M_t\left(a\right)\) and \(M_{t-k}\left(z\right)\). A term projected at date \(t-i\) in the first decomposition can have nonzero covariance with a term projected at date \(t-k-j\) in the second only when \(i-j=k\). For these terms, stationarity of the observed process permits a shift by \(i\) dates, giving
\[
 \ip{\prj_{t-i}M_t\left(a\right)}{\prj_{t-i}M_{t-k}\left(z\right)}_P=\ip{\prj_t M_{t+i}\left(a\right)}{\prj_t M_{t+j}\left(z\right)}_P,\qquad i-j=k.
\]
Each term on the right has absolute value at most \(p_i\left(a\right)p_j\left(z\right)\) by Cauchy--Schwarz. The double sum of these bounds is finite by assumption. The partial sums of the martingale decompositions converge in \(L^2\), so their inner products converge as well. Using the centering of the regression moments and the absolute convergence just established, I obtain, for every \(k\in\mathbb Z\),
\[
 \Cov\left(M_t\left(a\right),M_{t-k}\left(z\right)\right)=\sum_{\substack{i,j\ge0\\i-j=k}}\ip{\prj_t M_{t+i}\left(a\right)}{\prj_t M_{t+j}\left(z\right)}_P.
\]

Each pair \(\left(i,j\right)\) contributes to one lag \(k=i-j\). The same bound thus gives absolute convergence of the sum over \(k\), and I can rearrange it as
\[
 \Omega\left(a,z\right)=\sum_{i,j\ge0}\ip{\prj_t M_{t+i}\left(a\right)}{\prj_t M_{t+j}\left(z\right)}_P=\ip{J_t\left(a\right)}{J_t\left(z\right)}_P.
\]
The last equality follows by taking \(L^2\) limits of the partial sums defining \(J_t\left(a\right)\) and \(J_t\left(z\right)\). Since \(\psi_t\left(a\right),\psi_t\left(z\right)\in\T\) and \(C_t\left(a\right),C_t\left(z\right)\in\T^\perp\), both cross terms in the last inner product vanish. Thus \(\Omega\left(a,z\right)=\ip{\psi_t\left(a\right)}{\psi_t\left(z\right)}_P+\ip{C_t\left(a\right)}{C_t\left(z\right)}_P\), proving \eqref{correct}.

\item \emph{The two components of the projection.} For the explicit expression, consider the centered square-integrable functions of \(X_t\) and the square-integrable \(\F_t\)-measurable functions with conditional mean zero given \(\G_t\). These are closed subspaces of \(L^2\left(\F_t\right)\). The first is the centered subspace of \(L^2\left(\sigma\left(X_t\right)\right)\), and the second is the kernel of the continuous conditional expectation operator given \(\G_t\). They are orthogonal because, for any \(s\) and \(S_{Y,t}\) in the respective spaces, \(\E\left[s\left(X_t\right)S_{Y,t}\right]=\E\left[s\left(X_t\right)\E\left[S_{Y,t}\mid\G_t\right]\right]=0\). Their orthogonal sum is closed and contains every score in \eqref{scores}, so it contains \(\T\). When \(\T\) contains all the functions specified in the proposition, it equals this orthogonal sum.

The conditional expectation projection property used above shows that the projection of \(J_t\left(z\right)\) onto the first space is \(\E\left[J_t\left(z\right)\mid X_t\right]\), which is centered because \(\E J_t\left(z\right)=0\). Its projection onto the second space is \(J_t\left(z\right)-\E\left[J_t\left(z\right)\mid\G_t\right]\). Indeed, this difference has conditional mean zero given \(\G_t\), while the residual \(\E\left[J_t\left(z\right)\mid\G_t\right]\) is orthogonal to every member of the second space. Since the two spaces are orthogonal, their projections add, and under this assumption
\[
 \Pi_\T J_t\left(z\right)=\E\left[J_t\left(z\right)\mid X_t\right]+J_t\left(z\right)-\E\left[J_t\left(z\right)\mid\G_t\right].
\]
Subtracting from \(J_t\left(z\right)\) proves \eqref{explicitC}. For a smaller tangent space the same calculation applies if it contains the displayed sum, since the residual is then orthogonal to every score.
\end{proofsteps}

\subsection{A sufficient condition for equation~\texorpdfstring{\eqref{scoreid}}{(\ref*{scoreid})}}
\label{app:sufficient}
Fix a centered \(z\) in \eqref{weak} and a path with score \(\ell_t\). In addition to the projection assumptions of Proposition~\ref{prop:cov}, suppose that \(\E_\eta z\left(X_{t-h}\right)\) and \(\E_\eta E_t\) are differentiable at zero, and that \(Z_T=T^{-1/2}\sum_{t=1}^T M_t\left(z\right)\) is uniformly integrable under \(P_{u/\sqrt T}\) for each fixed \(u\).

\begin{steps}
\item \emph{Derivative of the regression moment.} By independence of shocks across dates, the other regressors in \eqref{mom} have zero covariance with \(z\left(X_{t-h}\right)\) along the path. Thus the moment in \eqref{weak} is \(\E_\eta M_t\left(z\right)-\E_\eta z\left(X_{t-h}\right)\E_\eta E_t\). Both means in the product vanish at zero, so \(\E_\eta M_t\left(z\right)=\eta D_h\left(z,\ell\right)+o\left(\eta\right)\).

\item \emph{Approximation by martingale differences.} For a fixed \(j\) with \(0\le j\le T\), changing the summation index in the first sum gives
\[
 \sum_{t=1}^T\prj_{t-j}M_t\left(z\right)-\sum_{t=1}^T\prj_t M_{t+j}\left(z\right)=\sum_{r=1-j}^{0}\prj_r M_{r+j}\left(z\right)-\sum_{r=T-j+1}^{T}\prj_r M_{r+j}\left(z\right),
\]
with empty sums interpreted as zero. The \(2j\) terms on the right have distinct projection dates and are therefore orthogonal, and, by stationarity, each has norm \(p_j\left(z\right)=\norm{\prj_tM_{t+j}\left(z\right)}_P\). Consequently, \(\left\| \frac1{\sqrt T}\sum_{t=1}^T \left(\prj_{t-j}M_t\left(z\right)-\prj_t M_{t+j}\left(z\right)\right)\right\|_P=\sqrt{\frac{2j}{T}}\,p_j\left(z\right)\). For every \(j\), the normalized sums on either side of the difference each have norm \(p_j\left(z\right)\), again by orthogonality. The triangle inequality therefore bounds each normalized tail, with \(j>m\), by \(\sum_{j>m}p_j\left(z\right)\). Combining these tail bounds with the finite sums above yields, for \(T\ge m\),
\[
 \left\| Z_T-\frac1{\sqrt T}\sum_{t=1}^T J_t\left(z\right)\right\|_P \le \sum_{j=0}^{m}\sqrt{\frac{2j}{T}}\,p_j\left(z\right)+2\sum_{j>m}p_j\left(z\right).
\]
First letting \(T\to\infty\) for fixed \(m\), and then \(m\to\infty\), proves \(Z_T=\frac1{\sqrt T}\sum_{t=1}^T J_t\left(z\right)+o_{L^2\left(P\right)}\left(1\right)\).

\item \emph{Expectations under local alternatives.} Both \(J_t\left(z\right)\) and \(\ell_t\) are square-integrable martingale differences by Appendix~\ref{app:cov} and \eqref{scores}. Put \(\Delta_T=T^{-1/2}\sum_{t=1}^T\ell_t\) and \(I=\E\left[\ell_t^2\right]\). Applying the argument of Appendix~\ref{app:mainproof}, part~\textbf{(iv)}, and Slutsky's lemma \citep[Lemma~2.8]{vdV} to the approximation above gives, under \(P\),
\[
 \begin{pmatrix}
 Z_T\\
 \Delta_T
 \end{pmatrix}
 \xrightarrow{d}  N_2\left(
   \boldsymbol{0},
   \begin{pmatrix}
    \E\left[J_t\left(z\right)^2\right]
      &\ip{J_t\left(z\right)}{\ell_t}_P\\
    \ip{J_t\left(z\right)}{\ell_t}_P
      &I
   \end{pmatrix}
 \right).
\]
Write \(\left(Z,\Delta\right)\) for a pair with this limiting law. For fixed \(u\), \eqref{lan} then gives
\[
 \left(Z_T, \frac{\dif P_{u/\sqrt T}^{\left(T\right)}} {\dif P^{\left(T\right)}}\right)\xrightarrow{d} \left(Z,\exp\left(u\Delta-\frac{u^2I}{2}\right)\right)\quad\text{under }P.
\]
The limiting likelihood ratio has mean one, since \(\E\left[e^{u\Delta-u^2 I/2}\right]=1\). Le Cam's third lemma \citep[Theorem~6.6 and Example~6.7, pp.~90--91]{vdV} now identifies the limiting law of the observed statistic \(Z_T\) under the local alternatives. For every \(v\in\R\), it gives
\[
 \begin{aligned}
 \lim_{T\to\infty} \E_{u/\sqrt T}\left[\exp\left(ivZ_T\right)\right]&=\E\left[\exp\left(ivZ\right)\exp\left(u\Delta-\frac{u^2I}{2}\right)\right]\\
 &=\exp\left(ivu\,\ip{J_t\left(z\right)}{\ell_t}_P-\frac{v^2}{2}\E\left[J_t\left(z\right)^2\right]\right),
 \end{aligned}
\]
where \(i^2=-1\) and the second equality follows from joint normality of \(\left(Z,\Delta\right)\). This is the characteristic function of the normal distribution with the shifted mean, so
\[
 Z_T \xrightarrow{d} N\left(u\ip{J_t\left(z\right)}{\ell_t}_P, \E\left[J_t\left(z\right)^2\right]\right)\quad\text{under }P_{u/\sqrt T}^{\left(T\right)}.
\]
Uniform integrability gives convergence of the means to \(u\ip{J_t\left(z\right)}{\ell_t}_P\) \citep[Theorem~2.20, pp.~17--18]{vdV}. On the other hand, stationarity under \(P_\eta\) and the moment derivative established above imply
\[
 \E_{u/\sqrt T}Z_T=\frac1{\sqrt T}\sum_{t=1}^T \E_{u/\sqrt T}M_t\left(z\right)=\sqrt T\,\E_{u/\sqrt T}M_0\left(z\right)=uD_h\left(z,\ell\right)+o\left(1\right).
\]
Comparing the limits and taking \(u=1\) proves \eqref{scoreid}.
\end{steps}

\section{Properties of the sign and random coefficient models}
\label{app:common}

\subsection{Conditional distributions and covariances}
Let \(\mathcal X=\sigma\left(X_j:j\in\mathbb Z\right)\).
\begin{steps}
\item \emph{Sign model.} Stability gives the causal solution \citep[Theorem~3.1.1, pp.~85--86]{BrockwellDavis1991} \(Z_t=\sum_{j\ge0}\zeta_j U_{t-j}\), where
\[
 \sum_{j\ge0}\zeta_j z^j=\left(1-\lambda_1z-\cdots-\lambda_p z^p\right)^{-1}.
\]
The reciprocal polynomial is analytic on a disk of radius greater than one, so \(|\zeta_j|\le C R^{-j}\) for some \(R>1\). Conditional on \(\mathcal X\), \(E_t=b\left(X_{t-1}\right)Z_t\) is standard normal because \(b^2=1\) and \(Z_t\) is independent of \(\mathcal X\). For \(k\ge1\),
\[
 \E\left[E_t E_{t-k}\mid\mathcal X\right]=\gamma_Z\left(k\right)b\left(X_{t-1}\right)b\left(X_{t-k-1}\right).
\]
Averaging gives zero since \(\E b\left(X\right)=0\). Multiplying first by \(a\left(X_{t-1}\right)z\left(X_{t-k-1}\right)\) and then averaging gives \eqref{productcov}. Negative lags follow by stationarity and exchanging \(a\) and \(z\).

\item \emph{Random coefficient model.} Put \(\rho=\sup_x|d\left(x\right)|<1\) and define
\[
 D_{t,0}=1, \qquad D_{t,j}=\prod_{i=0}^{j-1}d\left(X_{t-1-2i}\right)\quad\left(j\ge1\right).
\]
Conditional on \(\mathcal X\), the terms in
\[
 E_t=\sum_{j=0}^{\infty} D_{t,j}\sigma\left(X_{t-1-2j}\right)U_{t-2j}
\]
are independent centered normal variables. The product definition gives \(D_{t,j+1}=D_{t,j}d\left(X_{t-1-2j}\right)\), so the conditional variance of term \(j\) is \(D_{t,j}^2-D_{t,j+1}^2\). For \(m>n\), summing these differences gives
\[
 \begin{aligned}
 &\E\left[\left.\left(\sum_{j=n}^{m-1} D_{t,j}\sigma\left(X_{t-1-2j}\right)U_{t-2j}\right)^2\right|\mathcal X\right]\\
 &=\sum_{j=n}^{m-1} D_{t,j}^2\left(1-d\left(X_{t-1-2j}\right)^2\right)=D_{t,n}^2-D_{t,m}^2 \le\rho^{2n}.
 \end{aligned}
\]
Thus the series converges in \(L^2\), and separating its first term verifies \eqref{rc}. Iterating that recursion \(n\) times leaves the remainder \(D_{t,n}E_{t-2n}\), whose \(L^2\) norm is at most \(\rho^n\norm{E_0}_P\) for any stationary square-integrable solution. The remainder tends to zero, so the series is the unique such solution. Its conditional variance is
\[
 \Var\left(E_t\mid\mathcal X\right)=\sum_{j=0}^{\infty} D_{t,j}^2\left(1-d\left(X_{t-1-2j}\right)^2\right)=\lim_{m\to\infty}\left(1-D_{t,m}^2\right)=1.
\]
Conditional on \(\mathcal X\), the sum of the first \(m\) terms is normal with variance \(1-D_{t,m}^2\). The conditional second moment of the omitted tail is \(D_{t,m}^2\le\rho^{2m}\). Since \(\left|e^{iux}-e^{iuy}\right|\le |u|\left|x-y\right|\), replacing the finite sum by \(E_t\) changes its conditional characteristic function by at most \(|u|\rho^m\). Hence
\[
 \E\left[e^{iuE_t}\mid\mathcal X\right]=\lim_{m\to\infty}\exp\left\{-u^2\left(1-D_{t,m}^2\right)/2\right\}=e^{-u^2/2}.
\]
This proves \(E_t\mid\mathcal X\sim N\left(0,1\right)\).

Residuals at odd lags involve disjoint sets of innovations and hence are independent conditional on \(\mathcal X\). At lag \(2k>0\), iteration gives
\[
 E_t=\sum_{j=0}^{k-1} D_{t,j}\sigma\left(X_{t-1-2j}\right)U_{t-2j}+D_{t,k}E_{t-2k}.
\]
Given \(\mathcal X\), the finite sum is independent of \(E_{t-2k}\), whose conditional variance is one. It follows that \(\E\left[E_tE_{t-2k}\mid\mathcal X\right]=D_{t,k},\quad \E\left[E_tE_{t-2k}\right]=\left(\E d\left(X\right)\right)^k=0\). For centered \(a,z\in\HH\), the same calculation gives
\[
 \E\left[M_t\left(a\right)M_{t-2k}\left(z\right)\right]=\E\left[a\left(X_{t-1}\right)D_{t,k} z\left(X_{t-2k-1}\right)\right]=\E\left[ad\right]\left(\E d\right)^{k-1}\E z=0.
\]
Here the middle factor is an empty product, equal to one, when \(k=1\). The factorization uses independence of all the shock dates appearing in the product, including the date \(t-2k-1\), which does not occur in \(D_{t,k}\). At odd lags the weighted covariance is zero because the conditional residual covariance is zero. At lag zero, \(\E\left[M_t\left(a\right)M_t\left(z\right)\right]=\E\left[a\left(X_{t-1}\right)z\left(X_{t-1}\right)\E\left[E_t^2\mid\mathcal X\right]\right]=\E\left[az\right]\). Negative lags again follow by stationarity and interchanging the two functions, proving \eqref{flat}.

\item \emph{Properties of both processes.} Both processes are functions of current and past i.i.d.\ pairs \(\left(X_t,U_t\right)\) with the same function at every date. They are stationary, and \(X_t\) is independent of the observed past. Any shift-invariant event has a shift-invariant preimage under this construction and hence probability zero or one by ergodicity of the i.i.d.\ sequence \citep[Example~6.1.5]{Durrett2019}.

In both models each \(E_t\) is independent of \(\mathcal X\) because its conditional law is constant. Adding the remaining independent Gaussian terms in \(L_{t+h}\) gives \eqref{pairlaw}. Since \(\E\left[E_t X_j\right]=0\) for every \(j\), for \(k\ge0\),
\[
 \Cov\left(X_t,Y_{t+k}\right)=\beta_k,\qquad \Cov\left(Y_t,Y_{t-k}\right)=\sum_{j=0}^{H-k}\beta_j\beta_{j+k}+\1\left\{k=0\right\},
\]
with an empty sum interpreted as zero. Future shocks are independent of current outcomes.
\end{steps}

\subsection{Variation in the shock distribution}
\label{app:shock}
\begin{steps}
\item \emph{A path with a nonzero shock score.} Take any bounded smooth increasing \(f\) with \(\E_\Phi f=0\) and \(\E_\Phi\left[Xf\left(X\right)\right]=1\), for example a normalized \(\tanh x\). Change the shock law to
\[
 \dif F_\eta=\left(1+\eta f\right)\,\dif\Phi,\qquad |\eta|\norm{f}_\infty<1,
\]
leaving the independent innovations and outcome equations unchanged. The restrictions \(\E_\Phi b=0\) or \(\E_\Phi d=0\) describe the evaluation law. They need not hold along paths in \(\M\). The stationary constructions above still apply, and the conditional law of each residual given the entire shock sequence is standard normal. At every horizon,
\[
 g_{h,\eta}\left(x\right)=\beta_h x+
      \sum_{\substack{0\le k\le H\\k\ne h}}\beta_k\E_{F_\eta}X.
\]
In particular, \(g_{h,\eta}\left(x\right)-\beta_hx\) is constant in \(x\). Multiplying by \(z\left(X_t\right)-\E_\eta z\left(X_t\right)\) and taking expectations gives zero at every \(\eta\), so the derivative in \eqref{weak} vanishes. The density ratios are at most two, so each tail expectation in Section~\ref{sec:diff} is bounded by twice the corresponding one under \(\Phi\).

\item \emph{Likelihood ratio.} Conditional on the observed shocks, the joint density of the observed outcomes is unchanged along the path. In the sign model, the vector of \(Z_t\)'s has a fixed normal distribution independent of the shocks, while the signs and all the terms in \(L_t\) are observed functions of those shocks. In the random coefficient model, the first two residuals in a consecutive observed block have opposite parity and are independent standard normal variables conditional on \(\mathcal X\). Subsequent residuals follow \eqref{rc}, whose coefficients depend only on observed shocks. Thus, once the required presample shocks are included, the conditional density in either model does not depend on the unobserved shocks, and integrating them out leaves it unchanged.

The observed likelihood ratio is therefore the product of the shock density ratios. At \(\eta=u/\sqrt T\), the finitely many presample shocks contribute \(O\left(T^{-1/2}\right)\) to its logarithm. For the remaining observations, boundedness of \(f\) makes the third-order Taylor remainder uniformly summable, giving
\[
 \sum_{t=1}^T \log\left(1+\frac{u f\left(X_t\right)}{\sqrt T}\right)=\frac{u}{\sqrt T}\sum_{t=1}^Tf\left(X_t\right)-\frac{u^2}{2T}\sum_{t=1}^Tf\left(X_t\right)^2+O\left(T^{-1/2}\right).
\]
The normalized score sum converges in distribution to \(N\left(0,\E_\Phi f^2\right)\) by the i.i.d.\ central limit theorem \citep[Theorem~3.4.1]{Durrett2019}. The sample second moment converges almost surely to \(\E_\Phi f^2\) by ergodicity. This proves \eqref{lan} with \(\ell_t=f\left(X_t\right)\) and \(S_{Y,t}=0\). The square-root expansion also gives
\[
 \int\left(\sqrt{1+\eta f\left(x\right)} -1-\frac{\eta}{2}f\left(x\right)\right)^2\dif\Phi\left(x\right)=O\left(\eta^4\right)=o\left(\eta^2\right),
\]
which verifies differentiability in quadratic mean of the shock density.

\item \emph{Conditional differentiation.} To verify \eqref{interchange}, fix a square-integrable \(A_t\) with \(\E\left[A_t\mid\G_t\right]=0\), and enlarge its finite observation block to include all shocks needed for the conditional density. If \(\mathcal I\) is the finite set of shock dates in this block, its likelihood ratio is \(R_\eta=\prod_{i\in\mathcal I} \left(1+\eta f\left(X_i\right)\right)\). Since \(f\) is bounded and \(\mathcal I\) is finite, \(\frac{R_\eta-1}{\eta} \longrightarrow\sum_{i\in\mathcal I}f\left(X_i\right)\) uniformly over the observations. The difference quotients are bounded for small \(\eta\), so multiplication by the integrable variable \(A_t\) and dominated convergence \citep[Theorem~1.6.7]{Durrett2019} give
\[
 \left.\frac{\dif}{\dif\eta}\E_\eta A_t\right|_{\eta=0}=\E\left[A_t\sum_{i\in\mathcal I}f\left(X_i\right)\right]=0.
\]
The last equality follows because every shock in the block is observed by \(\G_t\). It agrees with \(S_{Y,t}=0\), proving \eqref{interchange}.

Thus \(f\left(X_t\right)\) is an admissible score and belongs to \(\T\), so \(\xi_t=f\left(X_t\right)\) in \eqref{shockgradient}. Moreover, \(\E_\Phi\left[f^2\right]>0\), which verifies the nonzero shock score condition. The influence functions in \eqref{wt} and \eqref{rcpsi} have conditional mean zero given \(\G_t\), and hence \(\ip{\psi_t\left(z\right)}{f\left(X_t\right)}_P=0\) for every \(z\in\HH\). For \(q=f-\id\), the two normalizations of \(f\) imply \(q\in\Q\), while \(\nu_q=\norm{q}_\Phi^2>0\) because a bounded function cannot equal \(\id\) almost surely under \(\Phi\). If LP weights are optimal at the starting law, \eqref{orth} removes the constant term in \eqref{poly}, and the preceding orthogonality removes its two linear terms. Therefore,
\[
 C\left(\tau\right)=\tau^2\nu_q\E_\Phi f^2>0 \qquad\left(\tau\ne0\right).
\]
Every nonzero perturbation in Theorem~\ref{th:perturb} consequently violates \eqref{orth}. The variance adjustment in \eqref{preserve} has the same consequence because it multiplies this covariance by a strictly positive factor. These perturbations may leave the two autoregressive classes, whereas Corollaries~\ref{cor:argen} and~\ref{cor:rcgen} concern changes within the respective classes.
\end{steps}

\subsection{Proof of Lemma~\ref{lem:identity}}
\label{app:identities}
\begin{shortproof}
Fix any \(P\in\M\). Independence of shocks across dates and the two normalizations of \(a\) give
\[
 \E_P\left[a\left(X_{t-1}\right)L_t\left(\bg\right)\right]=\gamma_1,\qquad \theta_1\left(r;P\right)-\gamma_1=\E_P\left[a\left(X_{t-1}\right)E_t^{\bg}\right].
\]
\begin{steps}
\item \emph{Sign model.} For the pair in \eqref{workar}, abbreviate \(Z_t^{\bg}\) by \(Z_t\), \(R_t\left(a\right)\) by \(R_t\), and \(\mathcal U_t^b\) by \(\mathcal U_t\), and write \(\varrho_+=\sum_{j=1}^p\varrho_j\). The identity \(b^2=1\) gives \(a\left(X_{t-1}\right)E_t^{\bg}=R_{t-1}Z_t\). For \(j\ge2\), \(Z_{t-j}\) is \(\F_{t-2}\)-measurable and therefore independent of \(R_{t-1}\), which is a function of \(X_{t-1}\). Using stationarity and \(\E_P R_{t-1}=m_a\), I obtain
\begin{align}
 \E_P\left[a\left(X_{t-1}\right)E_t^{\bg}\right]
 &=\E_P\left[R_{t-1}Z_t\right]\notag\\
 &=\E_P\left[R_{t-1}\mathcal U_t\right]
   +\varrho_1\E_P\left[R_{t-1}Z_{t-1}\right]
   +\left(\varrho_+-\varrho_1\right)m_a\E_P Z_t.
 \label{arid1}
\end{align}
To evaluate the remaining lag-one term, expand \(Z_{t-1}\) using the definition of \(\mathcal U_{t-1}\). Every \(Z_{t-1-j}\) in this expansion is \(\F_{t-2}\)-measurable, while stationarity gives \(\E_P\left[R_{t-1}\mathcal U_{t-1}\right]=\E_P\left[R_t\mathcal U_t\right]\). Thus
\[
 \E_P\left[R_{t-1}Z_{t-1}\right]=\E_P\left[R_{t-1}\mathcal U_{t-1}\right]+\sum_{j=1}^p\varrho_j \E_P\left[R_{t-1}Z_{t-1-j}\right]=\E_P\left[R_t\mathcal U_t\right]+\varrho_+m_a\E_P Z_t.
\]
Also \(\E_P\mathcal U_t=\left(1-\varrho_+\right)\E_P Z_t\). Because \(\varrho_+\ne1\), substitution into \eqref{arid1} yields
\[
 \begin{aligned}
 \E_P\left[a\left(X_{t-1}\right)E_t^{\bg}\right]&=\E_P\left[\left(R_{t-1}+\varrho_1R_t\right)\mathcal U_t\right]\\
 &\quad+\frac{\varrho_1\varrho_++\varrho_+-\varrho_1} {1-\varrho_+}\,m_a\E_P\mathcal U_t\\
 &=\E_P\left[\left(R_{t-1}+\varrho_1R_t+c\left(\br\right)m_a\right)\mathcal U_t\right],
 \end{aligned}
\]
where
\[
 \frac{\varrho_1\varrho_++\varrho_+-\varrho_1} {1-\varrho_+}=\frac1{1-\varrho_+}-1-\varrho_1=c\left(\br\right).
\]
The last expectation is \(\E_P\left[W_t^b\mathcal U_t^b\right]\), proving \eqref{identity} for \eqref{workar}.

\item \emph{Random coefficient model.} For the pair in \eqref{workrc}, \(E_{t-2}^{\bg}\) is \(\F_{t-2}\)-measurable and independent of \(X_{t-1}\). The definition of \(\mathcal U_t^d\), followed by stationarity, therefore gives
\[
 \begin{aligned}
 \E_P\left[a\left(X_{t-1}\right)E_t^{\bg}\right]&=\E_P\left[a\left(X_{t-1}\right)\mathcal U_t^d\right]+\E_P\left[ad\right]\E_P E_{t-2}^{\bg}\\
 &=\E_P\left[a\left(X_{t-1}\right)\mathcal U_t^d\right]+n_a\E_P E_t^{\bg},\\
 \E_P\mathcal U_t^d &=\E_P E_t^{\bg} -\E_P d\,\E_P E_{t-2}^{\bg}=\left(1-\bar d\right)\E_P E_t^{\bg}.
 \end{aligned}
\]
Since \(|\bar d|\le\norm{d}_\infty<1\), substituting the second identity in the first gives
\[
 \theta_1\left(r;P\right)-\gamma_1=\E_P\left[\left(a\left(X_{t-1}\right)+\frac{n_a}{1-\bar d}\right)\mathcal U_t^d\right]=\E_P\left[W_t^d\mathcal U_t^d\right],
\]
which proves \eqref{identity} for \eqref{workrc}.\qedhere
\end{steps}
\end{shortproof}

\subsection{Derivatives along arbitrary paths}
\label{app:derivative}

Fix \(P=P_b\) or \(P=P_d\), a regular path \(P_\eta\) through \(P\), and a centered test function \(z\) satisfying the moment condition in \eqref{aclass}. Write \(z_\eta=z-\E_\eta z\), and keep \(\bg=\bg_0=\left(0,\beta_0,\ldots,\beta_H\right)'\), the function \(b\) or \(d\), and all recursion coefficients fixed at their values at \(P\). The innovation \(\mathcal U_t\) is then a fixed function of finitely many observations, even when the law \(P_\eta\) does not satisfy the autoregression.
\begin{steps}
\item \emph{Residual moments.} Independence of the shocks and centering of \(z_\eta\) remove all terms in \(L_t\) except \(\beta_1X_{t-1}\) from \(\E_\eta\left[z_\eta\left(X_{t-1}\right)E_t\right]\). Indeed, for \(j\ne1\) the product expectation is \(\E_\eta\left[z_\eta\left(X_{t-1}\right)X_{t-j}\right]=\E_\eta z_\eta\,\E_\eta X=0\). Thus
\[
 \E_\eta\left[z_\eta\left(X_{t-1}\right)E_t\right]=\E_\eta\left[z_\eta\left(X_{t-1}\right)\left(Y_t-\beta_1X_{t-1}\right)\right],
\]
whose derivative at zero is \(D_1\left(z,\ell\right)\) by stationarity and \eqref{weak}. The calculations in Appendix~\ref{app:identities} apply without the normalization \(\E\left[Xz\right]=1\), so they also give the exact identity
\[
 \E_\eta\left[z_\eta\left(X_{t-1}\right)E_t\right]=\E_\eta\left[W_{t,\eta}\left(z\right)\mathcal U_t\right],
\]
where the factor for the sign model is
\[
 W_{t,\eta}\left(z\right)=z_\eta\left(X_{t-1}\right)b\left(X_{t-1}\right)+\lambda_1z_\eta\left(X_t\right)b\left(X_t\right)+c\,\E_\eta\left[z_\eta b\right],
\]
and the factor for the random coefficient model is
\[
 W_{t,\eta}\left(z\right)=z_\eta\left(X_{t-1}\right)+\frac{\E_\eta\left[z_\eta d\right]}{1-\E_\eta d}.
\]

\item \emph{Continuity of the coefficients.} These factors are finite linear combinations of fixed \(\G_t\)-measurable functions. For the sign model, the functions are
\[
 1,\qquad b\left(X_{t-1}\right),\qquad b\left(X_t\right),\qquad z\left(X_{t-1}\right)b\left(X_{t-1}\right),\qquad z\left(X_t\right)b\left(X_t\right),
\]
and for the random coefficient model they are \(1\) and \(z\left(X_{t-1}\right)\). Write \(W_{t,\eta}\left(z\right)=\sum_{i=1}^{m}c_i\left(\eta\right)J_{i,t}\) for the corresponding list. Each coefficient involves expectations of bounded functions of the shocks or of products of these functions with \(z\). The truncation argument in Appendix~\ref{app:perturb}, part~\textbf{(v)}, applies with any bounded function in place of \(f\). Hence \(c_i\left(\eta\right)\to c_i\left(0\right)\). In particular, \(1-\E_\eta d\to1\).

\item \emph{Differentiation.} At the evaluation law, \(\mathcal U_t=U_t\) in the sign model and \(\mathcal U_t=N_t\) in the random coefficient model. In both cases its conditional mean given \(\G_t\) is zero. Its conditional variance is \(s^2\) in the sign model and \(\sigma^2\left(X_{t-1}\right)\le1\) in the random coefficient model, so it is bounded. Each listed \(J_{i,t}\) is square integrable, since \(z\in\HH\) and \(b\) is bounded. Therefore, for a finite constant \(C\),
\[
 \E\left[J_{i,t}\mathcal U_t\mid\G_t\right]=0, \qquad \E\left[J_{i,t}^2\mathcal U_t^2\right]\le C\E\left[J_{i,t}^2\right]<\infty.
\]
The functions \(J_{i,t}\mathcal U_t\) are fixed finite-block functions, so \eqref{interchange} applies to each of them and yields
\[
 \E_\eta\left[J_{i,t}\mathcal U_t\right]=\eta\,\E\left[J_{i,t}\mathcal U_tS_{Y,t}\right]+o\left(\eta\right).
\]
Multiplying by \(c_i\left(\eta\right)\), summing over the finite list, and using continuity of these coefficients gives
\[
 \lim_{\eta\to0} \frac1\eta \E_\eta\left[W_{t,\eta}\left(z\right)\mathcal U_t\right]=\sum_{i=1}^{m}c_i\left(0\right)\E\left[J_{i,t}\mathcal U_tS_{Y,t}\right]=\E\left[W_{t,0}\left(z\right)\mathcal U_tS_{Y,t}\right].
\]
The expectations multiplying the coefficients vanish at zero, so only continuity of the coefficients is needed. Conditioning on \(\G_t\) removes \(s\left(X_t\right)\) from the score, giving
\begin{equation}
 D_1\left(z,\ell\right)=\E\left[W_{t,0}\left(z\right)\mathcal U_tS_{Y,t}\right]=\ip{W_{t,0}\left(z\right)\mathcal U_t}{\ell_t}_P.
 \label{derivative}
\end{equation}
To identify \(W_{t,0}\left(z\right)\mathcal U_t\) as the efficient influence function, it remains to establish \(W_{t,0}\left(z\right)\mathcal U_t\in\T\). Appendices~\ref{app:ar} and~\ref{app:rc} do so by constructing paths whose scores converge to this function in \(L^2\left(P\right)\).
\end{steps}

\subsection{Likelihood calculations for the Gaussian paths}
\label{app:likelihood}
\begin{steps}
\item \emph{Conditional likelihood.} The paths in \eqref{subar} and \eqref{rclocal} leave the shock distribution fixed and shift the conditional mean of \(\mathcal U_t\) by \(\eta G_t\), where \(G_t\) is a bounded function of finitely many shocks through \(t\). At \(P\), \(\mathcal U_t\mid\G_t\sim N\left(0,\sigma_t^2\right)\), with \(\left(\mathcal U_t,\sigma_t^2\right)\) equal to \(\left(U_t,s^2\right)\) or \(\left(N_t,\sigma^2\left(X_{t-1}\right)\right)\). Write \(S_{Y,t}=G_t\mathcal U_t/\sigma_t^2\) and \(I_t=G_t^2/\sigma_t^2\). The variance is bounded away from zero, so \(I_t\) is bounded. The conditional variance stays fixed along each path. Subtracting the two normal log densities at the same observed value gives
\[
 -\frac{\left(\mathcal U_t-\eta G_t\right)^2-\mathcal U_t^2}{2\sigma_t^2}
 =\eta S_{Y,t}-\frac{\eta^2}{2}I_t.
\]
The innovation is obtained from \(Y_t\) by subtracting a known quantity given \(\G_t\) and, in the sign model, multiplying by a sign. The absolute Jacobian is one in both cases. Summing the conditional log density ratios at \(\eta=u/\sqrt T\) therefore gives
\begin{equation}
 \log\frac{\dif P_{u/\sqrt T}^{\left(T\right)}}{\dif P_0^{\left(T\right)}}=\frac{u}{\sqrt T}\sum_{t=1}^T S_{Y,t} -\frac{u^2}{2T}\sum_{t=1}^T I_t+\Lambda_{0,T}.
 \label{gausslan}
\end{equation}
Here \(\Lambda_{0,T}\) is the log likelihood ratio for the initial data.

\item \emph{Initial observations.} Include the presample shocks needed to evaluate \(L_t\) and the recursion coefficients, together with a fixed number of initial outcomes sufficient to recover the initial states. In the sign model, these states are \(p\) consecutive transformed residuals \(Z_t\). Their conditional covariance matrix \(\boldsymbol{\Sigma}\) is positive definite because any nonzero linear combination contains the innovation at its latest nonzero date with a nonzero coefficient, and that innovation has variance \(s^2>0\) and is independent of all earlier innovations. In the random coefficient model, the two initial states have opposite parity and are independent standard normal variables conditional on \(\mathcal X\), so \(\boldsymbol{\Sigma}=\boldsymbol{I}_2\). Subtracting \(L_t\), and multiplying by the signs in the first model, gives transformations of the initial outcomes with absolute Jacobian one.

Using the same shocks and Gaussian innovations at every \(\eta\), iteration of the two recursions gives, respectively,
\[
 Z_t^{\left(\eta\right)}-Z_t^{\left(0\right)}=\eta\sum_{j=0}^{\infty}\zeta_jG_{t-j},\qquad E_t^{\left(\eta\right)}-E_t^{\left(0\right)}=\eta\sum_{j=0}^{\infty}D_{t,j}G_{t-2j}.
\]
These differences are functions only of the shocks. Hence, conditional on \(\mathcal X\), the initial state vector remains normal with covariance \(\boldsymbol{\Sigma}\), while its mean changes from zero to a vector \(\boldsymbol{\delta}_\eta\). Absolute summability of \(\zeta_j\) and \(|D_{t,j}|\le\rho^j\) imply
\[
 \begin{aligned}
 \norm{\boldsymbol{\delta}_\eta} &\le C|\eta|\sup_t\norm{G_t}_\infty \sum_{j=0}^{\infty}|\zeta_j| &&\text{in the sign model},\\
 \norm{\boldsymbol{\delta}_\eta} &\le \frac{C|\eta|\sup_t\norm{G_t}_\infty}{1-\rho} &&\text{in the random coefficient model},
 \end{aligned}
\]
where \(C\) depends only on the fixed initial dimension.

For an initial realization \(\boldsymbol z\), the conditional normal log density ratio is
\[
 \boldsymbol{\delta}_\eta' \boldsymbol{\Sigma}^{-1}\boldsymbol z -\frac12 \boldsymbol{\delta}_\eta' \boldsymbol{\Sigma}^{-1}\boldsymbol{\delta}_\eta.
\]
For \(|\eta|\le1\), its absolute value is bounded by
\[
 \norm{\boldsymbol{\Sigma}^{-1}} \left(\norm{\boldsymbol{\delta}_\eta}\norm{\boldsymbol z}+\frac12\norm{\boldsymbol{\delta}_\eta}^2\right)\le C_0|\eta|\left(\norm{\boldsymbol z}+1\right),
\]
uniformly over the unobserved shock history, where the matrix norm is the operator norm. At zero, the conditional initial density has the same covariance and zero mean for every shock history. Its observed density ratio is therefore an average of the conditional density ratios over the unobserved shocks. Each ratio lies between
\[
 \exp\left(-C_0|\eta|\left(\norm{\boldsymbol z}+1\right)\right)\quad\text{and}\quad \exp\left(C_0|\eta|\left(\norm{\boldsymbol z}+1\right)\right),
\]
so the average satisfies the same bounds. The initial vector has a fixed distribution under \(P\), and consequently
\[
 \Lambda_{0,T}=O_P\left(T^{-1/2}\right)=o_P\left(1\right)
\]
for each fixed \(u\) and fixed path.

\item \emph{Local asymptotic normality.} Since \(S_{Y,t}\mid\G_t\sim N\left(0,I_t\right)\), the martingale argument in Appendix~\ref{app:mainproof}, part~\textbf{(iv)}, and ergodicity of \(I_t\) give, for \(I=\E I_t\),
\[
 \frac1{\sqrt T}\sum_{t=1}^T S_{Y,t}\xrightarrow{d}N\left(0,I\right), \qquad\frac1T\sum_{t=1}^T I_t\xrightarrow{\mathrm{a.s.}}I.
\]
Substitution in \eqref{gausslan} proves \eqref{lan}.

\item \emph{Conditional differentiation.} To verify \eqref{interchange}, fix a square-integrable finite-block function \(A_t\) with \(\E\left[A_t\mid\G_t\right]=0\). Enlarge its block to include the initial states and the shocks needed to evaluate all conditional densities through date \(t\). Let \(R_\eta\) be the likelihood ratio of the part through \(t-1\), together with \(X_t\), and let \(L_\eta\) be the final conditional density ratio. Then \(R_\eta\) is \(\G_t\)-measurable and
\[
 L_\eta=\exp\left(\eta S_{Y,t}-\frac{\eta^2}{2}I_t\right).
\]
The full block likelihood ratio is \(R_\eta L_\eta\).

On this fixed block, the initial ratio obeys the bounds already established, while each remaining conditional log density ratio is bounded in absolute value by \(C|\eta|\left(|\mathcal U_i|+1\right)\) for \(|\eta|\le1\). Thus there is a nonnegative \(Q\), consisting of one plus the norm of the initial vector and a finite sum of \(|\mathcal U_i|\), such that \(|\log R_\eta|\le C|\eta|Q\). Conditional on \(\mathcal X\), every coordinate entering \(Q\) is centered normal with a uniformly bounded variance. For such a coordinate \(V\) with conditional variance at most \(v_*\), \(\E\left[\exp\left(c|V|\right)\mid\mathcal X\right]\le2\exp\left(c^2v_*/2\right)\). Applying Hölder's inequality to the finitely many coordinates therefore gives \(\E\exp\left(cQ\right)<\infty\) for every \(c>0\). Since \(R_\eta\to1\) pointwise and \(|R_\eta-1|^2\le4\exp\left(2CQ\right)\), dominated convergence \citep[Theorem~1.6.7]{Durrett2019} yields \(\norm{R_\eta-1}_P\to0\). Including \(|\mathcal U_t|\) in the same bound also shows that \(R_\eta L_\eta\in L^2\left(P\right)\) for small \(\eta\).

The conditional normal moment generating function gives
\[
 \E\left[L_\eta\mid\G_t\right]=1, \qquad \E\left[L_\eta^2\mid\G_t\right]=\exp\left(\eta^2I_t\right), \qquad \E\left[S_{Y,t}L_\eta\mid\G_t\right]=\eta I_t.
\]
Consequently,
\[
 \begin{aligned}
 \E\left[\left.\left(\frac{L_\eta-1}{\eta}\right)^2\right|\G_t\right]&=\frac{\exp\left(\eta^2I_t\right)-1}{\eta^2}\le C,\\
 \E\left[\left.\left(\frac{L_\eta-1}{\eta}-S_{Y,t}\right)^2\right|\G_t\right]&=\frac{\exp\left(\eta^2I_t\right)-1}{\eta^2}-I_t \le C\eta^2,
 \end{aligned}
\]
with constants uniform in the conditioning variables for small \(|\eta|\), because \(I_t\) is bounded. Since \(R_\eta\) is \(\G_t\)-measurable, the first bound implies
\[
 \left\| \left(R_\eta-1\right)\frac{L_\eta-1}{\eta} \right\|_P^2=\E\left[\left(R_\eta-1\right)^2 \E\left[\left.\left(\frac{L_\eta-1}{\eta}\right)^2\right|\G_t\right]\right]\le C\norm{R_\eta-1}_P^2 \longrightarrow0.
\]
Combining this with the second bound proves
\[
 R_\eta\frac{L_\eta-1}{\eta}=\left(R_\eta-1\right)\frac{L_\eta-1}{\eta}+\frac{L_\eta-1}{\eta} \longrightarrow S_{Y,t} \quad\text{in }L^2\left(P\right).
\]
The likelihood ratio on the full block is \(R_\eta L_\eta\). In its difference from one, the term \(R_\eta-1\) depends only on \(\G_t\). Its contribution vanishes because \(\E\left[A_t\left(R_\eta-1\right)\right]=\E\left[\left(R_\eta-1\right)\E\left[A_t\mid\G_t\right]\right]=0\). Thus
\[
 \frac{\E_\eta A_t-\E A_t}{\eta}=\E\left[A_tR_\eta\frac{L_\eta-1}{\eta}\right]\longrightarrow \E\left[A_tS_{Y,t}\right]
\]
by Cauchy--Schwarz and \(A_t\in L^2\left(P\right)\). This proves \eqref{interchange} for every Gaussian path used in the two applications.
\end{steps}

\section{Autoregressive processes}
\label{app:ar}

\subsection{Proof of Theorem~\ref{th:ar}}
Fix \(a\in\HH\). Equation~\eqref{derivative} gives a function that represents the derivative along every regular path. To identify it as the efficient influence function, I must also show that it belongs to \(\T\). I do so by changing the conditional mean of the innovation. The choice of the change must satisfy two requirements. The resulting scores must converge to the proposed influence function, and the conditional means \(g_{h,\eta}\) must remain locally absolutely continuous even if \(b\) has jumps.

\begin{proofsteps}
\item \emph{Variance and continuity.} At \(P_b\), the product in \eqref{derivative} is \(W_tU_t\), where \(W_t=R_{t-1}\left(a\right)+\lambda_1 R_t\left(a\right)+c m_a\). Since \(b^2=1\), each \(R_t\left(a\right)\) has mean \(m_a\) and variance \(\nu_a-m_a^2\). The two terms \(R_{t-1}\left(a\right)\) and \(R_t\left(a\right)\) depend on independent shocks. Hence
\[
 \E W_t=\left(1+\lambda_1+c\right)m_a=Lm_a,\qquad
 \Var\left(W_t\right)=\left(1+\lambda_1^2\right)\left(\nu_a-m_a^2\right).
\]
Adding the squared mean to the variance gives
\begin{equation}
 \E W_t^2=A\left(\nu_a-m_a^2\right)+L^2m_a^2=A\nu_a+D m_a^2.
 \label{varar}
\end{equation}
The two nonnegative quantities \(\nu_a-m_a^2\) and \(m_a^2\) sum to \(\norm{a}_\Phi^2\). Bounding their coefficients in \eqref{varar} and using \(\E\left[U_t^2\mid\G_t\right]=s^2\) gives
\[
 s^2\min\left(A,L^2\right)\norm{a}_\Phi^2\le\E\left[W_t^2U_t^2\right]=s^2\E W_t^2\le s^2\max\left(A,L^2\right)\norm{a}_\Phi^2.
\]
The upper bound and Cauchy--Schwarz in \eqref{derivative} give \eqref{bounded} on the span of the scores. They also extend \eqref{derivative} to every \(a\in\HH\) by continuity. The lower bound is strictly positive for \(a\ne0\), since \(A\ge1\), \(s^2>0\) and stability implies \(L\ne0\).

\item \emph{Changing the innovation mean.} A shift of the conditional mean by \(\eta s^2G_{n,t}\) gives the normal score \(G_{n,t}U_t\) at zero. To approximate \(W_tU_t\), I therefore choose \(G_{n,t}\) close to \(W_t\). Replacing \(ab\) in \(W_t\) by a bounded measurable function \(v_n\), to be chosen below, gives
\begin{equation}
 \mu_n=\E v_n,\qquad G_{n,t}=v_n\left(X_{t-1}\right)+\lambda_1v_n\left(X_t\right)+c\mu_n.
 \label{pathsar}
\end{equation}
Keep the joint law of the shocks and innovations fixed and consider
\begin{equation}
 Z_t=\sum_{j=1}^p\lambda_j Z_{t-j}+\eta s^2 G_{n,t}+U_t, \qquad Y_t=L_t+b\left(X_{t-1}\right)Z_t.
 \label{subar}
\end{equation}
Using the causal coefficients \(\zeta_j\) established in Appendix~\ref{app:common}, its solution is
\[
 Z_t =\sum_{j=0}^{\infty}\zeta_jU_{t-j}+\eta s^2\sum_{j=0}^{\infty}\zeta_j \left\{v_n\left(X_{t-j-1}\right)+\lambda_1v_n\left(X_{t-j}\right)+c\mu_n \right\}.
\]
For fixed \(n\), the second series is bounded in absolute value by \(|\eta|s^2\sup_t\norm{G_{n,t}}_\infty\sum_{j\ge0}|\zeta_j|\), which is finite by stability. The first series is the original Gaussian process. The solution thus has finite moments of every order. As in Appendix~\ref{app:common}, it is a function of current and past i.i.d.\ pairs, so it is stationary and ergodic. The past depends only on earlier pairs, which preserves independence of \(X_t\) and \(\F_{t-1}\).

\item \emph{Effect on the conditional means.} I first determine which function of \(v_n\) must be smooth. Matching coefficients in the reciprocal polynomial gives \(\zeta_0=1\) and \(\zeta_1=\lambda_1\). Evaluating it at one gives \(\sum_{j\ge0}\zeta_j=L\). By \eqref{pathsar}, \(\E G_{n,t}=\left(1+\lambda_1+c\right)\mu_n=L\mu_n\). Absolute summability then gives \(\E_\eta Z_t=\eta s^2 L^2\mu_n\).

In the second series, \(X_{t-1}\) occurs only at \(j=0\) in \(v_n\left(X_{t-j-1}\right)\) and at \(j=1\) in \(v_n\left(X_{t-j}\right)\). Its combined coefficient inside the sum is \(\zeta_0+\lambda_1\zeta_1=A\). Separating these terms gives
\[
 Z_t=\eta s^2A v_n\left(X_{t-1}\right)+Q_t, \qquad \E_\eta Q_t=\eta s^2\left(L^2-A\right)\mu_n=\eta s^2D\mu_n,
\]
where \(Q_t\) depends only on the other shocks and the innovations. In particular, \(Q_{t+1}\) is independent of \(X_t\). Since \(\E_\eta\left[L_{t+1}\mid X_t=x\right]=\beta_1x\),
\[
 g_{1,\eta}\left(x\right)-\beta_1x=\E_\eta\left[E_{t+1}\mid X_t=x\right]=\eta s^2 b\left(x\right)\left(Av_n\left(x\right)+D\mu_n\right).
\]
For \(h\ne1\), \(X_{t+h-1}\) is distinct from \(X_t\) and independent of the pair \(\left(Q_{t+h},X_t\right)\). Thus for every \(h\ge0\) other than one,
\[
 \E_\eta\left[E_{t+h}\mid X_t\right]=\eta s^2 A\E\left[bv_n\right]+\E b\,\E_\eta\left[Q_{t+h}\mid X_t\right]=\eta s^2 A\E\left[bv_n\right].
\]
The last equality uses \(\E b=0\). Only the change at horizon one can depend on \(x\).

\item \emph{Choosing \(v_n\).} If \(v_n=ab\), the function multiplying \(\eta s^2\) at horizon one would be \(b\left(Aab+Dm_a\right)=Aa+Dm_ab\). This function need not be smooth. It is centered and square integrable, so Appendix~\ref{app:mainproof}, part~\textbf{(ii)}, gives smooth bounded centered functions \(z_n\) converging to \(z=Aa+Dm_ab\) in \(L^2\left(\Phi\right)\).

I now solve \(b\left(Av_n+D\mu_n\right)=z_n\) subject to \(\mu_n=\E v_n\). Multiplying by \(b\) and taking expectations yields \(\E\left[bz_n\right]=\left(A+D\right)\mu_n=L^2\mu_n\). Since \(L\ne0\) and \(A>0\), take
\[
 \mu_n=\frac{\E\left[bz_n\right]}{L^2},\qquad
 v_n\left(x\right)=\frac{b\left(x\right)z_n\left(x\right)-D\mu_n}{A}.
\]
This \(v_n\) is bounded. Its mean is \(\left(L^2-D\right)\mu_n/A=\mu_n\), as required in \eqref{pathsar}. Also, \(\E\left[bv_n\right]=\left(\E z_n-D\mu_n\E b\right)/A=0\). Substitution in part~\textbf{(iii)} gives
\[
 g_{1,\eta}\left(x\right)=\beta_1x+\eta s^2 z_n\left(x\right),\qquad
 g_{h,\eta}\left(x\right)=\beta_hx\quad\left(h\ne1\right).
\]
Thus the conditional means are locally absolutely continuous at every horizon. The shock distribution remains \(\Phi\), so the shock moment and uniform integrability conditions in Section~\ref{sec:diff} are unchanged.

\item \emph{Convergence of the scores.} For each fixed \(n\), \(G_{n,t}\) is bounded and depends on just two observed shocks. Appendix~\ref{app:likelihood} therefore applies with \(\mathcal U_t=U_t\), \(G_t=s^2G_{n,t}\), and \(\sigma_t^2=s^2\). It verifies \eqref{lan}, the negligible contribution of the initial observations, and \eqref{interchange}. The score and its information are
\[
 \ell_{n,t}=G_{n,t}U_t, \qquad I_n=\E\left[\ell_{n,t}^2\right]=s^2\E\left[G_{n,t}^2\right].
\]
Since \(\E\left[bz\right]=\left(A+D\right)m_a=L^2m_a\), Cauchy--Schwarz gives \(|\mu_n-m_a|\le\norm{z_n-z}_\Phi/L^2\to0\). Subtracting \(Aab=bz-Dm_a\) from \(Av_n=bz_n-D\mu_n\) gives
\[
 \norm{v_n-ab}_\Phi \le \frac{\norm{z_n-z}_\Phi+|D|\,|\mu_n-m_a|}{A} \longrightarrow0.
\]
Consequently,
\[
 \norm{G_{n,t}-W_t}_P \le \left(1+|\lambda_1|\right)\norm{v_n-ab}_\Phi+|c|\,|\mu_n-m_a| \longrightarrow0.
\]
Independence of \(U_t\) and the shocks gives
\[
 \norm{\ell_{n,t}-W_tU_t}_P^2=s^2\norm{G_{n,t}-W_t}_P^2 \longrightarrow0.
\]
The scores belong to \(\T\), so their limit \(W_tU_t\) belongs to \(\T\) as well. By \eqref{derivative} it represents the derivative along every path. Uniqueness in \eqref{adjoint} now proves \eqref{wt}. By Theorem~\ref{th:main}, its variance \(s^2\E W_t^2\) is the bound in \eqref{bounds}.

For \(a=a_{r,\Phi}\in\A\), I can also recover the bound from the scalar paths. The shock law is fixed, so \(a\) is fixed along each path. Integrating the conditional mean in part~\textbf{(iv)} against \(a\) gives
\[
 \dot\theta_n=\left.\frac{\dif}{\dif\eta}\theta_1\left(r;P_\eta\right)\right|_{\eta=0}
 =s^2\ip{a}{z_n}_\Phi\longrightarrow s^2\ip{a}{z}_\Phi=s^2\left(A\nu_a+D m_a^2\right).
\]
The convergence follows from \(\left|\ip{a}{z_n-z}_\Phi\right|\le\norm{a}_\Phi\norm{z_n-z}_\Phi\). Convergence of the scores in \(L^2\left(P\right)\) gives \(I_n\to s^2\E W_t^2\), the same limit. It is positive by part~\textbf{(i)} since \(1=\ip{\id}{a}_\Phi\le\norm{a}_\Phi\). Thus \(I_n>0\) for all sufficiently large \(n\). Applying the information inequality at each such fixed \(n\) and then letting \(n\to\infty\) gives \(\dot\theta_n^2/I_n\to B\left(a\right)\).

\item \emph{LP optimality.} For \(z\in\HH\), the covariance of \(R_t\left(\id\right)\) and \(R_t\left(z\right)\) is \(\E\left[Xz\left(X\right)\right]-m_0\E\left[bz\right]\), since \(b^2=1\). Terms at different dates have zero covariance by independence. The mean of \(W_t\) is \(Lm_a\) by part~\textbf{(i)}. Adding the product of the means to the covariance and using \(\E\left[U_t^2\mid\G_t\right]=s^2\) gives
\[
 \begin{aligned}
 \ip{\psi_t\left(\id\right)}{\psi_t\left(z\right)}_P&=s^2\left\{A\left(\E\left[Xz\left(X\right)\right]-m_0\E\left[bz\right]\right)+L^2m_0\E\left[bz\right]\right\}\\
 &=s^2\left\{A\ip{\id}{z}_\Phi+Dm_0\ip{b}{z}_\Phi\right\}.
 \end{aligned}
\]
Both \(b\) and \(\id\) are centered, so the last line is the inner product of \(z\) with the centered function in \eqref{kar}. Using \(\nu_{\id}=1\) in \eqref{bounds} gives
\[
 K\left(x\right)-B\left(\id\right)x=s^2 Dm_0\left(b\left(x\right)-m_0x\right).
\]
If \(Dm_0=0\), \eqref{eigen} holds. Conversely, if \(Dm_0\ne0\), \eqref{eigen} would require \(|m_0X|=1\) almost surely, since \(|b|=1\). The normal law assigns probability zero to the two possible values of \(X\). This proves \eqref{aropt}.

\item \emph{Uniqueness.} Suppose LP weights are optimal and \(B\left(a\right)=B\left(\id\right)\) for some \(a\in\A\). By the equality condition in Theorem~\ref{th:main}, \(\psi_t\left(a-\id\right)=0\) almost surely. Since \(a-\id\) is centered, part~\textbf{(i)} gives
\[
 0=\E\left[\psi_t\left(a-\id\right)^2\right]\ge s^2\min\left(A,L^2\right)\norm{a-\id}_\Phi^2.
\]
The coefficient is strictly positive. Hence \(a=\id\) \(\Phi\)-almost everywhere.
\end{proofsteps}

\subsection{Proof of Corollary~\ref{cor:argen}}
\begin{shortproof}
The complement of the optimal set in \eqref{aropt} is
\[
 \left\{\bl\in\Lambda_p:D\left(\bl\right)\ne0\right\} \ \times\ \left\{b\in\AB:\E\left[Xb\left(X\right)\right]\ne0\right\}.
\]
\begin{steps}
\item \emph{Autoregressive coefficients.} Stability excludes \(\sum_j\lambda_j=1\), so \(D\) is continuous on \(\Lambda_p\) and \(D=0\) is equivalent to \eqref{polyar}. For fixed \(\lambda_2,\ldots,\lambda_p\), the left side of \eqref{polyar} is a polynomial of degree four in \(\lambda_1\) with leading coefficient \(-1\). Its zero set has at most four points. For \(p=1\) this already proves the measure statement. For \(p>1\), integrating the indicator of the zero set first over \(\lambda_1\) and then over the remaining coordinates gives Lebesgue measure zero by Tonelli's theorem \citep[Theorem~1.7.2]{Durrett2019}. Every nonempty relatively open subset of \(\Lambda_p\) contains a Euclidean ball of positive measure. Thus the first factor is open and dense.

\item \emph{Sign functions.} By Cauchy--Schwarz, \(b\mapsto \E\left[Xb\left(X\right)\right]\) is continuous in \(L^2\left(\Phi\right)\). Hence the second factor is relatively open. To prove density, fix \(b\in\AB\) with \(\E\left[Xb\left(X\right)\right]=0\) and \(\varepsilon>0\). Each set \(B_\pm=\left\{x:b\left(x\right)=\pm1\right\}\) has probability \(1/2\) because \(\E b=0\).

There exist two bounded intervals \(I_+\) and \(I_-\), separated by a positive distance, such that \(\Phi\left(B_+\cap I_+\right)>0\) and \(\Phi\left(B_-\cap I_-\right)>0\). Indeed, independent draws from the respective conditional distributions on \(B_+\) and \(B_-\) are unequal almost surely, since both conditional distributions are atomless. At least one of the two strict orderings therefore has positive probability. Each ordering is a countable union of products of separated intervals with rational endpoints, so at least one such product has positive probability, giving the required intervals.

Choose
\[
 0<\delta< \min\left\{\Phi\left(B_+\cap I_+\right), \Phi\left(B_-\cap I_-\right), \frac{\varepsilon^2}{8} \right\}.
\]
There are measurable subsets \(A_+\subseteq B_+\cap I_+\) and \(A_-\subseteq B_-\cap I_-\) with \(\Phi\left(A_+\right)=\Phi\left(A_-\right)=\delta\). To see this directly, the functions \(x\longmapsto \Phi\left(B_\pm\cap I_\pm\cap\left(-\infty,x\right]\right)\) are continuous, because their increments are bounded by the corresponding increments of the continuous distribution function \(\Phi\). Each runs from zero to \(\Phi\left(B_\pm\cap I_\pm\right)\), so a suitable cutoff gives a subset of mass \(\delta\). Put \(\widetilde b=b-2\1_{A_+}+2\1_{A_-}\). Reversing the signs on these two sets preserves the mean and gives \(\norm{\widetilde b-b}_\Phi^2=4\left(2\delta\right)=8\delta\). Using \(\E\left[Xb\left(X\right)\right]=0\), the change in the other moment is
\[
 \begin{aligned}
 \E\left[X\widetilde b\left(X\right)\right]&=2\E\left[X\1\left\{X\in A_-\right\}\right]-2\E\left[X\1\left\{X\in A_+\right\}\right]\\
 &=2\delta\left\{\E\left[X\mid X\in A_-\right]-\E\left[X\mid X\in A_+\right]\right\} \ne0.
 \end{aligned}
\]
The inequality follows because the two conditional distributions are supported in separated intervals, so their means are strictly ordered. Thus \(\widetilde b\in\AB\) belongs to the second factor and lies within \(\varepsilon\) of \(b\), proving its density. The product of these two open dense sets is open and dense.\qedhere
\end{steps}
\end{shortproof}

\subsection{Forecast error variance and the regression moments}
\begin{steps}
\item \emph{Long-run variance and forecast errors.} The causal representation from Appendix~\ref{app:common} gives, for every \(k\in\mathbb Z\), \(\gamma_Z\left(k\right)=s^2\sum_{j=0}^{\infty}\zeta_j\zeta_{j+|k|}\). Absolute summability of \(\zeta_j\) implies
\[
 \sum_{k\in\mathbb Z}|\gamma_Z\left(k\right)| \le s^2\sum_{i,j\ge0}|\zeta_i\zeta_j|=s^2\left(\sum_{j=0}^{\infty}|\zeta_j|\right)^2<\infty.
\]
Fubini's theorem \citep[Theorem~1.7.2]{Durrett2019}, applied to these absolutely summable terms with counting measure, therefore permits rearranging the double series. Since \(\sum_{j\ge0}\zeta_j=L\),
\[
 \sum_{k\in\mathbb Z}\gamma_Z\left(k\right)=s^2\sum_{i,j\ge0}\zeta_i\zeta_j=s^2\left(\sum_{j=0}^{\infty}\zeta_j\right)^2=s^2L^2.
\]
At \(P_b\) the observations recover \(Z_j=b\left(X_{j-1}\right)\left(Y_j-L_j\right)\) and \(U_j=Z_j-\sum_{i=1}^p\lambda_i Z_{j-i}\). Conversely, the causal representation recovers \(Y_j\) from current and past shocks and innovations. Thus \(\F_t=\sigma\left(X_j,U_j:j\le t\right)\) up to null sets. Using \(\zeta_0=1\) and \(\zeta_1=\lambda_1\), write
\[
 Z_{t+1}=U_{t+1}+\lambda_1U_t+\sum_{j=2}^{\infty}\zeta_jU_{t+1-j}.
\]
The last sum is measurable with respect to \(\F_{t-1}^Z\), and the first two innovations are independent of that sigma-field and centered. Hence
\[
 Z_{t+1} -\E\left[Z_{t+1}\mid\F_{t-1}^Z\right]=U_{t+1}+\lambda_1U_t,\qquad \E\left[\left(Z_{t+1}-\E\left[Z_{t+1}\mid\F_{t-1}^Z\right]\right)^2\right]=s^2A.
\]
Subtracting this variance from the long-run variance \(s^2L^2\) gives \(s^2D\), proving \eqref{forecast}. In the AR(2) example, multiplying \eqref{dgp} by \(Z_{t-1}\) and taking expectations gives \(\gamma_Z\left(1\right)=\lambda_1+\lambda_2\gamma_Z\left(1\right)\), so \(\gamma_Z\left(1\right)=15/31\). With \(m_0^2=2/\pi\), equation~\eqref{productcov} gives \(30/\left(31\pi\right)\).

\item \emph{Forecast revisions.} To compute the projections in \eqref{project}, let
\[
 P_t^Z=\E\left[Z_{t+1}\mid\F_{t-1}\right]=\sum_{j=2}^{\infty}\zeta_jU_{t+1-j}.
\]
The equality follows from the filtration identities above and independence of the shocks and innovations. This forecast is centered, independent of \(X_t\), and has variance \(\Var\left(P_t^Z\right)=1-s^2A\), because \(P_t^Z\) and the forecast error \(U_{t+1}+\lambda_1U_t\) are independent and their sum has variance one.

For a centered \(a\in\HH\), write \(M_t\left(a\right)=R_{t-1}\left(a\right)Z_t\). The factor \(R_{t-1}\left(a\right)\) is already observed at \(t-1\), so the new innovation in \(M_t\left(a\right)\) at date \(t\) is \(R_{t-1}\left(a\right)U_t\). For the next moment, conditioning on the two successive information sets gives
\[
 \E\left[M_{t+1}\left(a\right)\mid\F_t\right]=R_t\left(a\right)\left(P_t^Z+\lambda_1U_t\right),\qquad \E\left[M_{t+1}\left(a\right)\mid\F_{t-1}\right]=m_aP_t^Z.
\]
For \(j\ge2\), the shock in \(R_{t+j-1}\left(a\right)\) is independent of \(\F_t\) and of the entire \(Z\) process, so it can be replaced by its mean \(m_a\) in both conditional expectations. In \(Z_{t+j}=\sum_{i\ge0}\zeta_iU_{t+j-i}\), the terms with \(i>j\) are known at \(t-1\) and those with \(i<j\) have conditional mean zero at both dates. Only \(\zeta_jU_t\) enters the forecast revision. Therefore,
\[
 \begin{aligned}
 \prj_tM_t\left(a\right)&=R_{t-1}\left(a\right)U_t,\\
 \prj_tM_{t+1}\left(a\right)&=R_t\left(a\right)\left(P_t^Z+\lambda_1U_t\right)-m_aP_t^Z,\\
 \prj_tM_{t+j}\left(a\right)&=m_a\zeta_jU_t, \qquad j\ge2.
 \end{aligned}
\]
The first two terms are square integrable, since the shock functions have finite second moments and are independent of the relevant Gaussian variables. For the remaining terms,
\[
 \sum_{j=2}^{\infty} \norm{\prj_tM_{t+j}\left(a\right)}_P=\sqrt{s^2}\,|m_a| \sum_{j=2}^{\infty}|\zeta_j| <\infty.
\]
The other projection assumption can be verified directly. For \(n\ge2\), \(X_{t-1}\) is independent of the entire innovation sequence and of the shocks observed by date \(t-n\), so
\[
 \E\left[M_t\left(a\right)\mid\F_{t-n}\right]=m_a\sum_{j=n}^{\infty}\zeta_jU_{t-j},\qquad \left\| \E\left[M_t\left(a\right)\mid\F_{t-n}\right]\right\|_P^2=s^2m_a^2\sum_{j=n}^{\infty}\zeta_j^2 \longrightarrow0.
\]
Telescoping the conditional expectations therefore gives
\[
 \sum_{j=0}^{n-1}\prj_{t-j}M_t\left(a\right)=M_t\left(a\right)-\E\left[M_t\left(a\right)\mid\F_{t-n}\right]\longrightarrow M_t\left(a\right)\quad\text{in }L^2\left(P\right).
\]

\item \emph{Difference between the variances.} This verifies the summability condition in Proposition~\ref{prop:cov} and justifies summing the projections in \(L^2\). Since \(\sum_{j\ge2}\zeta_j=L-1-\lambda_1=c\), their sum is
\[
 J_t\left(a\right)=\left\{R_{t-1}\left(a\right)+\lambda_1R_t\left(a\right)+cm_a \right\}U_t+\left(R_t\left(a\right)-m_a\right)P_t^Z=\psi_t\left(a\right)+\left(R_t\left(a\right)-m_a\right)P_t^Z.
\]

The last term is \(\G_t\)-measurable. Since \(P_t^Z\) is centered and independent of \(X_t\), it also satisfies
\[
 \E\left[\left.\left(R_t\left(a\right)-m_a\right)P_t^Z\right|X_t\right]=0.
\]
The remainder is therefore orthogonal to each part of a score in \eqref{scores}. Conditioning on \(\G_t\) removes \(S_{Y,t}\), and conditioning on \(X_t\) removes \(s\left(X_t\right)\). Orthogonality extends to their closed linear span \(\T\). Since \(\psi_t\left(a\right)\in\T\), this identifies
\[
 \Pi_\T J_t\left(a\right)=\psi_t\left(a\right), \qquad C_t\left(a\right)=\left(R_t\left(a\right)-m_a\right)P_t^Z.
\]
Thus \(\ip{J_t\left(a\right)}{\ell_t}_P=\ip{\psi_t\left(a\right)}{\ell_t}_P=D_1\left(a,\ell\right)\) by \eqref{derivative}, proving \eqref{scoreid}. All the hypotheses of Proposition~\ref{prop:cov} now hold. Its covariance identity and independence of \(R_t\left(a\right)\) and \(P_t^Z\) yield
\[
 \Omega\left(a,a\right)-B\left(a\right)=\E\left[C_t\left(a\right)^2\right]=\E\left[\left(R_t\left(a\right)-m_a\right)^2\right]\E\left[\left(P_t^Z\right)^2\right]=\left(\nu_a-m_a^2\right)\left(1-s^2A\right).
\]
For an AR(1), \(1-s^2 A=1-\left(1-\rho^2\right)\left(1+\rho^2\right)=\rho^4\).
\end{steps}

\subsection{Proof of Corollary~\ref{cor:comparison}}

\begin{proofsteps}
\item \emph{Normalization and moments.} The derivative \(r_\delta'\left(x\right)=e^{-\delta^2/2}\cosh\left(\delta x\right)\) is positive and Gaussian exponential moments imply the moment condition in \eqref{aclass}. The function \(r_\delta\) is odd, and the normal moment-generating function gives
\[
 \E_\Phi\left[X\sinh\left(\delta X\right)\right]=\delta e^{\delta^2/2}, \qquad \E_\Phi\left[\sinh^2\left(\delta X\right)\right]=\frac{e^{2\delta^2}-1}{2}.
\]
Hence \(a_{r_\delta,\Phi}=r_\delta\) and \(\nu_\delta=\sinh\left(\delta^2\right)/\delta^2\). Completing the square gives
\[
 r_\delta\left(x\right)\phi\left(x\right)=\frac{\phi\left(x-\delta\right)-\phi\left(x+\delta\right)}{2\delta}.
\]
Since \(r_\delta\left(x\right)\operatorname{sign}\left(x\right)\) is even, this identity gives
\[
 \begin{aligned}
 m_\delta &=2\int_0^\infty r_\delta\left(x\right)\phi\left(x\right)\,\dif x\\
 &=\frac1\delta \left\{\int_0^\infty\phi\left(x-\delta\right)\,\dif x -\int_0^\infty\phi\left(x+\delta\right)\,\dif x \right\}\\
 &=\frac{\Phi\left(\delta\right)-\left(1-\Phi\left(\delta\right)\right)}{\delta}=\frac{2\Phi\left(\delta\right)-1}{\delta}.
 \end{aligned}
\]
Together with \(\nu_0=\E X^2=1\) and \(m_0=\E|X|=\sqrt{2/\pi}\), this proves \eqref{shift-moments}.

\item \emph{Weights on marginal effects.} The same density identity gives the interpretation in \eqref{shift-target}. The required integrals are finite. Conditional Cauchy--Schwarz gives \(\norm{g_h}_\Phi^2\le\E\left[Y_{t+h}^2\right]<\infty\), and
\[
 \E_\Phi\left[|g_h\left(X\pm\delta\right)|\right]=\E_\Phi\left[|g_h\left(X\right)|e^{\pm\delta X-\delta^2/2}\right]\le \norm{g_h}_\Phi \left(\E_\Phi e^{\pm2\delta X-\delta^2}\right)^{1/2}=\norm{g_h}_\Phi e^{\delta^2/2}.
\]
Since \(a_{r_\delta,\Phi}=r_\delta\), conditioning on the shock, substituting the density identity, and changing variables therefore give
\[
 \begin{aligned}
 \theta_h\left(r_\delta;P\right)&=\E_\Phi\left[r_\delta\left(X\right)g_h\left(X\right)\right]\\
 &=\frac1{2\delta} \int_\R g_h\left(x\right)\left\{\phi\left(x-\delta\right)-\phi\left(x+\delta\right)\right\} \,\dif x\\
 &=\frac{\E_\Phi\left[g_h\left(X+\delta\right)\right]-\E_\Phi\left[g_h\left(X-\delta\right)\right]}{2\delta}.
 \end{aligned}
\]
Moreover, the weight formula in \eqref{weights} gives
\[
 \omega_\delta\left(x\right)=\int_x^\infty r_\delta\left(u\right)\phi\left(u\right)\,\dif u=\frac{\Phi\left(x+\delta\right)-\Phi\left(x-\delta\right)} {2\delta}=\frac1{2\delta}\int_{-\delta}^{\delta} \phi\left(x-u\right)\,\dif u,
\]
proving the second identity in \eqref{shift-target}.

\item \emph{Change in the bound.} Expanding \(\sinh\left(\delta^2\right)\) and integrating \(\phi\left(u\right)=\phi\left(0\right)\left(1-u^2/2+O\left(u^4\right)\right)\) from zero to \(\delta\) gives
\[
 \nu_\delta=1+O\left(\delta^4\right),\qquad m_\delta=\sqrt{2/\pi}\left(1-\delta^2/6+O\left(\delta^4\right)\right).
\]
Thus \(m_\delta^2-m_0^2=-2\delta^2/\left(3\pi\right)+O\left(\delta^4\right)\). In \eqref{bounds}, the change in \(A\nu_\delta\) is of order \(\delta^4\), so the entire second-order term in \eqref{improvement} comes from \(D m_\delta^2\). Its coefficient is negative since \(D>0\).

For \(b_E\), oddness of \(r_\delta\) and evenness of \(b_E\) give \(\E_\Phi\left[r_\delta\left(X\right)b_E\left(X\right)\right]=\E_\Phi\left[Xb_E\left(X\right)\right]=0\). Since \(\cosh u-1>0\) for \(u>0\), integration from \(0\) to \(\delta^2\) gives \(\sinh\left(\delta^2\right)>\delta^2\) for every \(\delta>0\). Thus
\[
 B_1\left(r_\delta;P_{b_E}\right)-B_1\left(r_0;P_{b_E}\right)=s^2 A\left(\frac{\sinh\left(\delta^2\right)}{\delta^2}-1\right)>0.
 \qedhere
\]
\end{proofsteps}

\section{Random coefficient autoregressions}
\label{app:rc}

\subsection{Proof of Theorem~\ref{th:rc}}
Fix \(a\in\HH\). In this model a change in the innovation mean affects \(E_t\) twice. It enters the equation for \(E_t\) directly and also changes the mean of \(E_{t-2}\). I calculate both contributions before choosing the paths that approximate the influence function.

\begin{proofsteps}
\item \emph{Variance and continuity.} Put \(\rho=\sup_x|d\left(x\right)|<1\), so \(1-\rho^2\le\sigma^2\le1\). At \(P_d\) the product in \eqref{derivative} is \(W_tN_t\), with \(W_t=a\left(X_{t-1}\right)+n_a\). Since \(W_t\) is \(\G_t\)-measurable, \eqref{conditionalvars} gives
\[
 \E\left[W_t N_t\mid\G_t\right]=0,\qquad
 \E\left[\left(W_t N_t\right)^2\mid\G_t\right]=W_t^2\sigma^2\left(X_{t-1}\right).
\]
Centering of \(a\) gives \(\E W_t^2=\norm{a}_\Phi^2+n_a^2\). By Cauchy--Schwarz, \(n_a^2=\ip{a}{d}_\Phi^2\le\rho^2\norm{a}_\Phi^2\). Taking expectations and using the two bounds on \(\sigma^2\) therefore gives
\[
 \left(1-\rho^2\right)\norm{a}_\Phi^2 \le \E\left[\left(W_tN_t\right)^2\right]\le \norm{a}_\Phi^2+n_a^2 \le2\norm{a}_\Phi^2.
\]
By Cauchy--Schwarz, \(|D_1\left(a,\ell\right)|\le\sqrt{2}\,\norm{a}_\Phi\norm{\ell}_P\). This proves \eqref{bounded} on the linear span of the scores. Since \(a\mapsto W_tN_t\) is linear and bounded, the representation extends continuously to \(\HH\times\T\). It remains to show \(W_tN_t\in\T\).

\item \emph{Changing the innovation mean.} For a conditional normal variable the score for a shift \(\eta k_n\left(X_{t-1}\right)\) in its mean is \(k_n\left(X_{t-1}\right)N_t/\sigma^2\left(X_{t-1}\right)\) at zero, by Appendix~\ref{app:likelihood}, part~\textbf{(i)}. To obtain \(W_tN_t\), I would take
\[
 k\left(x\right)=\sigma^2\left(x\right)\left(a\left(x\right)+n_a\right).
\]
This function is square integrable, but it may be unbounded or discontinuous. I seek bounded \(k_n\to k\) in \(L^2\left(\Phi\right)\) such that the resulting conditional means are locally absolutely continuous. Keep both the shock and innovation distributions fixed and consider
\begin{equation}
 E_t=d\left(X_{t-1}\right)E_{t-2}+\eta k_n\left(X_{t-1}\right)+\sigma\left(X_{t-1}\right)U_t, \qquad Y_t=L_t+E_t.
 \label{rclocal}
\end{equation}
Using \(D_{t,j}\) from Appendix~\ref{app:common}, its causal solution is
\[
 E_t=\sum_{j=0}^{\infty} D_{t,j}\sigma\left(X_{t-1-2j}\right)U_{t-2j}+\eta\sum_{j=0}^{\infty} D_{t,j}k_n\left(X_{t-1-2j}\right).
\]
The first series is the original residual. The second is bounded by \(|\eta|\norm{k_n}_\infty/\left(1-\rho\right)\), so the same argument as in Appendix~\ref{app:common} gives a stationary ergodic solution with all moments finite and each shock independent of the observed past.

\item \emph{Effect on the conditional means.} For any bounded \(k_n\), \(X_{t-1}\) is independent of \(E_{t-2}\). Since \(\E d=0\) and \(U_t\) is centered and independent of the shocks, \eqref{rclocal} gives \(\E_\eta E_t=\eta\E k_n\). At horizon one, \(X_t\) determines the coefficient on \(E_{t-1}\) but is independent of \(E_{t-1}\). Hence
\[
 g_{1,\eta}\left(x\right)-\beta_1x=d\left(x\right)\E_\eta E_{t-1}+\eta k_n\left(x\right)=\eta\left\{k_n\left(x\right)+d\left(x\right)\E k_n\right\}.
\]
At horizon zero, \(E_t\) is independent of \(X_t\), so \(\E_\eta\left[E_t\mid X_t\right]=\eta\E k_n\). For \(h\ge2\), both \(X_t\) and \(E_{t+h-2}\) are observed by \(t+h-2\). The shock \(X_{t+h-1}\) is independent of this history, and \(U_{t+h}\) is independent of the shocks. Thus
\[
 \E_\eta\left[E_{t+h}\mid X_t\right]=\E d\,\E_\eta\left[E_{t+h-2}\mid X_t\right]+\eta\E k_n=\eta\E k_n.
\]
The change at each \(h\ne1\) is constant in \(x\). At horizon one, even a smooth \(k_n\) could leave a discontinuity in \(d\left(x\right)\E k_n\).

\item \emph{Choosing \(k_n\).} I therefore approximate the entire change at horizon one. Choose \(z_n\in C_c^\infty\left(\R\right)\) converging to \(k+d\E k\) in \(L^2\left(\Phi\right)\) \citep[Theorem~0.40, p.~36]{Teschl2014}. To obtain \(k_n+d\E k_n=z_n\), first take expectations. Since \(\E d=0\), it follows that \(\E k_n=\E z_n\). This determines the shift as
\[
 k_n\left(x\right)=z_n\left(x\right)-d\left(x\right)\E z_n.
\]
Both terms are bounded for fixed \(n\). Taking expectations verifies \(\E k_n=\E z_n\), and substituting in part~\textbf{(iii)} gives
\[
 g_{1,\eta}\left(x\right)=\beta_1x+\eta z_n\left(x\right),\qquad
 g_{h,\eta}\left(x\right)=\beta_hx+\eta\E z_n\quad\left(h\ne1\right).
\]
These functions are locally absolutely continuous even for the discontinuous \(d\) in \eqref{example}. Since the shock law remains \(\Phi\), the shock moment and uniform integrability conditions in Section~\ref{sec:diff} are unchanged.

It remains to verify that correcting for the lagged residual preserves convergence to \(k\). Since \(\E\left[k+d\E k\right]=\E k\), Cauchy--Schwarz gives \(\left|\E z_n-\E k\right|\le\norm{z_n-\left(k+d\E k\right)}_\Phi\). It follows that
\[
 \norm{k_n-k}_\Phi\le\norm{z_n-\left(k+d\E k\right)}_\Phi+\norm{d}_\Phi\left|\E z_n-\E k\right|\longrightarrow0.
\]

\item \emph{Convergence of the scores.} Appendix~\ref{app:likelihood} applies with \(G_t=k_n\left(X_{t-1}\right)\), \(\mathcal U_t=N_t\), and \(\sigma_t^2=\sigma^2\left(X_{t-1}\right)\). Boundedness of \(k_n\) for fixed \(n\) and the lower bound \(1-\rho^2>0\) on \(\sigma^2\) verify its hypotheses. It gives \eqref{lan}, the negligible initial contribution, and \eqref{interchange}, with score and information
\[
 \ell_{n,t}=\frac{k_n\left(X_{t-1}\right)} {\sigma^2\left(X_{t-1}\right)}N_t, \qquad I_n=\E\left[\frac{k_n\left(X\right)^2}{\sigma^2\left(X\right)}\right].
\]
By definition, \(W_t=k\left(X_{t-1}\right)/\sigma^2\left(X_{t-1}\right)\). Given \(\G_t\), the mean of \(\left(\ell_{n,t}-W_tN_t\right)^2\) is \(\left(k_n\left(X_{t-1}\right)-k\left(X_{t-1}\right)\right)^2/\sigma^2\left(X_{t-1}\right)\), since \(\E\left[N_t^2\mid\G_t\right]=\sigma^2\left(X_{t-1}\right)\). Hence
\[
 \norm{\ell_{n,t}-W_tN_t}_P^2=\E\left[\frac{\left(k_n\left(X\right)-k\left(X\right)\right)^2} {\sigma^2\left(X\right)}\right]\le \frac{\norm{k_n-k}_\Phi^2}{1-\rho^2} \longrightarrow0.
\]
Each \(\ell_{n,t}\) is an admissible score and \(\T\) is closed, so \(W_tN_t\in\T\). Its representation of the derivatives therefore identifies it with \(\psi_t\left(a\right)\) by \eqref{adjoint}. This proves \eqref{rcpsi}, and its variance gives \eqref{rcbound}.

For \(a=a_{r,\Phi}\in\A\), part~\textbf{(iv)} and the fixed shock law give \(\theta_1\left(r;P_\eta\right)=\beta_1+\eta\ip{a}{z_n}_\Phi\). Hence \(\dot\theta_n=\ip{a}{z_n}_\Phi\). The score convergence just proved gives convergence of \(I_n\), and \(z_n\to k+d\E k\) in \(L^2\left(\Phi\right)\) gives convergence of \(\dot\theta_n\) by Cauchy--Schwarz. Using \(n_a=\E\left[ad\right]\), I obtain
\[
 \begin{aligned}
 I_n &\longrightarrow \E\left[\frac{k\left(X\right)^2}{\sigma^2\left(X\right)}\right]=\E\left[\sigma^2\left(X\right)\left(a\left(X\right)+n_a\right)^2\right],\\
 \dot\theta_n &\longrightarrow \ip{a}{k+d\E k}_\Phi\\
 &=\ip{a}{k}_\Phi+n_a\E k=\E\left[\left(a+n_a\right)k\right]=\E\left[\sigma^2\left(X\right)\left(a\left(X\right)+n_a\right)^2\right].
 \end{aligned}
\]
Thus \(I_n\) and \(\dot\theta_n\) have the same limit \(B\left(a\right)\). Since \(1=\ip{\id}{a}_\Phi\le\norm{a}_\Phi\), part~\textbf{(i)} gives \(B\left(a\right)\ge1-\rho^2>0\). For each sufficiently large \(n\), the scalar information inequality therefore applies with \(I_n>0\). Taking \(T\to\infty\) along each fixed path and then \(n\to\infty\) yields \(\dot\theta_n^2/I_n\to B\left(a\right)\).

\item \emph{LP optimality.} Let \(z\in\HH\) and write \(n_z=\E\left[zd\right]\). Both influence functions contain the same innovation \(N_t\). Conditioning their product on \(\G_t\) and using the definition of \(\mu_0\) gives
\[
 \begin{aligned}
 \ip{\psi_t\left(\id\right)}{\psi_t\left(z\right)}_P&=\E\left[\sigma^2\left(X\right)\left(X+n_0\right)\left(z\left(X\right)+n_z\right)\right]\\
 &=\E\left[\sigma^2\left(X\right)\left(X+n_0\right)z\left(X\right)\right]+\mu_0\E\left[dz\right]\\
 &=\E\left[\left\{\sigma^2\left(X\right)\left(X+n_0\right)+\mu_0d\left(X\right)\right\}z\left(X\right)\right].
 \end{aligned}
\]
The function in braces has mean \(\mu_0\) because \(\E d=0\). Subtracting \(\mu_0\) leaves the inner product unchanged for every \(z\in\HH\), since \(\E z=0\). Thus the centered function in \eqref{keyK} is
\[
 K\left(x\right)=\sigma^2\left(x\right)\left(x+n_0\right)+\mu_0\left(d\left(x\right)-1\right).
\]
Applying \eqref{eigen} proves \eqref{rcopt}.

If \(d\) is even, so is \(\sigma^2=1-d^2\). Symmetry of \(\Phi\) gives \(n_0=\E\left[Xd\right]=0\) and then \(\mu_0=\E\left[X\sigma^2\left(X\right)\right]=0\). Condition~\eqref{rcopt} reduces to \(X\left(\sigma^2\left(X\right)-B\left(\id\right)\right)=0\) almost surely. Since \(\mathbb P\left(X=0\right)=0\), this forces \(\sigma^2\left(X\right)\), and hence \(d\left(X\right)^2\), to be constant almost surely. Conversely, if \(\sigma^2\left(X\right)=v\) almost surely, then \eqref{rcbound} gives \(B\left(\id\right)=v\E X^2=v\), so \eqref{rcopt} holds. This proves \eqref{even}.

\item \emph{Uniqueness.} Suppose LP weights are optimal and \(B\left(a\right)=B\left(\id\right)\) for some \(a\in\A\). The equality condition in Theorem~\ref{th:main} gives \(\psi_t\left(a-\id\right)=0\) almost surely. Applying part~\textbf{(i)} to the centered function \(a-\id\) yields
\[
 0=\E\left[\psi_t\left(a-\id\right)^2\right]\ge\left(1-\rho^2\right)\norm{a-\id}_\Phi^2\ge0.
\]
Since \(\rho<1\), \(a=\id\) \(\Phi\)-almost everywhere.
\end{proofsteps}

\subsection{Proof of Corollary~\ref{cor:rcgen}}
\begin{proofsteps}
\item \emph{Continuous coefficients.} Write \(n=n_0\), \(\mu=\mu_0\) and \(B_0=B\left(\id\right)\). If \(d=0\) then \(B\left(a\right)=\E a^2\ge\left(\E\left[Xa\right]\right)^2=1=B_0\). For the converse suppose \(d\) is continuous, is not identically zero and satisfies \eqref{rcopt}. Both sides of that equality are continuous and \(\Phi\) gives positive probability to every open interval. Rearranging therefore gives, for every \(x\in\R\),
\begin{equation}
 d\left(x\right)\left\{\left(x+n\right)d\left(x\right)-\mu\right\}=\left(1-B_0\right)x+n-\mu.
 \label{signidentity}
\end{equation}
The lower bound in part~\textbf{(i)} of the proof of Theorem~\ref{th:rc} gives \(B_0>0\). Also \(\E\left[\left(X+n\right)d\left(X\right)\right]=n\) because \(\E d=0\). Thus
\[
 1-B_0=\E\left[\left(X+n\right)^2d\left(X\right)^2\right]-n^2=\Var\left(\left(X+n\right)d\left(X\right)\right)>0.
\]
If this variance were zero, then \(\left(X+n\right)d\left(X\right)=n\) almost surely. Continuity and full support would again extend the equality to every \(x\). Evaluating it at \(x=-n\) gives \(n=0\), after which \(xd\left(x\right)=0\) for all \(x\). This forces \(d\left(x\right)=0\) for \(x\ne0\), and continuity gives \(d\left(0\right)=0\), contradicting the choice of \(d\). Hence \(0<B_0<1\).

A nonzero value of \(d\) persists with the same sign on an interval of positive probability by continuity. Since \(\E d=0\), \(d\) takes both signs and has a zero. At any zero, \eqref{signidentity} requires \(x=x_0\), where \(x_0=\left(\mu-n\right)/\left(1-B_0\right)\). Thus \(x_0\) is the unique zero and \(d\) has opposite signs on either side. Let \(s_+\in\left\{-1,1\right\}\) denote its sign on \(\left(x_0,\infty\right)\). Then \(s_+\left(x-x_0\right)d\left(x\right)>0\) for \(x\ne x_0\). The product is integrable since \(d\) is bounded, and \(\Phi\) has no atom at \(x_0\). Taking expectations and using \(\E d=0\) gives
\begin{equation}
 s_+n=s_+\E\left[\left(X-x_0\right)d\left(X\right)\right]>0.
 \label{orientation}
\end{equation}
In particular, \(n\) is nonzero and has sign \(s_+\).

Evaluating \eqref{rcopt} at \(x=-n\) gives \(\left(1-d\left(-n\right)\right)\mu=B_0n\). Because \(1-d\left(-n\right)>0\) and \(B_0>0\), equation~\eqref{orientation} implies \(s_+\mu>0\). On the other hand, continuity at \(x_0\) gives \(\left(x+n\right)d\left(x\right)-\mu\to-\mu\) as \(x\downarrow x_0\). For \(x>x_0\) sufficiently close to \(x_0\), this factor has sign \(-s_+\), while \(d\left(x\right)\) has sign \(s_+\). The left side of \eqref{signidentity} is therefore strictly negative, whereas its right side is \(\left(1-B_0\right)x+n-\mu=\left(1-B_0\right)\left(x-x_0\right)>0\). This contradiction rules out every nonzero continuous \(d\), proving \eqref{contiff}.

\item \emph{Openness for measurable coefficients.} Write \(K_d\) for the function in \eqref{rcopt} and \(B_d\) for the LP bound at \(P_d\). Suboptimality is equivalent to \(\norm{R_d}_\Phi>0\), where \(R_d=K_d-B_d\id\). Suppose \(d_i\to d\) in \(L^2\left(\Phi\right)\). Cauchy--Schwarz gives \(|n_i-n|\le\norm{d_i-d}_\Phi\), where \(n_i=\E\left[Xd_i\right]\). Also, \(\sigma_i^2=1-d_i^2\) satisfies \(|\sigma_i^2-\sigma^2|\le2|d_i-d|\). I also need convergence after multiplication by the unbounded function \(x\). For every \(M>0\), splitting the expectation at \(|X|=M\) gives
\[
 \E\left[X^2\left(\sigma_i^2\left(X\right)-\sigma^2\left(X\right)\right)^2\right]\le 4M^2\norm{d_i-d}_\Phi^2+\E\left[X^2\1\left\{|X|>M\right\}\right],
\]
where the tail bound uses \(0\le\sigma_i^2,\sigma^2\le1\). For fixed \(M\), the first term tends to zero as \(i\to\infty\). The second tends to zero as \(M\to\infty\) by dominated convergence \citep[Theorem~1.6.7]{Durrett2019}, with integrable bound \(X^2\). It follows that \(\norm{\id\left(\sigma_i^2-\sigma^2\right)}_\Phi \longrightarrow0\). Define \(v_i\left(x\right)=\sigma_i^2\left(x\right)\left(x+n_i\right),\quad v\left(x\right)=\sigma^2\left(x\right)\left(x+n\right)\). The preceding estimates imply
\[
 \begin{aligned}
 \norm{v_i-v}_\Phi &\le \norm{\id\left(\sigma_i^2-\sigma^2\right)}_\Phi+|n|\norm{\sigma_i^2-\sigma^2}_\Phi+|n_i-n|\norm{\sigma_i^2}_\Phi\\
 &\le \norm{\id\left(\sigma_i^2-\sigma^2\right)}_\Phi+2|n|\norm{d_i-d}_\Phi+|n_i-n| \longrightarrow0.
 \end{aligned}
\]
Thus \(\mu_i=\E v_i\to\E v=\mu\). Since \(B_{d_i}=\E\left[v_i\left(X\right)\left(X+n_i\right)\right]\), Cauchy--Schwarz gives
\[
 |B_{d_i}-B_d| \le \norm{v_i-v}_\Phi\norm{\id+n_i}_\Phi+\norm{v}_\Phi|n_i-n| \longrightarrow0,
\]
using \(\norm{\id+n_i}_\Phi\le\sqrt{2}\). The formula for \(K_d\) now gives
\[
 R_{d_i}-R_d=\left(v_i-v\right)+\mu_i\left(d_i-d\right)+\left(\mu_i-\mu\right)\left(d-1\right)-\left(B_{d_i}-B_d\right)\id.
\]
Each term tends to zero in \(L^2\left(\Phi\right)\) since the first has just been treated, the sequence \(\mu_i\) is bounded, \(\norm{d-1}_\Phi\le2\), and \(\norm{\id}_\Phi=1\). Therefore \(\norm{R_{d_i}-R_d}_\Phi\to0\), proving continuity. The set \(\left\{d\in\mathcal D:\norm{R_d}_\Phi>0\right\}\) is consequently relatively open in the \(L^2\left(\Phi\right)\) topology. It is also relatively open in the essential supremum topology, since \(\norm{\widetilde d-d}_\Phi \le\norm{\widetilde d-d}_\infty\).

\item \emph{Density.} Fix any \(d\in\mathcal D\) and \(d_*\left(x\right)=\tfrac12\tanh x\). The continuous case gives \(\norm{R_{d_*}}_\Phi>0\). For \(0\le u\le1\), put \(d_u=\left(1-u\right)d+ud_*\). These coefficients belong to \(\mathcal D\) and converge to \(d\) in both norms as \(u\downarrow0\). To count how often LP weights can be optimal along this segment, write \(n_u=\E\left[Xd_u\right]\) and \(\sigma_u^2=1-d_u^2\). These are polynomials in \(u\) of degree at most one and two, respectively. Hence
\[
 \mu_u=\E\left[\sigma_u^2\left(X\right)\left(X+n_u\right)\right],\qquad
 B_{d_u}=\E\left[\sigma_u^2\left(X\right)\left(X+n_u\right)^2\right]
\]
have degree at most three and four. I can take expectations coefficient by coefficient since \(d,d_*\) are bounded and \(\E X^2<\infty\).

Thus \(p\left(u\right)=\ip{R_{d_u}}{R_{d_*}}_\Phi\) is a scalar polynomial of degree at most four by \eqref{rcopt}. It is nonzero at \(u=1\) since \(p\left(1\right)=\norm{R_{d_*}}_\Phi^2>0\). At any \(u\) giving optimality, \(R_{d_u}=0\) and hence \(p\left(u\right)=0\). There are at most four such \(u\). Taking arbitrarily small positive \(u\) outside this finite set proves density in both norms.
\end{proofsteps}

\subsection{Proof of Corollary~\ref{cor:optimal}}
\begin{proofsteps}
\item \emph{A lower bound.} For \(a\in\A\), adding \(n_a\) to \(a\) leaves the normalization unchanged because \(\E X=0\). To bring \(B\left(a\right)\) into this identity, multiply \(a+n_a\) by \(\sigma\) and divide \(\id\) by \(\sigma\). In \(L^2\left(\Phi\right)\) this gives
\[
 1=\E\left[X\left(a\left(X\right)+n_a\right)\right]
   =\ip{\id/\sigma}{\sigma\left(a+n_a\right)}_\Phi.
\]
Both functions are square integrable since \(1-\rho^2\le\sigma^2\le1\). The squared norm of the second is \(B\left(a\right)\) by \eqref{rcbound}. Cauchy--Schwarz therefore gives
\[
 1\le \E\left[X^2/\sigma^2\left(X\right)\right]B\left(a\right).
\]

\item \emph{Equality and admissibility.} Equality requires the two functions to be proportional. Thus, for some constant \(c\),
\[
 a\left(x\right)+n_a=c\,x/\sigma^2\left(x\right)\quad\Phi\text{-almost everywhere}.
\]
Since \(d\) is even, the right side is odd. Taking expectations and using \(\E a=0\) gives \(n_a=0\). Multiplying by \(X\) and taking expectations now gives \(1=c\E\left[X^2/\sigma^2\left(X\right)\right]\). This leaves \(a_*\) in \eqref{best} as the only possible minimizer attaining the bound.

Conversely, \(a_*\) and \(a_*d\) are odd, so \(\E a_*=n_{a_*}=0\). The function \(a_*\) is nondecreasing by hypothesis and grows at most linearly, so the normal law gives the moments in \eqref{aclass}. Since \(\E\left[Xa_*\right]=1\), taking \(r=a_*\) gives \(a_{r,\Phi}=a_*\). Thus \(a_*\in\A\) and equality holds. The same normalization reduces \eqref{weights} to \(\omega_*\left(u\right)=\E\left[a_*\left(X\right)\1\left\{X\ge u\right\}\right]\), as stated.

\item \emph{The two regions in \eqref{example}.} The factor \(1/\sigma^2\) is constant within each region and larger in the tails. At \(-c_0\) this factor falls as \(x\) increases, but \(x\) is negative. At \(c_0\) the factor rises and \(x\) is positive. Hence \(x/\sigma^2\left(x\right)\) jumps upward at both thresholds and increases between them. To evaluate the two bounds, I need the share of \(\E X^2\) in the tails. Integration by parts using \(\phi'\left(x\right)=-x\phi\left(x\right)\) gives
\[
 \pi_2=2\int_{c_0}^\infty x^2\phi\left(x\right)\,\dif x=2c_0\phi\left(c_0\right)+2\left(1-\Phi\left(c_0\right)\right)=2c_0\phi\left(c_0\right)+1/3.
\]
The middle region contributes \(1-\pi_2\). Weighting these two contributions by the regional variances in \eqref{rcbound} and by their reciprocals in \eqref{best} gives the values in Section~\ref{sec:illustration}.
\end{proofsteps}

\subsection{The long-run variance and the efficiency bound}
\begin{steps}
\item \emph{Forecast revisions.} Fix \(a\in\HH\) and write \(M_t\left(a\right)=a\left(X_{t-1}\right)E_t\). At the evaluation law, \(E_t\) is \(\F_t\)-measurable and \(\E\left[E_t\mid\F_{t-1}\right]=d\left(X_{t-1}\right)E_{t-2},\quad \prj_t E_t=N_t\). Thus \(\prj_t M_t\left(a\right)=a\left(X_{t-1}\right)N_t\). For the next date, the recursion gives \(\E\left[M_{t+1}\left(a\right)\mid\F_t\right]=a\left(X_t\right)d\left(X_t\right)E_{t-1}\). Since \(X_t\) is independent of \(\F_{t-1}\), taking the conditional expectation once more gives \(\E\left[M_{t+1}\left(a\right)\mid\F_{t-1}\right]=n_aE_{t-1}\). Subtraction gives \(\prj_t M_{t+1}\left(a\right)=\left(a\left(X_t\right)d\left(X_t\right)-n_a\right)E_{t-1}\).

For \(j\ge2\), condition first on \(\F_{t+j-2}\). Integrating over \(X_{t+j-1}\) and \(U_{t+j}\), both independent of \(\F_{t+j-2}\), gives \(\E\left[M_{t+j}\left(a\right)\mid\F_{t+j-2}\right]=n_aE_{t+j-2}\). Both \(\F_t\) and \(\F_{t-1}\) are contained in \(\F_{t+j-2}\), so the tower property implies \(\prj_t M_{t+j}\left(a\right)=n_a\prj_t E_{t+j-2}\). For \(j=2\), this is \(n_aN_t\). For \(j=3\), the recursion and \(\E d=0\) give \(\E\left[E_{t+1}\mid\F_t\right]=d\left(X_t\right)E_{t-1},\quad \E\left[E_{t+1}\mid\F_{t-1}\right]=0\). Thus the next two projections are
\[
 \prj_t M_{t+2}\left(a\right)=n_aN_t,\qquad \prj_t M_{t+3}\left(a\right)=n_ad\left(X_t\right)E_{t-1}.
\]
To treat the remaining terms, observe that for every date \(s\), \(\E\left[E_s\mid\F_{s-2}\right]=\E d\,E_{s-2}=0\). If \(j\ge4\), then \(\F_t\subseteq\F_{t+j-4}\), so conditioning this identity further on \(\F_t\) and \(\F_{t-1}\) gives \(\prj_t E_{t+j-2}=0\). Consequently \(\prj_tM_{t+j}\left(a\right)=0\) for every \(j\ge4\).

\item \emph{Summability and the martingale decomposition.} Put \(\rho=\sup_x|d\left(x\right)|\). Each term is square integrable. In fact, boundedness of \(d,\sigma\), independence of \(X_t\) and \(E_{t-1}\), and \(\E E_{t-1}^2=1\) give
\[
 \sum_{j=0}^{\infty} \norm{\prj_tM_{t+j}\left(a\right)}_P \le \left(1+\rho\right)\left(\norm{a}_\Phi+|n_a|\right)<\infty.
\]
The same calculation gives \(\E\left[M_t\left(a\right)\mid\F_{t-2}\right]=n_aE_{t-2}\). By iterated expectations, \(\E\left[M_t\left(a\right)\mid\F_{t-4}\right]=n_a\E\left[E_{t-2}\mid\F_{t-4}\right]=0\). Telescoping yields \(M_t\left(a\right)=\sum_{j=0}^3\prj_{t-j}M_t\left(a\right)\) in \(L^2\left(P\right)\).

\item \emph{Difference between the variances.} Adding the four forward projections yields
\[
 J_t\left(a\right)=\left(a\left(X_{t-1}\right)+n_a\right)N_t+\left\{\left(a\left(X_t\right)+n_a\right)d\left(X_t\right)-n_a \right\}E_{t-1}.
\]
By Theorem~\ref{th:rc}, the first summand is \(\psi_t\left(a\right)\). The second is \(\G_t\)-measurable and has conditional expectation zero given \(X_t\), because \(E_{t-1}\) is centered and independent of \(X_t\). It is therefore orthogonal to every outcome score \(S_{Y,t}\), by conditioning on \(\G_t\), and to every shock score \(s\left(X_t\right)\), by conditioning on \(X_t\). It is consequently orthogonal to every admissible score and hence to \(\T\). Since \(\psi_t\left(a\right)\in\T\), this identifies
\[
 \Pi_\T J_t\left(a\right)=\psi_t\left(a\right),\qquad C_t\left(a\right)=\left\{\left(a\left(X_t\right)+n_a\right)d\left(X_t\right)-n_a \right\}E_{t-1}.
\]
For every admissible score \(\ell_t\), it follows from \eqref{derivative} that \(\ip{J_t\left(a\right)}{\ell_t}_P=\ip{\psi_t\left(a\right)}{\ell_t}_P=D_1\left(a,\ell\right)\), which proves \eqref{scoreid}. Since \(X_t\) and \(E_{t-1}\) are independent, \(\E E_{t-1}^2=1\) and \(\E\left[\left(a+n_a\right)d\right]=n_a\), it follows that
\[
 \Omega\left(a,a\right)-B\left(a\right)=\E\left[C_t\left(a\right)^2\right]=\E\left[\left\{\left(a+n_a\right)d-n_a\right\}^2\right]=\Var\left(\left(a+n_a\right)d\right).
\]
This proves \eqref{rcgap}.
\end{steps}

\section{Efficient estimation}
\label{app:est}
\subsection{Proof of Proposition~\ref{prop:est}}
\label{app:estproof}
I first show that the errors in estimating the coefficients and shock moments are \(O_P\left(T^{-1/2}\right)\). At this rate they could still affect the limiting distribution of \(\hat\theta_1\left(r\right)\). I therefore calculate the derivative of the population moment with respect to each estimated quantity and show that every such derivative vanishes. This leaves the same linear term as if all the quantities were known.
\begin{proofsteps}
\item \emph{Estimation of \(\bg\).} Throughout the proof, \(P\) is either \(P_b\) or \(P_d\), and the initial lags are observed as in \eqref{est}. Appendix~\ref{app:common} gives \(\E\left[E_t\mid\mathcal X\right]=0\) in both models. Since \(\bV_t\) is \(\mathcal X\)-measurable and its nonconstant coordinates are distinct independent standard normal shocks,
\[
 \E\left[\bV_t\bV_t'\right]=\boldsymbol I_{H+2}, \qquad \E\left[\bV_tE_t\right]=\boldsymbol{0}.
\]
For any two coordinates \(i,j\), conditioning on \(\mathcal X\) gives
\[
 \E\left[V_{t,i}E_tE_{t-k}V_{t-k,j}\right]=\E\left[V_{t,i}V_{t-k,j} \E\left[E_tE_{t-k}\mid\mathcal X\right]\right].
\]
In the autoregressive model \eqref{dgp}, the conditional covariance in this expression is \(\gamma_Z\left(k\right)b\left(X_{t-1}\right)b\left(X_{t-k-1}\right)\). Because \(|b|=1\) and \(\E V_{t,i}^2=\E V_{t-k,j}^2=1\), Cauchy--Schwarz bounds the absolute value of the covariance by \(|\gamma_Z\left(k\right)|\). In the random coefficient model \eqref{rc}, the conditional covariance is zero at odd lags and is bounded in absolute value by \(\rho^{|k|/2}\) at even lags, where \(\rho=\sup_x|d\left(x\right)|<1\). The same Cauchy--Schwarz argument gives these bounds for \(\Cov\left(V_{t,i}E_t,V_{t-k,j}E_{t-k}\right)\).

Both bounds are summable over \(k\in\mathbb Z\). For \(\gamma_Z\), this follows from the geometric decay of the moving-average coefficients in Appendix~\ref{app:common}. For the random coefficient model, the sum is bounded by \(1+2\sum_{j\ge1}\rho^j<\infty\). Since \(\E\left[V_{t,i} E_t\right]=0\), expanding the square and counting the \(T-|k|\) pairs of dates at lag \(k\) gives
\[
 \begin{aligned}
 \E\left[\left(\frac1T\sum_{t=1}^T V_{t,i}E_t\right)^2\right]
 &=\frac1{T^2}\sum_{|k|<T}\left(T-|k|\right)\Cov\left(V_{0,i}E_0,V_{-k,i}E_{-k}\right)\\
 &\le \frac1T\sum_{k\in\mathbb Z}\left|\Cov\left(V_{0,i}E_0,V_{-k,i}E_{-k}\right)\right|=O\left(T^{-1}\right).
 \end{aligned}
\]
Since the number of regressors is fixed, Chebyshev's inequality gives \(\frac1T\sum_{t=1}^T\bV_tE_t=O_P\left(T^{-1/2}\right)\). The process is stationary and ergodic by Appendix~\ref{app:common}, and every entry of \(\bV_t\bV_t'\) is integrable. The ergodic theorem \citep[Theorem~6.2.1]{Durrett2019} therefore gives \(\frac1T\sum_{t=1}^T\bV_t\bV_t' \xrightarrow{P}\boldsymbol I_{H+2}\). The sample matrix is consequently invertible with probability tending to one, and its inverse is \(O_P\left(1\right)\). On this event the OLS normal equations imply
\[
 \boldsymbol{\hat{\gamma}}-\bg_0=\left(\frac1T\sum_{t=1}^T\bV_t\bV_t'\right)^{-1} \frac1T\sum_{t=1}^T\bV_tE_t=O_P\left(T^{-1/2}\right).
\]

\item \emph{Autoregressive coefficients.} For the autoregressive model, let
\[
 \boldsymbol Z_{t-1}=\left(Z_{t-1},\ldots,Z_{t-p}\right)', \qquad \boldsymbol Q_Z=\E\left[\boldsymbol Z_{t-1}\boldsymbol Z_{t-1}'\right].
\]
To verify that \(\boldsymbol Q_Z\) is positive definite, take a nonzero vector \(\boldsymbol v\) and let \(j_0\) be the smallest index with \(v_{j_0}\ne0\). The causal representation of \(Z_t\), whose coefficient on the current innovation is one, gives \(\boldsymbol v'\boldsymbol Z_{t-1}=v_{j_0}U_{t-j_0}+V\), where \(V\) is measurable with respect to the innovations through \(t-j_0-1\). Independence and the positive innovation variance \(s^2\) imply \(\boldsymbol v'\boldsymbol Q_Z\boldsymbol v=\Var\left(\boldsymbol v'\boldsymbol Z_{t-1}\right)\ge v_{j_0}^2s^2>0\).

Since \(\boldsymbol Z_{t-1}\) is \(\F_{t-1}\)-measurable and \(U_t\) is independent of \(\F_{t-1}\) with mean zero and variance \(s^2\), the products \(\boldsymbol Z_{t-1}U_t\) are square-integrable martingale differences. Orthogonality across dates gives \(\E\norm{T^{-1}\sum_t\boldsymbol Z_{t-1}U_t}^2=s^2\E\norm{\boldsymbol Z_{t-1}}^2/T\). Consequently,
\[
 \frac1T\sum_{t=1}^T\boldsymbol Z_{t-1}U_t=O_P\left(T^{-1/2}\right), \qquad \frac1T\sum_{t=1}^T\boldsymbol Z_{t-1}\boldsymbol Z_{t-1}' \xrightarrow{P}\boldsymbol Q_Z,
\]
where the second assertion follows from ergodicity and finite second moments.

The fitted residual series satisfies \(\hat Z_t-Z_t=-b\left(X_{t-1}\right)\bV_t'\left(\boldsymbol{\hat{\gamma}}-\bg_0\right)\). Hence, for each fixed \(j=0,\ldots,p\),
\[
 \frac1T\sum_{t=1}^T \left(\hat Z_{t-j}-Z_{t-j}\right)^2 \le \norm{\boldsymbol{\hat{\gamma}}-\bg_0}^2 \frac1T\sum_{t=1}^T\norm{\bV_{t-j}}^2=O_P\left(T^{-1}\right).
\]
For \(i,j\in\left\{0,\ldots,p\right\}\), write \(\delta_t=\hat Z_t-Z_t\) and expand
\[
 \hat Z_{t-i}\hat Z_{t-j}-Z_{t-i}Z_{t-j}=\delta_{t-i}Z_{t-j}+Z_{t-i}\delta_{t-j}+\delta_{t-i}\delta_{t-j}.
\]
For the first term, Cauchy--Schwarz gives
\[
 \left|\frac1T\sum_{t=1}^T\delta_{t-i}Z_{t-j}\right|
 \le\left(\frac1T\sum_{t=1}^T\delta_{t-i}^2\right)^{1/2}
 \left(\frac1T\sum_{t=1}^T Z_{t-j}^2\right)^{1/2}=O_P\left(T^{-1/2}\right),
\]
since the second factor converges to one by ergodicity. Interchanging \(i\) and \(j\) gives the same bound for the second term. For the third, both factors are \(O_P\left(T^{-1/2}\right)\), so the average is \(O_P\left(T^{-1}\right)\). These bounds apply to the sample averages even though the same estimate \(\boldsymbol{\hat\gamma}\) enters every \(\delta_t\).

Let \(\boldsymbol{\hat Z}_{t-1}=\left(\hat Z_{t-1},\ldots,\hat Z_{t-p}\right)'\). Applying the bounds with \(i,j\ge1\) shows that the fitted regressor second moment matrix converges to \(\boldsymbol Q_Z\). Its inverse is therefore \(O_P\left(1\right)\). Taking \(j=0\) also controls the products with the dependent variable. Since \(p\) is fixed,
\[
 \frac1T\sum_{t=1}^T\boldsymbol{\hat Z}_{t-1}\left(\hat Z_t-\bl'\boldsymbol{\hat Z}_{t-1}\right)
 =\frac1T\sum_{t=1}^T\boldsymbol Z_{t-1}\left(Z_t-\bl'\boldsymbol Z_{t-1}\right)+O_P\left(T^{-1/2}\right).
\]
The expression in parentheses on the right is \(U_t\). The OLS normal equations for the fitted regression therefore give
\[
 \boldsymbol{\hat{\varrho}}-\bl =\left(\frac1T\sum_{t=1}^T \boldsymbol{\hat Z}_{t-1}\boldsymbol{\hat Z}_{t-1}'\right)^{-1} \left\{\frac1T\sum_{t=1}^T\boldsymbol Z_{t-1}U_t+O_P\left(T^{-1/2}\right)\right\}=O_P\left(T^{-1/2}\right).
\]

\item \emph{Shock moments.} Write \(\mu=\E r\left(X\right)\). The raw sample means used to estimate \(\mu\), \(\Cov_F\left(r\left(X\right),X\right)\), \(m_a\), \(n_a\), and \(\bar d\) involve
\[
 r\left(X\right),\quad X,\quad Xr\left(X\right),\quad b\left(X\right),\quad r\left(X\right)b\left(X\right),\quad d\left(X\right),\quad r\left(X\right)d\left(X\right),
\]
with unused terms omitted. For example, \(X^2r\left(X\right)^2\le\left(X^4+r\left(X\right)^4\right)/2\). Thus \eqref{aclass} and boundedness of \(b,d\) give finite second moments for all the variables listed. The shocks are i.i.d., so the variance of each sample mean is its single-observation variance divided by \(T\). Chebyshev's inequality gives an \(O_P\left(T^{-1/2}\right)\) error for each mean.

The empirical covariance is the sample mean of \(Xr\left(X\right)\) minus the product of the sample means of \(X\) and \(r\left(X\right)\). It therefore has the same rate and converges to a strictly positive number by Lemma~\ref{lem:weights}. In particular,
\[
 \hat m_a=\frac{\int rb\,\dif\hat F -\left(\int r\,\dif\hat F\right)\left(\int b\,\dif\hat F\right)}{\Cov_{\hat F}\left(r\left(X\right),X\right)},
\]
and replacing \(b\) by \(d\) gives \(\hat n_a\). To see that division preserves the rate, write the numerator and denominator of either ratio as \(\hat u,\hat v\), with limits \(u,v\). On the event \(\hat v>v/2>0\),
\[
 \frac{\hat u}{\hat v}-\frac{u}{v}=\frac{\hat u-u}{\hat v}-\frac{u\left(\hat v-v\right)}{v\hat v}=O_P\left(T^{-1/2}\right).
\]
This event has probability tending to one. The other denominators converge to \(1-\E d=1\) at \(P_d\) and to \(1-\sum_{j=1}^p\lambda_j\ne0\) at \(P_b\), respectively. Together with the invertibility results in parts~\textbf{(i)} and~\textbf{(ii)}, this justifies using the formulas in \eqref{est} on an event whose probability tends to one.

\item \emph{Differentiation of the moment.} Let \(\boldsymbol\vartheta\) collect \(\bg\), \(\mu\), \(\Cov_F\left(r\left(X\right),X\right)\), and either \(\br,m_a\) in \eqref{workar} or \(n_a,\bar d\) in \eqref{workrc}. Treat these coordinates as separate arguments of
\[
 m_t\left(\boldsymbol\vartheta\right)=\gamma_1+W_t\left(\boldsymbol\vartheta\right)\mathcal U_t\left(\boldsymbol\vartheta\right),
\]
and let \(\boldsymbol\vartheta_0\) denote their true values. The preliminary estimates just obtained imply \(\boldsymbol{\hat{\vartheta}}-\boldsymbol\vartheta_0=O_P\left(T^{-1/2}\right)\). Theorem~\ref{th:ar} or Theorem~\ref{th:rc} identifies \(m_t\left(\boldsymbol\vartheta_0\right)=\beta_1+\psi_t\left(a\right)\). On the event that the sample formulas are defined, \eqref{est} also gives \(\hat\theta_1\left(r\right)=\frac1T\sum_{t=1}^T m_t\left(\boldsymbol{\hat{\vartheta}}\right)\).

Choose a compact convex neighborhood \(N\) of \(\boldsymbol\vartheta_0\) on which every denominator used in the corresponding formula is bounded away from zero. From \eqref{workar}--\eqref{workrc}, the function \(m_t\) and its first two derivatives on \(N\) are bounded in norm by
\[
 A_t=C \left(1+|r\left(X_t\right)|+|r\left(X_{t-1}\right)|\right)\left(1+\sum_{k=0}^{H+p+2} \left(|X_{t-k}|+|Y_{t-k}|\right)\right),
\]
where \(C\) depends on \(N\) and I take \(p=0\) in the random coefficient model. To see the bound, write \(a\left(x\right)=\left(r\left(x\right)-\mu\right)/\Cov_F\left(r\left(X\right),X\right)\). Differentiating \(W_t\) with respect to the coordinates of \(\boldsymbol\vartheta\) changes only its coefficients on \(1\), \(r\left(X_t\right)\) and \(r\left(X_{t-1}\right)\). These coefficients and their first two derivatives are bounded on \(N\), since \(b,d\) are bounded and the denominators stay away from zero. Likewise, \(\mathcal U_t\) and its derivatives are linear combinations of a constant and finitely many shocks and outcomes with bounded coefficients. The product rule gives the displayed bound.

Both factors in \(A_t\) have finite fourth moments by \eqref{aclass} and the normal marginal distributions in Appendix~\ref{app:common}. Cauchy--Schwarz gives \(\E A_t^2<\infty\). The mean value theorem bounds each first difference quotient by \(A_t\) near \(\boldsymbol\vartheta_0\), so dominated convergence \citep[Theorem~1.6.7]{Durrett2019} permits differentiation under the expectation.

\item \emph{Why the expected derivative is zero.} Consider first a coordinate of \(\bg\) or, for the sign model, of \(\br\). With the shock moments fixed at their true values, Lemma~\ref{lem:identity} gives, for every nearby choice of these coefficients,
\[
 \E\left[m_t\left(\boldsymbol\vartheta\right)\right]
 =\gamma_1+\theta_1\left(r;P\right)-\gamma_1=\theta_1\left(r;P\right).
\]
The right side is constant. This also covers differentiation with respect to \(\gamma_1\) itself, since the derivative of the explicit \(\gamma_1\) cancels the derivative of \(\E\left[W_t\mathcal U_t\right]\).

Now let \(\vartheta_j\) be a shock moment. Varying it changes only \(W_t\). Its derivative is \(\G_t\)-measurable, and at the true coefficients \(\mathcal U_t\) is \(U_t\) or \(N_t\). In either case its conditional mean is zero. Hence
\[
 \E\left[\partial_jm_t\left(\boldsymbol\vartheta_0\right)\mid\G_t\right]
 =\partial_jW_t\left(\boldsymbol\vartheta_0\right)\E\left[\mathcal U_t\left(\boldsymbol\vartheta_0\right)\mid\G_t\right]=0.
\]
Taking expectations and combining the two cases gives
\begin{equation}
 \E\left[\nabla m_t\left(\boldsymbol\vartheta_0\right)\right]=\boldsymbol{0}.
 \label{nuisorth}
\end{equation}

\item \emph{Expansion and limiting distribution.} The gradient and \(A_t\) are integrable functions of finitely many observations. They inherit stationarity and ergodicity from the observed process. Applying the ergodic theorem to the gradient in \eqref{nuisorth} and bounding the Hessian by \(A_t\) gives
\[
 \frac1T\sum_{t=1}^T \nabla m_t\left(\boldsymbol\vartheta_0\right)=o_P\left(1\right), \qquad \frac1T\sum_{t=1}^T \sup_{\boldsymbol\vartheta\in N} \norm{\nabla^2m_t\left(\boldsymbol\vartheta\right)}=O_P\left(1\right).
\]
On the event \(\boldsymbol{\hat{\vartheta}}\in N\), the segment joining \(\boldsymbol\vartheta_0\) to \(\boldsymbol{\hat{\vartheta}}\) lies in \(N\) by convexity. Taylor's theorem applied to the sample average gives
\[
 \begin{aligned}
 \sqrt T\left(\hat\theta_1\left(r\right)-\beta_1\right)&=\frac1{\sqrt T}\sum_{t=1}^T\psi_t\left(a\right)\\
 &\quad+\left\{\frac1T\sum_{t=1}^T \nabla m_t\left(\boldsymbol\vartheta_0\right)\right\}' \sqrt T\left(\boldsymbol{\hat{\vartheta}}-\boldsymbol\vartheta_0\right)+R_T.
 \end{aligned}
\]
The second term is the product of an \(o_P\left(1\right)\) average and an \(O_P\left(1\right)\) vector. For the remainder, part~\textbf{(iv)} gives
\[
 |R_T|\le\frac{\sqrt T}{2}\norm{\boldsymbol{\hat{\vartheta}}-\boldsymbol\vartheta_0}^2
 \frac1T\sum_{t=1}^T A_t=O_P\left(T^{-1/2}\right).
\]
Since \(\mathbb P\left(\boldsymbol{\hat{\vartheta}}\in N\right)\to1\), this proves the expansion in \eqref{al}. In particular, estimating the coefficients and moments on the same observations used in the average leaves the first-order term unchanged.

By \eqref{wt} and \eqref{rcpsi}, \(\E\left[\psi_t\left(a\right)\mid\G_t\right]=0\). Since \(\F_{t-1}\subseteq\G_t\), iterated expectations give the martingale difference property with respect to \(\F_t\). The influence function is square integrable, and ergodicity gives
\[
 \frac1T\sum_{t=1}^T\E\left[\psi_t\left(a\right)^2\mid\F_{t-1}\right]\xrightarrow{\mathrm{a.s.}}\E\left[\psi_t\left(a\right)^2\right]=B\left(a\right).
\]
The conditional Lindeberg argument in Appendix~\ref{app:mainproof}, part~\textbf{(iv)}, applies with \(\psi_t\left(a\right)\) in place of the score. This gives the distributional limit in \eqref{al}.

\item \emph{Variance estimator.} Put \(\hat\psi_t=\hat W_t\hat{\mathcal U}_t\). The difference \(\hat\psi_t-\psi_t\left(a\right)\) equals the change in \(m_t\) minus \(\hat\gamma_1-\beta_1\). The mean value theorem and the bound in part~\textbf{(iv)} give, on \(\boldsymbol{\hat{\vartheta}}\in N\),
\[
 |\hat\psi_t-\psi_t\left(a\right)| \le \left(A_t+1\right)\norm{\boldsymbol{\hat{\vartheta}}-\boldsymbol\vartheta_0}.
\]
Since \(\E\left(A_t+1\right)^2<\infty\), ergodicity implies
\[
 \frac1T\sum_{t=1}^T \left(\hat\psi_t-\psi_t\left(a\right)\right)^2 \le \norm{\boldsymbol{\hat{\vartheta}}-\boldsymbol\vartheta_0}^2 \frac1T\sum_{t=1}^T\left(A_t+1\right)^2=O_P\left(T^{-1}\right).
\]
Apply the reverse triangle inequality to the two vectors with entries \(\hat\psi_t/\sqrt T\) and \(\psi_t\left(a\right)/\sqrt T\). By \eqref{est},
\[
 \left|\sqrt{\hat B}-\left(\frac1T\sum_{t=1}^T\psi_t\left(a\right)^2\right)^{1/2}\right|
 \le\left\{\frac1T\sum_{t=1}^T\left(\hat\psi_t-\psi_t\left(a\right)\right)^2\right\}^{1/2}=o_P\left(1\right).
\]
The average of \(\psi_t\left(a\right)^2\) converges almost surely to \(B\left(a\right)\) by ergodicity. Squaring gives \(\hat B\xrightarrow{P}B\left(a\right)\).

\item \emph{Regularity.} Fix an admissible path with score \(\ell_t\), and write
\[
 \Delta_{\psi,T}=\frac1{\sqrt T}\sum_{t=1}^T\psi_t\left(a\right), \qquad \Delta_{\ell,T}=\frac1{\sqrt T}\sum_{t=1}^T\ell_t, \qquad I=\E\left[\ell_t^2\right].
\]
For \(s<t\), \(\ell_s\) is \(\F_{t-1}\)-measurable, so \(\E\left[\psi_t\left(a\right)\ell_s\right]=0\). For \(s>t\), conditioning on \(\F_{s-1}\) gives zero because \(\ell_s\) is a martingale difference. Only equal dates contribute to the covariance, giving
\[
 \Cov\left(\Delta_{\psi,T},\Delta_{\ell,T}\right)
 =\frac1T\sum_{t=1}^T\E\left[\psi_t\left(a\right)\ell_t\right]=D_1\left(a,\ell\right)
\]
by \eqref{derivative}. The joint martingale argument in Appendix~\ref{app:mainproof}, part~\textbf{(iv)}, therefore gives
\[
 \begin{pmatrix}
  \Delta_{\psi,T}\\
  \Delta_{\ell,T}
 \end{pmatrix}
 \xrightarrow{d}
 N_2\left(
   \boldsymbol{0},
   \begin{pmatrix}
    B\left(a\right)&D_1\left(a,\ell\right)\\
    D_1\left(a,\ell\right)&I
   \end{pmatrix}
 \right).
\]
Under \(P\), \eqref{lan} gives the log likelihood ratio \(u\Delta_{\ell,T}-u^2I/2+o_P\left(1\right)\). Its exponential has a limiting distribution with mean one, so Le Cam's first lemma \citep[Lemma~6.4, pp.~88--89]{vdV} gives contiguity of \(P_{u/\sqrt T}^{\left(T\right)}\) with respect to \(P^{\left(T\right)}\). By Le Cam's third lemma \citep[Example~6.7, pp.~90--91]{vdV}, the limiting mean of \(\Delta_{\psi,T}\) shifts by its limiting covariance with \(u\Delta_{\ell,T}\), while its limiting variance is unchanged. Thus
\[
 \Delta_{\psi,T} \xrightarrow{d} N\left(uD_1\left(a,\ell\right),B\left(a\right)\right)\qquad\text{under }P_{u/\sqrt T}^{\left(T\right)}.
\]

For each \(\varepsilon>0\), the probability that the absolute remainder in \eqref{al} exceeds \(\varepsilon\) tends to zero under \(P\). By contiguity, it also tends to zero under the local alternatives. To center the estimator at the corresponding value of the average, \eqref{fixed} and the path derivative give
\[
 \sqrt T\left\{\theta_1\left(r;P_{u/\sqrt T}\right)-\theta_1\left(r;P\right)\right\}=uD_1\left(a,\ell\right)+o\left(1\right).
\]
Subtracting this deterministic change from the expansion cancels the mean shift, and hence
\[
 \sqrt T\left\{\hat\theta_1\left(r\right)-\theta_1\left(r;P_{u/\sqrt T}\right)\right\} \xrightarrow{d} N\left(0,B\left(a\right)\right)\qquad\text{under }P_{u/\sqrt T}^{\left(T\right)}.
\]
The same contiguity argument transfers consistency of \(\hat B\). For a finite-dimensional submodel and any fixed vector \(\boldsymbol u\), apply this argument to the one-dimensional path \(\eta\mapsto P_{\eta\boldsymbol u}\), whose score is the corresponding linear combination of the coordinate scores. The centered limit is independent of the local direction and of the submodel, which proves regularity.
\end{proofsteps}

\subsection{Attainment after an outcome perturbation}
\label{app:transest}
Fix \(S\) in \eqref{jointmap} at \(h=1\). Integrating \eqref{mapmean} against \(a_{r,F_Q}\) gives
\[
 \theta_1\left(r;SQ\right)=\left(1-c_S\right)\beta_1+c_S\theta_1\left(r;Q\right)+c_S\tau\,\frac{\Cov_{F_Q}\left(r,f\right)}{\Cov_{F_Q}\left(r,\id\right)}\E_{F_Q}f.
\]
The coefficient \(\beta_1\) is part of the fixed map. Apply \eqref{est} to the observations recovered by \(S_T^{-1}\). With \(\hat F\) the empirical shock distribution, set
\[
 \hat\theta_1^S\left(r\right)=\left(1-c_S\right)\beta_1+c_S\hat\theta_1\left(r\right)+c_S\tau\,\frac{\Cov_{\hat F}\left(r,f\right)}{\Cov_{\hat F}\left(r,\id\right)} \frac1T\sum_{t=1}^T f\left(X_t\right).
\]
Use the convention in \eqref{est} if the denominator vanishes. Here \(\Cov_F\left(r,v\right)=\Cov_F\left(r\left(X\right),v\left(X\right)\right)\).
\begin{steps}
\item \emph{Influence function.} Let \(P=P_b\) or \(P_d\). Under \(SP\), the recovered sample has law \(P\). Boundedness of \(f\), the moment condition on \(r\), and positivity of \(\Cov_\Phi\left(r,\id\right)\) give
\[
 \frac{\Cov_{\hat F}\left(r,f\right)} {\Cov_{\hat F}\left(r,\id\right)} \xrightarrow{P} \frac{\Cov_\Phi\left(r,f\right)} {\Cov_\Phi\left(r,\id\right)}=\ip{a}{f}_\Phi.
\]
Moreover, \(\E_\Phi f=0\), and the shocks are i.i.d., so \(\frac1T\sum_{t=1}^T f\left(X_t\right)=O_P\left(T^{-1/2}\right)\).
The ratio estimation error therefore contributes \(o_P\left(1\right)\) to the scaled estimator. At \(P\), \(\theta_1\left(r;SP\right)=\beta_1\). Substitution in the estimator and Proposition~\ref{prop:est} give
\[
 \sqrt T\left\{\hat\theta_1^S\left(r\right)-\theta_1\left(r;SP\right)\right\}=\frac{c_S}{\sqrt T}\sum_{t=1}^T \left\{\psi_t\left(a\right)+\tau\ip{a}{f}_\Phi f\left(X_t\right)\right\}+o_P\left(1\right).
\]
By Appendix~\ref{app:shock}, \(\xi_t=f\left(X_t\right)\). Thus \eqref{mapif} identifies the term in braces times \(c_S\) as \(\psi_t^S\left(a\right)\circ S\). The two terms are square-integrable martingale differences. They are uncorrelated since \(f\left(X_t\right)\) is \(\G_t\)-measurable and \(\E\left[\psi_t\left(a\right)\mid\G_t\right]=0\). Appendix~\ref{app:mainproof}, part~\textbf{(iv)}, gives a centered normal limit with variance
\[
 \norm{\psi_t^S\left(a\right)}_{SP}^2=c_S^2\left\{B\left(a\right)+\tau^2\ip{a}{f}_\Phi^2\E_\Phi\left[f^2\right]\right\}.
\]

\item \emph{Regularity.} Fix an admissible path \(P_\eta\) through \(P\), with score \(\ell_t\). Equations~\eqref{derivative} and \eqref{mapderivative} give
\[
 \ip{\psi_t^S\left(a\right)\circ S}{\ell_t}_P=c_S\left\{D_1\left(a,\ell\right)+\tau\ip{a}{f}_\Phi \ip{f\left(X_t\right)}{\ell_t}_P\right\}=D_1^S\left(a,\ell\right).
\]
By \eqref{likeratio}, the local likelihood ratio is unchanged. The argument in Appendix~\ref{app:estproof}, part~\textbf{(viii)}, therefore gives a mean shift of \(uD_1^S\left(a,\ell\right)\) under \(\left(SP_{u/\sqrt T}\right)^{\left(T\right)}\), with the same variance. Contiguity preserves the \(o_P\left(1\right)\) remainder. By \eqref{mapderivative}, \(\sqrt T\left\{\theta_1\left(r;SP_{u/\sqrt T}\right)-\theta_1\left(r;SP\right)\right\}=uD_1^S\left(a,\ell\right)+o\left(1\right)\). Subtracting this shift gives
\[
 \sqrt T\left\{\hat\theta_1^S\left(r\right)-\theta_1\left(r;SP_{u/\sqrt T}\right)\right\} \xrightarrow{d} N\left(0,\norm{\psi_t^S\left(a\right)}_{SP}^2\right).
\]
The inverse map covers every admissible path through \(SP\) by the proof of \eqref{likeratio}. Applying the argument in each direction of a finite-dimensional submodel proves regularity. The limiting variance equals the efficiency bound by Theorem~\ref{th:main}.
\end{steps}

\bibliographystyle{apalike}
\bibliography{lp_weights_references}
\end{document}